%% file: main.tex
\documentclass[a4paper,11pt]{article}

\usepackage[utf8]{inputenc}
\usepackage[english]{babel}
\usepackage{physics}
\usepackage{graphicx}
\usepackage{float}
\usepackage[rightcaption]{sidecap}
\graphicspath{ {images/} }
\usepackage{appendix}
\usepackage{blindtext}
\usepackage{authblk}
\usepackage{multicol}
\usepackage{multirow}
\usepackage{geometry}
\usepackage{enumerate}
\usepackage{mathtools}
\usepackage{bm}

\usepackage{vmargin}
\usepackage{amsmath, amsthm, amssymb}
\usepackage{titlesec}
\usepackage{setspace}

\usepackage{tensor}
\usepackage[version=3]{mhchem}
\usepackage{simpler-wick}

\usepackage[shortlabels]{enumitem}
\usepackage{pdflscape}
\usepackage{afterpage}
\usepackage{capt-of}
\usepackage{changepage}

\usepackage{booktabs}
\usepackage{threeparttable}
\usepackage{caption}
\usepackage{subcaption}
\usepackage{adjustbox}

\usepackage{xcolor}
\usepackage{fvextra}
\makeatletter
\def\PYG@reset{\let\PYG@it=\relax \let\PYG@bf=\relax%
    \let\PYG@ul=\relax \let\PYG@tc=\relax%
    \let\PYG@bc=\relax \let\PYG@ff=\relax}
\def\PYG@tok#1{\csname PYG@tok@#1\endcsname}
\def\PYG@toks#1+{\ifx\relax#1\empty\else%
    \PYG@tok{#1}\expandafter\PYG@toks\fi}
\def\PYG@do#1{\PYG@bc{\PYG@tc{\PYG@ul{%
    \PYG@it{\PYG@bf{\PYG@ff{#1}}}}}}}
\def\PYG#1#2{\PYG@reset\PYG@toks#1+\relax+\PYG@do{#2}}

\@namedef{PYG@tok@w}{\def\PYG@tc##1{\textcolor[rgb]{0.73,0.73,0.73}{##1}}}
\@namedef{PYG@tok@c}{\let\PYG@it=\textit\def\PYG@tc##1{\textcolor[rgb]{0.38,0.63,0.69}{##1}}}
\@namedef{PYG@tok@cp}{\def\PYG@tc##1{\textcolor[rgb]{0.00,0.44,0.13}{##1}}}
\@namedef{PYG@tok@cs}{\def\PYG@tc##1{\textcolor[rgb]{0.38,0.63,0.69}{##1}}\def\PYG@bc##1{{\setlength{\fboxsep}{0pt}\colorbox[rgb]{1.00,0.94,0.94}{\strut ##1}}}}
\@namedef{PYG@tok@k}{\let\PYG@bf=\textbf\def\PYG@tc##1{\textcolor[rgb]{0.00,0.44,0.13}{##1}}}
\@namedef{PYG@tok@kp}{\def\PYG@tc##1{\textcolor[rgb]{0.00,0.44,0.13}{##1}}}
\@namedef{PYG@tok@kt}{\def\PYG@tc##1{\textcolor[rgb]{0.56,0.13,0.00}{##1}}}
\@namedef{PYG@tok@o}{\def\PYG@tc##1{\textcolor[rgb]{0.40,0.40,0.40}{##1}}}
\@namedef{PYG@tok@ow}{\let\PYG@bf=\textbf\def\PYG@tc##1{\textcolor[rgb]{0.00,0.44,0.13}{##1}}}
\@namedef{PYG@tok@nb}{\def\PYG@tc##1{\textcolor[rgb]{0.00,0.44,0.13}{##1}}}
\@namedef{PYG@tok@nf}{\def\PYG@tc##1{\textcolor[rgb]{0.02,0.16,0.49}{##1}}}
\@namedef{PYG@tok@nc}{\let\PYG@bf=\textbf\def\PYG@tc##1{\textcolor[rgb]{0.05,0.52,0.71}{##1}}}
\@namedef{PYG@tok@nn}{\let\PYG@bf=\textbf\def\PYG@tc##1{\textcolor[rgb]{0.05,0.52,0.71}{##1}}}
\@namedef{PYG@tok@ne}{\def\PYG@tc##1{\textcolor[rgb]{0.00,0.44,0.13}{##1}}}
\@namedef{PYG@tok@nv}{\def\PYG@tc##1{\textcolor[rgb]{0.73,0.38,0.84}{##1}}}
\@namedef{PYG@tok@no}{\def\PYG@tc##1{\textcolor[rgb]{0.38,0.68,0.84}{##1}}}
\@namedef{PYG@tok@nl}{\let\PYG@bf=\textbf\def\PYG@tc##1{\textcolor[rgb]{0.00,0.13,0.44}{##1}}}
\@namedef{PYG@tok@ni}{\let\PYG@bf=\textbf\def\PYG@tc##1{\textcolor[rgb]{0.84,0.33,0.22}{##1}}}
\@namedef{PYG@tok@na}{\def\PYG@tc##1{\textcolor[rgb]{0.25,0.44,0.63}{##1}}}
\@namedef{PYG@tok@nt}{\let\PYG@bf=\textbf\def\PYG@tc##1{\textcolor[rgb]{0.02,0.16,0.45}{##1}}}
\@namedef{PYG@tok@nd}{\let\PYG@bf=\textbf\def\PYG@tc##1{\textcolor[rgb]{0.33,0.33,0.33}{##1}}}
\@namedef{PYG@tok@s}{\def\PYG@tc##1{\textcolor[rgb]{0.25,0.44,0.63}{##1}}}
\@namedef{PYG@tok@sd}{\let\PYG@it=\textit\def\PYG@tc##1{\textcolor[rgb]{0.25,0.44,0.63}{##1}}}
\@namedef{PYG@tok@si}{\let\PYG@it=\textit\def\PYG@tc##1{\textcolor[rgb]{0.44,0.63,0.82}{##1}}}
\@namedef{PYG@tok@se}{\let\PYG@bf=\textbf\def\PYG@tc##1{\textcolor[rgb]{0.25,0.44,0.63}{##1}}}
\@namedef{PYG@tok@sr}{\def\PYG@tc##1{\textcolor[rgb]{0.14,0.33,0.53}{##1}}}
\@namedef{PYG@tok@ss}{\def\PYG@tc##1{\textcolor[rgb]{0.32,0.47,0.09}{##1}}}
\@namedef{PYG@tok@sx}{\def\PYG@tc##1{\textcolor[rgb]{0.78,0.36,0.04}{##1}}}
\@namedef{PYG@tok@m}{\def\PYG@tc##1{\textcolor[rgb]{0.25,0.63,0.44}{##1}}}
\@namedef{PYG@tok@gh}{\let\PYG@bf=\textbf\def\PYG@tc##1{\textcolor[rgb]{0.00,0.00,0.50}{##1}}}
\@namedef{PYG@tok@gu}{\let\PYG@bf=\textbf\def\PYG@tc##1{\textcolor[rgb]{0.50,0.00,0.50}{##1}}}
\@namedef{PYG@tok@gd}{\def\PYG@tc##1{\textcolor[rgb]{0.63,0.00,0.00}{##1}}}
\@namedef{PYG@tok@gi}{\def\PYG@tc##1{\textcolor[rgb]{0.00,0.63,0.00}{##1}}}
\@namedef{PYG@tok@gr}{\def\PYG@tc##1{\textcolor[rgb]{1.00,0.00,0.00}{##1}}}
\@namedef{PYG@tok@ge}{\let\PYG@it=\textit}
\@namedef{PYG@tok@gs}{\let\PYG@bf=\textbf}
\@namedef{PYG@tok@ges}{\let\PYG@bf=\textbf\let\PYG@it=\textit}
\@namedef{PYG@tok@gp}{\let\PYG@bf=\textbf\def\PYG@tc##1{\textcolor[rgb]{0.78,0.36,0.04}{##1}}}
\@namedef{PYG@tok@go}{\def\PYG@tc##1{\textcolor[rgb]{0.53,0.53,0.53}{##1}}}
\@namedef{PYG@tok@gt}{\def\PYG@tc##1{\textcolor[rgb]{0.00,0.27,0.87}{##1}}}
\@namedef{PYG@tok@err}{\def\PYG@bc##1{{\setlength{\fboxsep}{\string -\fboxrule}\fcolorbox[rgb]{1.00,0.00,0.00}{1,1,1}{\strut ##1}}}}
\@namedef{PYG@tok@kc}{\let\PYG@bf=\textbf\def\PYG@tc##1{\textcolor[rgb]{0.00,0.44,0.13}{##1}}}
\@namedef{PYG@tok@kd}{\let\PYG@bf=\textbf\def\PYG@tc##1{\textcolor[rgb]{0.00,0.44,0.13}{##1}}}
\@namedef{PYG@tok@kn}{\let\PYG@bf=\textbf\def\PYG@tc##1{\textcolor[rgb]{0.00,0.44,0.13}{##1}}}
\@namedef{PYG@tok@kr}{\let\PYG@bf=\textbf\def\PYG@tc##1{\textcolor[rgb]{0.00,0.44,0.13}{##1}}}
\@namedef{PYG@tok@bp}{\def\PYG@tc##1{\textcolor[rgb]{0.00,0.44,0.13}{##1}}}
\@namedef{PYG@tok@fm}{\def\PYG@tc##1{\textcolor[rgb]{0.02,0.16,0.49}{##1}}}
\@namedef{PYG@tok@vc}{\def\PYG@tc##1{\textcolor[rgb]{0.73,0.38,0.84}{##1}}}
\@namedef{PYG@tok@vg}{\def\PYG@tc##1{\textcolor[rgb]{0.73,0.38,0.84}{##1}}}
\@namedef{PYG@tok@vi}{\def\PYG@tc##1{\textcolor[rgb]{0.73,0.38,0.84}{##1}}}
\@namedef{PYG@tok@vm}{\def\PYG@tc##1{\textcolor[rgb]{0.73,0.38,0.84}{##1}}}
\@namedef{PYG@tok@sa}{\def\PYG@tc##1{\textcolor[rgb]{0.25,0.44,0.63}{##1}}}
\@namedef{PYG@tok@sb}{\def\PYG@tc##1{\textcolor[rgb]{0.25,0.44,0.63}{##1}}}
\@namedef{PYG@tok@sc}{\def\PYG@tc##1{\textcolor[rgb]{0.25,0.44,0.63}{##1}}}
\@namedef{PYG@tok@dl}{\def\PYG@tc##1{\textcolor[rgb]{0.25,0.44,0.63}{##1}}}
\@namedef{PYG@tok@s2}{\def\PYG@tc##1{\textcolor[rgb]{0.25,0.44,0.63}{##1}}}
\@namedef{PYG@tok@sh}{\def\PYG@tc##1{\textcolor[rgb]{0.25,0.44,0.63}{##1}}}
\@namedef{PYG@tok@s1}{\def\PYG@tc##1{\textcolor[rgb]{0.25,0.44,0.63}{##1}}}
\@namedef{PYG@tok@mb}{\def\PYG@tc##1{\textcolor[rgb]{0.25,0.63,0.44}{##1}}}
\@namedef{PYG@tok@mf}{\def\PYG@tc##1{\textcolor[rgb]{0.25,0.63,0.44}{##1}}}
\@namedef{PYG@tok@mh}{\def\PYG@tc##1{\textcolor[rgb]{0.25,0.63,0.44}{##1}}}
\@namedef{PYG@tok@mi}{\def\PYG@tc##1{\textcolor[rgb]{0.25,0.63,0.44}{##1}}}
\@namedef{PYG@tok@il}{\def\PYG@tc##1{\textcolor[rgb]{0.25,0.63,0.44}{##1}}}
\@namedef{PYG@tok@mo}{\def\PYG@tc##1{\textcolor[rgb]{0.25,0.63,0.44}{##1}}}
\@namedef{PYG@tok@ch}{\let\PYG@it=\textit\def\PYG@tc##1{\textcolor[rgb]{0.38,0.63,0.69}{##1}}}
\@namedef{PYG@tok@cm}{\let\PYG@it=\textit\def\PYG@tc##1{\textcolor[rgb]{0.38,0.63,0.69}{##1}}}
\@namedef{PYG@tok@cpf}{\let\PYG@it=\textit\def\PYG@tc##1{\textcolor[rgb]{0.38,0.63,0.69}{##1}}}
\@namedef{PYG@tok@c1}{\let\PYG@it=\textit\def\PYG@tc##1{\textcolor[rgb]{0.38,0.63,0.69}{##1}}}

\def\PYGZus{\char`\_}
\def\PYGZob{\char`\{}
\def\PYGZcb{\char`\}}
\def\PYGZca{\char`\^}

\def\PYGZgt{\char`\>}
\def\PYGZsh{\char`\#}

\def\PYGZhy{\char`\-}

\def\PYGZdq{\char`\"}

\makeatother
\DefineVerbatimEnvironment{MintedVerbatim}{Verbatim}{frame=single,breaklines,fontsize=\fontsize{8.5}{10}\selectfont}
\usepackage{fontspec}

\usepackage{csquotes}
\usepackage{cite}

\usepackage{dsfont}

\usepackage{rawfonts}

\usepackage{listings}

\usepackage{fancyhdr}

\newcommand{\institutionalpreprintMainz}{MITP-26-069}
\newcommand{\institutionalpreprintMadrid}{IFT-UAM/CSIC-26-179}

\ExplSyntaxOn
\NewDocumentCommand{\pkg}{m}{%
  \mbox{\textsf{%
    \tl_set:Nn \l_tmpa_tl {#1}%
    \tl_replace_all:Nnn \l_tmpa_tl {"} {\textquotedbl}%
    \tl_use:N \l_tmpa_tl}}}
\ExplSyntaxOff

\usepackage[colorlinks=true,
            linkcolor=blue,
            citecolor=blue,
            urlcolor=blue,
            linktoc=page
            ]{hyperref}

\fancypagestyle{firstpage}{%
  \fancyhf{}
  \fancyhead[R]{\small\institutionalpreprintMainz\\ \institutionalpreprintMadrid}
  \fancyfoot[C]{\thepage}
  
}

\makeatletter

\renewcommand\AB@affilsepx{\protect\\[\affilsep]}
\makeatother

\title{\textbf{On the time-momentum representation of the hadronic vacuum polarization contribution to $g-2$ at next-to-leading order}}
\date{} 
\author[1,2,3,\protect\hyperlink{emailA}{$\ast$}]{Arnau Beltran}
\author[1,4,5,\protect\hyperlink{emailH}{$\dagger$}]{Hartmut Wittig}

\affil[1]{\small \textit{PRISMA}$^{++}$ Cluster of Excellence and Institut f\"{u}r Kernphysik, Johannes Gutenberg-Universit\"{a}t Mainz, 55099 Mainz, Germany}
\affil[2]{\small Instituto de F\'isica Te\'orica UAM-CSIC, c/ Nicol\'as Cabrera 13-15, Universidad Aut\'onoma de Madrid, Cantoblanco E-28049 Madrid, Spain}
\affil[3]{\small Dpto.\ de F\'isica Te\'orica, Universidad Aut\'onoma de Madrid, Cantoblanco E-28049 Madrid, Spain}
\affil[4]{\small Helmholtz-Institut Mainz, Johannes Gutenberg-Universit\"{a}t Mainz, 55099 Mainz, Germany}
\affil[5]{\small GSI Helmholtz Centre for Heavy Ion Research, 64291 Darmstadt, Germany}

\newcommand{\w}{\hat{\omega}}
\newcommand{\T}{\hat{t}}
\newcommand{\Taylor}[3]{\mathcal{T}_{\{#1\,:\,#2\}}\left[#3\right]}

\renewenvironment{abstract}{\bigskip\begin{quotation}\small\noindent\ignorespaces}{\end{quotation}\bigskip}

\begin{document}

\maketitle
{\renewcommand\thefootnote{\fnsymbol{footnote}}%
 \footnotetext[1]{\hypertarget{emailA}{}\href{mailto:arnau.beltran@uam.es}{arnau.beltran@uam.es}}%
 \footnotetext[2]{\hypertarget{emailH}{}\href{mailto:hartmut.wittig@uni-mainz.de}{hartmut.wittig@uni-mainz.de}}}

\thispagestyle{firstpage}

\begin{abstract}
  We present a comprehensive analytic study of the kernel functions entering the evaluation of the higher-order hadronic vacuum polarization contribution to the lepton $g-2$ in the time-momentum representation. To this end, we have extended the work by Balzani, Laporta and Passera to the entire set of next-to-leading order (NLO) diagrams, by providing, for the first time, a fully analytic solution for the insertion of two hadronic loops. We study expansions of these kernels at small and large Euclidean times, and analyze their convergence properties. Our solutions are presented in the form of a downloadable software package, \pkg{hvpKernels.jl}, written in Julia, which allows for accurate numerical evaluations of the time kernels as input for lattice QCD calculations.
\end{abstract}


\input{sections/introduction.tex}

\input{sections/TMR.tex}

\input{sections/LO_NLOa.tex}

\input{sections/NLOb.tex}

\input{sections/NLOc.tex}
\input{sections/model_check.tex}
\input{sections/conclusion.tex}

\newpage

\appendix

\numberwithin{equation}{section}   

\input{appendix/kernel_def.tex}
\input{appendix/NLOb_sup.tex}
\input{appendix/largeLoop.tex}
\input{appendix/model.tex}

\input{appendix/package.tex}

\input{appendix/tables.tex}

\bibliographystyle{JHEP}
\bibliography{ref}

\end{document}

%% file: sections/introduction.tex
\section{Introduction}\label{sec:introduction}

Lattice QCD calculations of the hadronic contributions to the muon $g-2$ have entered the precision stage. This is aptly demonstrated by the fact that the current Standard Model (SM) prediction listed in the 2025 White Paper of the ``Muon $g-2$ Theory Initiative''~\cite{Aliberti:2025beg} is based on a consolidated average of many lattice calculations related to the leading-order (LO) hadronic vacuum polarization (HVP), as well as the hadronic light-by-light (HLbL) scattering contribution. Efforts are currently under way in lattice QCD to further reduce the uncertainty of the SM prediction, which is dominated by the LO-HVP and, to a lesser degree, by HLbL. At the same time, other sub-dominant hadronic corrections, such as the higher-order HVP contribution, are shifting into the focus of lattice calculations. Recently, the Mainz group has published the first lattice calculation of the next-to-leading-order (NLO) HVP contribution with sub-percent precision, $a_\mu^{\rm{hvp,\,nlo}}= -101.57(59)\times10^{-11}$~\cite{Beltran:2026ofp}, thereby providing an estimate free of experimental ambiguity and with errors comparable to those of data-driven dispersive evaluations~\cite{Keshavarzi:2019abf}.

\begin{figure}[t]
  \centering
  \includegraphics[width=\textwidth]{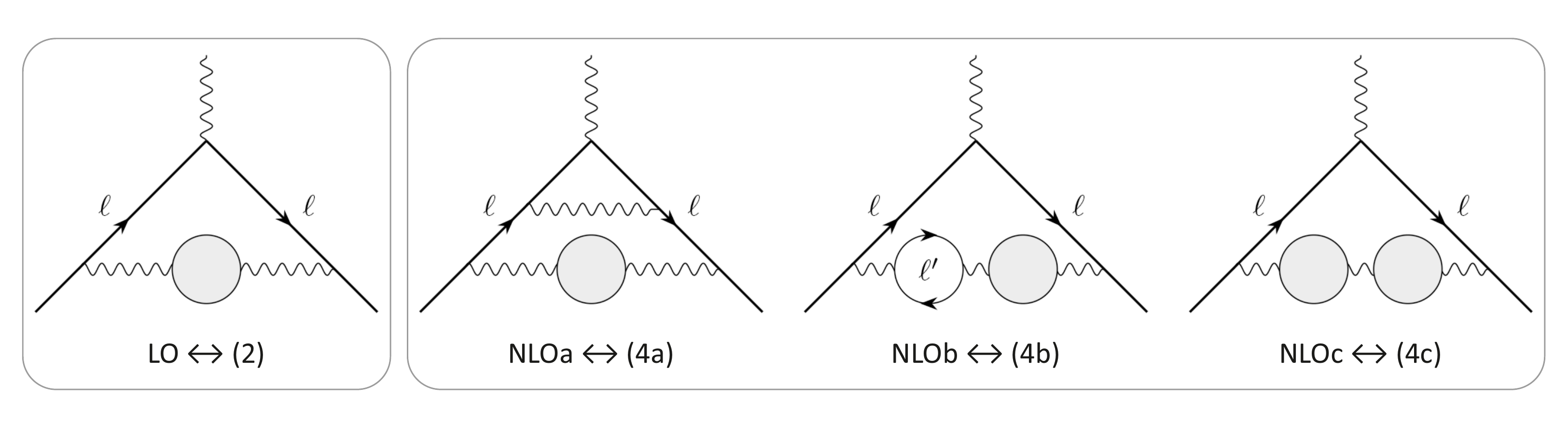}
  \caption{Feynman diagrams for the HVP contributions to $a_\ell$ through $\mathrm{O}(\alpha^3)$.}\label{fig:feynman_diag}
\end{figure}

Virtually all recent lattice calculations of the LO-HVP contribution are based on the time-momentum representation (TMR) introduced by Bernecker and Meyer~\cite{Bernecker:2011gh}. In the TMR, the LO-HVP is expressed in terms of the spatially summed vector correlator, $G(t)$, convoluted with an analytically known kernel function $\tilde{f}^{(2)}(t)$ and integrated over all Euclidean times~$t$. A crucial ingredient in the calculation of $a_\mu^{\rm{hvp,\,nlo}}$ is the availability of the corresponding time kernels for the relevant NLO diagrams shown in Fig.~\ref{fig:feynman_diag}. The first step in the derivation of the NLO time kernels was performed by Balzani, Laporta and Passera~\cite{Balzani:2024gmu} via the convolution of the kernel functions for space-like momenta published in~\cite{Balzani:2021del} with the Bernecker--Meyer kernel. This resulted in a numerical representation of the time kernel for diagram NLOa ($4a$) in Fig.~\ref{fig:feynman_diag}.

This paper reports on the extension of the work of Ref.~\cite{Balzani:2024gmu}, resulting in explicit expressions and numerical representations of the Euclidean time kernels for all three NLO diagrams, and providing full details of the calculation. In particular, we show that the time kernel of diagram NLOc admits a fully analytic solution. Furthermore, we present accurate numerical representations of the time kernels of all three NLO diagrams that can be evaluated using a downloadable software package, \pkg{hvpKernels.jl}\footnote{\url{https://gitlab.rlp.net/abeltran/hvpkernels}}, written in Julia. Our results form the basis for the calculation of $a_\mu^{\rm{hvp,\,nlo}}$ published in~\cite{Beltran:2026ofp,Beltran:2026ktg}.

To fix our conventions and notation, we show in Fig.~\ref{fig:feynman_diag} the diagrammatic representation of the different contributions to the HVP up to NLO for a general lepton $\ell$. The LO diagram is the minimal structure that gives rise to a vacuum-polarization contribution. Using it as our building block, the NLO diagrams are generated by introducing additional QED vertices. Diagram set NLOa includes all possible internal photon lines and lepton loops of the same flavor as the external lepton $\ell$, while NLOb accounts for internal lepton loops of a different flavor. Finally, diagram NLOc is composed of two QCD insertions.

This paper is structured as follows:
In Sec.~\ref{sec:master_formula}, we provide a general overview of the problem and establish our formalism. In Sec.~\ref{sec:LO_NLOa}, we review the analytical solution for the LO kernel and the analytical expansion of Ref.~\cite{Balzani:2024gmu} for the NLOa case. In Sec.~\ref{sec:NLOb}, we study the time kernel for diagram NLOb, following the approach of~\cite{Balzani:2024gmu} to build a combination of expansions around the different regions of interest, smoothly interpolated over the entire Euclidean time range. In Sec.~\ref{sec:NLOc}, we derive a closed-form solution for the NLOc time kernel and develop convenient expansions in different regions of the 2D Euclidean time plane, enabling a faster and simpler evaluation of this kernel. In Sec.~\ref{sec:ModelCheck}, we combine the results from the previous sections with a model for the correlation function $G(t)$ to assess the precision of our approach. We conclude in Sec.~\ref{sec:conclusion}; the appendices collect additional details of the calculations, as well as a description of the software package \pkg{hvpKernels.jl} that implements our results.

%% file: sections/TMR.tex
\section{Master formula in the TMR}\label{sec:master_formula}

Letting $N_i$ denote the order of diagram $(i)$ (0 for LO, 1 for NLO, etc.) and $m_i$ the number of QCD insertions in $(i)$ (2 for NLOc), we can write a general expression for the contribution of diagram $(i)$ in terms of the subtracted polarization function $\bar{\Pi}(\omega^2) = 4\pi^2(\Pi(\omega^2) - \Pi(0))$,
\begin{equation}
    a_\ell^{\mathrm{hvp,}\,(i)} \;=\; {\left(\frac{\alpha}{\pi}\right)}^{2+N_i}\int_0^\infty d\omega^2\ f^{(i)}(\w^2)\ {\left[\bar{\Pi}(\omega^2)\right]}^{m_i}\,,
    \label{eq:master_formula}
\end{equation}
where the kernel functions $f^{(i)}$ are analytically known for all diagrams up to next-to-next-to-leading order (NNLO)~\cite{Balzani:2021del} (see App.~\ref{app:kernel_def}). Henceforth, hatted quantities denote their dimensionless versions, obtained by rescaling with the external lepton mass (e.g., $\w=\omega/m_\ell$, $\hat{t}=m_\ell t$, $\hat{f}^{(i)}=m_\ell^2 f^{(i)}$, etc.). Throughout, we omit the explicit dependence of the kernels on $m_\ell$ and write $f^{(i)}(\w^2)$ and $\tilde{f}^{(i)}(\hat{t})$ (the additional arguments of NLOb are kept explicit). This is justified because $m_\ell$ enters only through the rescaled variables $\w$ and $\hat{t}$, up to an overall power of $m_\ell$ (e.g., $m_\ell^{2m_i}\tilde{f}^{(i)}$ depends on $\hat{t}$ alone), which is absorbed in the hatted kernels. We take Eq.~\eqref{eq:master_formula} as our starting point. In the TMR, the subtracted polarization function can be related to the zero-momentum-projected two-point correlation function $G(t) = -\frac{1}{3}\sum_{k=1}^3\int d^3\bm{x}\langle j_k^{\mathrm{em}}(\bm{x},t)j_k^{\mathrm{em}}(0) \rangle$ through the following relation (see Ref.~\cite{Bernecker:2011gh} for a derivation):
\begin{equation}
    \bar{\Pi}(\omega^2) \;=\; \frac{4\pi^2}{\omega^2}\int_0^\infty dt\ G(t)\left(\omega^2 t^2-4\sin^2\frac{\omega t}{2}\right)\,.
    \label{eq:hvp_scalar}
\end{equation}
Substituting Eq.~\eqref{eq:hvp_scalar} into Eq.~\eqref{eq:master_formula} and absorbing the integration over $\omega^2$ into the definition of a new kernel $\tilde{f}^{(i)}$ (the TMR version), we arrive at a general expression for the HVP contributions in the TMR,
\begin{equation}
    a_\ell^{\mathrm{hvp,}\,(i)} \;=\; {\left(\frac{\alpha}{\pi}\right)}^{2+N_i}\ \int_0^\infty dt_1\dots dt_{m_i}\ \tilde{f}^{(i)}(\hat{t}_1,\dots,\hat{t}_{m_i})\ G(t_1)\times \cdots \times G(t_{m_i})\ .
    \label{eq:master_formula_tmr}
\end{equation}
The time-kernel function $\tilde{f}^{(i)}$ is related to the original kernel $f^{(i)}$ through the following general relation,
\begin{equation}
    \tilde{f}^{(i)}(\hat{t}_1,\dots,\hat{t}_{m_i}) \;=\; \int_0^\infty d\hat{\omega}^2\hat{f}^{(i)}(\hat{\omega}^2)\prod_{j=1,\dots,m_i}\frac{4\pi^2}{m_\ell^2\hat{\omega}^2}\left[\hat{\omega}^2\hat{t}_j^2-4\sin^2\frac{\hat{\omega}\hat{t}_j}{2}\right]\,.
    \label{eq:timekernel_i}
\end{equation}
To simplify notation, we introduce $g(u)\equiv u^2 - 4\sin^2(u/2)$ from now on.

In order to compute Eq.~\eqref{eq:master_formula_tmr} to high precision, it is mandatory to control the evaluation of the integral in~\eqref{eq:timekernel_i} to such a degree that the contribution of the time kernel to the total uncertainty of $a_\ell^{\mathrm{HVP}}$ is completely negligible. Due to the exponential decay of $G(t)$, the dominant contribution to quantities such as $a_e^{\mathrm{HVP}}$ and $a_\mu^{\mathrm{HVP}}$ (we use uppercase letters for the superscript to denote the all-order contributions, $a_\ell^{\mathrm{HVP}}=a_\ell^{\mathrm{hvp,\,lo}}+a_\ell^{\mathrm{hvp,\,nlo}}+\dots$) comes from the region where a $\T\ll1$ expansion suffices, with the remainder of the tail being almost negligible. We therefore focus on solving the integral in Eq.~\eqref{eq:timekernel_i} for small values of the dimensionless Euclidean time $\T$. Nevertheless, an extension to large Euclidean times is of theoretical interest and may be vital for the computation of $a_\tau^{\mathrm{HVP}}$.

Regarding the integration in~\eqref{eq:timekernel_i}, two scenarios arise:
\begin{itemize}
    \item A closed-form solution of~\eqref{eq:timekernel_i} exists, in which case we solve the integral explicitly. These solutions involve modified Bessel and Meijer's G-functions, which can be difficult to evaluate numerically. We therefore study polynomial representations of these solutions in the $\T\ll1$ and $\T\gg1$ limits. This applies to diagrams LO and NLOc.
    \item No closed-form solution of~\eqref{eq:timekernel_i} can be obtained.
    This is the case for NLOa and NLOb. Following the approach of~\cite{Balzani:2024gmu}, we split the integration domain so as to allow an expansion in small Euclidean times prior to integration. The coefficients of the $\T\gg1$ expansion are obtained via numerical integration.
\end{itemize}

%% file: sections/LO_NLOa.tex
\section{Review for LO and NLOa}\label{sec:LO_NLOa}

\subsection*{Leading-order time kernel}
The time kernel for the LO case reduces to
\begin{equation}
    \frac{m_\ell^2}{8\pi^2}\tilde{f}^{(2)}(\T) \;=\; \int_0^\infty \frac{d\w}{\w}\hat{f}^{(2)}(\w^2)g(\w\T)\ ,
    \label{eq:lo_tmr_def}
\end{equation}
where $\hat{f}^{(2)}$ takes the form in~\eqref{eq:lo_kernel_def}. This time kernel has been studied extensively in multiple contexts. As shown in Appendix B.1 of Ref.~\cite{DellaMorte:2017dyu}, the integral in~\eqref{eq:lo_tmr_def} admits a closed-form solution,
\begin{equation}
    \frac{m_\ell^2}{16\pi^2}\tilde{f}^{(2)}(\T) \;=\;  
    \frac{\T^2}{8} + \frac{1}{2 \T^2}  - \frac{1}{4} + \ln \T + \gamma_E - \frac{1}{\T}K_1(2 \T) + \frac{1}{8 \T^2}G_{1,3}^{2,1}\left(\T^2\bigg|
    \begin{array}{c}
    \frac{5}{2} \\
    1,2,\frac{3}{2} \\
    \end{array}
    \right)\,,
    \label{eq:lo_tmr_ana}
\end{equation}
where $G$ is Meijer's G-function, $K_1$ the modified Bessel function of the second kind, and $\gamma_E = 0.57721566\dots$ is Euler's constant. 

A key step in the derivation of~\eqref{eq:lo_tmr_ana} involves writing $g(u) = u^2 - 2 + 2\cos u$; the main challenge lies in the term proportional to the cosine, a recurring difficulty in this class of derivations. To that end, it is useful to recall some partial results obtained in~\cite{DellaMorte:2017dyu}:
\begin{equation}
    \begin{aligned}
        \tilde{g}_\epsilon(\theta) \;\equiv\; &
        \int_0^\infty \frac{d\w}{\sqrt{\w^2+\epsilon^2}}\hat{f}_\epsilon^{(2)}(\w^2)\cos(\w\theta) \\
        \;=\; & \frac{\pi}{4\epsilon} - K_0(\epsilon\theta) + \frac{1}{2\theta^2}\left(1-2\theta K_1(2\theta)\right) + \frac{1}{8}G_{1,3}^{2,1}\left(\theta^2\bigg|
        \begin{array}{c}
            \frac{3}{2} \\
            0,1,\frac{1}{2} \\
        \end{array}
        \right) + \mathrm{O}(\epsilon) \,,
    \end{aligned}
    \label{eq:cosine_term}
\end{equation}
where 
\begin{equation}
    \hat{f}_\epsilon^{(2)}(\w^2) \;\equiv\; \frac{1}{\sqrt{\w^2 + \epsilon^2}\sqrt{\w^2 + 4}} - 1 + \frac{\sqrt{\w^2 + \epsilon^2}}{2} \left(\sqrt{\w^2 + 4} - \sqrt{\w^2 + \epsilon^2}\right)\,,
    \label{eq:lo_regularized}
\end{equation}
is the infrared (IR)-regularized kernel function. For later use, it is convenient to introduce the analytical result of the first integral in~\eqref{eq:cosine_term},
\begin{equation}
    I_\epsilon(\theta) \;=\; \int_0^\infty \frac{d\w}{\w^2+\epsilon^2}\frac{\cos(\w\theta)}{\sqrt{\w^2+4}} \;=\; \frac{\pi}{4\epsilon} + \frac{1}{8}G_{1,3}^{2,1}\left(\theta^2\bigg|
    \begin{array}{c}
       \frac{3}{2} \\
       0,1,\frac{1}{2} \\
    \end{array}
    \right) + \mathrm{O}(\epsilon) \,.
    \label{eq:cosine_term_partial}
\end{equation}
The limits of Eq.~\eqref{eq:lo_tmr_ana} were also studied in~\cite{DellaMorte:2017dyu}; for small Euclidean times we find
\begin{equation}
    \frac{m_\ell^2}{16\pi^2}\tilde{f}^{(2)}(\T) \;\stackrel{\T \ll 1}{=}\; \sum_{\substack{ n \geq 4 \\ n\ \mathrm{even} }}\frac{\T^n}{n!}\left(A_n + B_n\left(\gamma_E + \ln \T\right)\right)\,,
    \label{eq:lo_tmr_small}
\end{equation}
where $A_n,\,B_n\in \mathbb{Q}$. The $\hat{t}\gg1$ limit of Eq.~\eqref{eq:lo_tmr_ana} shows the expected quadratic growth of the time kernel,
\begin{equation}
    \frac{m_\ell^2}{16\pi^2}\tilde{f}^{(2)}(\T) \;\stackrel{\T \gg 1}{=}\; \frac{1}{8}\T^2 - \frac{\pi}{4}\T + \gamma_E + \ln\T - \frac{1}{4} + \frac{1}{2\T^2} - e^{-2\T}\sqrt{\frac{\pi}{\T}}\left(\frac{1}{8}+\mathrm{O}\left(\T^{-1}\right)\right)\,.
    \label{eq:lo_tmr_large}
\end{equation}
The exponentially decaying piece of~\eqref{eq:lo_tmr_large} can be matched to the expansion in~\eqref{eq:lo_tmr_small} to maintain high precision across all Euclidean times.

\subsection*{Next-to-leading-order (a) time kernel}

The time kernel for NLOa was first addressed in Ref.~\cite{Balzani:2024gmu}. The integral in~\eqref{eq:timekernel_i} does not admit a closed-form solution for the considerably more complex $\hat{f}^{(4a)}$ (see Eqs.~\eqref{eq:nlo_a_kernel_def},~\eqref{eq:F4_def}, and~\eqref{eq:nlo_a_Rn_def}). The procedure followed in~\cite{Balzani:2024gmu} is to split the integral in a convenient way that allows for a formal expansion around small Euclidean times.

Defining the Taylor series of a function $h(x)$ around $x_0$ as $\Taylor{x}{x_0}{h(x)}$, we write
\begin{equation}
    \frac{m_\ell^2}{8\pi^2}\tilde{f}^{(4a)}(\T) \;\stackrel{\T \ll 1}{=}\; \int_0^{\frac{1-\T}{\sqrt{\T}}}\frac{d\w}{\w}\hat{f}^{(4a)}(\w^2)\Taylor{\w\T}{0}{g(\w\T)} + \int_{\frac{1-\T}{\sqrt{\T}}}^\infty\frac{d\w}{\w}\Taylor{\w}{\infty}{\hat{f}^{(4a)}(\w^2)}g(\w\T)\,,
\end{equation}
which can be solved analytically and, after expanding around $\T=0$, yields the
final result
\begin{equation}
    \frac{m_\ell^2}{16\pi^2}\tilde{f}^{(4a)}(\T) \;\stackrel{\T \ll 1}{=}\; \sum_{\substack{ n \geq 4 \\ n\ \mathrm{even} }}\frac{\T^n}{n!}\left(a_n + b_n\pi^2 + c_n\left(\gamma_E + \ln \T\right) + d_n{\left(\gamma_E + \ln \T\right)}^2\right)\,.
    \label{eq:nlo_a_tmr_small}
\end{equation}
See Ref.~\cite{Balzani:2024gmu} for the analytical expressions of $a_n$, $b_n$, $c_n$, and $d_n$. To explore the $\T\gg1$ limit, we again write $g(u)=u^2-2+2\cos u$. The large-time expansion is dominated by the terms multiplying $u^2-2$, which can largely be handled analytically, while the terms multiplying the cosine are exponentially suppressed in this limit due to the singularities of the integrand at $\w=\pm2i$. Ref.~\cite{Balzani:2024gmu} proposes a rotation of the integration contour by $\pm\pi/2$, after applying the exponential decomposition of the cosine and substituting $\w\to \pm iw$ to make the exponential decay explicit. The resulting integral is then evaluated to obtain the numerical coefficients of the exponentially suppressed piece. The final result has the following structure:
\begin{equation}
    \begin{aligned}
            \frac{m_\ell^2}{16\pi^2}\tilde{f}^{(4a)}&(\T) \;\stackrel{\T \gg 1}{=}\; 
            \frac{\T^{2}}{2}\left(\frac{197}{144} + \frac{\pi^{2}}{12} - \frac{\pi^{2}\ln 2}{2} + \frac{3\,\zeta(3)}{4}\right)
            - \frac{\pi\,\T}{8} \\
            & + \left(\ln\T + \gamma_{E}\right)\left(1 - \frac{5}{12\,\T^{2}}\right)+ \frac{653}{216} - \frac{127\,\pi^{2}}{144} - \frac{7\,\zeta(3)}{4} + \frac{7\,\pi^{2}\ln 2}{6} \\
            & + \frac{1}{\T}\left(-\frac{\pi}{2}+\mathrm{O}\left(\T^{-2}\right)\right) + \frac{1}{\T^2}\left(\frac{209}{180}+\mathrm{O}\left(\T^{-2}\right)\right) \\
            & + e^{-2\T}\left\{-\frac{\pi^2}{4}+\mathrm{O}\left(\T^{-1}\right) + \sqrt{\frac{\pi}{\T}}\left[\frac{95}{144}+\mathrm{O}\left(\T^{-1}\right) + \frac{\ln\T}{\T}\left(\frac{1}{2}+\mathrm{O}\left(\T^{-1}\right)\right)\right]\right\}\,.
    \end{aligned}
    \label{eq:nlo_a_tmr_large}
\end{equation}
Similarly to the LO case, the suppressed pieces of~\eqref{eq:nlo_a_tmr_large} can be matched to~\eqref{eq:nlo_a_tmr_small} to ensure a smooth interpolation across the entire Euclidean time range. Denoting by $\mathcal{S}^{(4a)}$ the suppressed piece of this time kernel, i.e., the last two lines of~\eqref{eq:nlo_a_tmr_large}, we expand it as
\begin{equation}
    \begin{aligned}
        \mathcal{S}^{(4a)} \;\stackrel{\T\gg1}{=}\; & \frac{1}{\T}\sum_{n\geq0}\alpha_n{\left(\frac{\T_0^2}{\T^2}-1\right)}^n + \frac{1}{\T^2}\sum_{n\geq0}\beta_n{\left(\frac{\T_0^2}{\T^2}-1\right)}^n + e^{-2\T}\sum_{n\geq0}\gamma_n{\left(\frac{\T_0}{\T}-1\right)}^n \\
        & + \frac{e^{-2\T}}{\sqrt{\T}}\ln\T\sum_{n\geq0}\delta_n{\left(\frac{\T_0}{\T}-1\right)}^n + \frac{e^{-2\T}}{\sqrt{\T}}\sum_{n\geq0}\epsilon_n{\left(\frac{\T_0}{\T}-1\right)}^n \,,
    \end{aligned}
\end{equation}
where the numerical values of these coefficients for a specific $\T_0$ have been computed in~\cite{Balzani:2024gmu}.

%% file: sections/NLOb.tex
\section{Time kernel for NLOb}\label{sec:NLOb}

Substituting Eqs.~\eqref{eq:nlo_b_kernel_def} and~\eqref{eq:loop_func} into~\eqref{eq:timekernel_i}, the time kernel for diagram set NLOb can be written as
\begin{equation}
    \Tilde{f}^{(4b)}(\hat{t}) \;=\; \sum_{\ell^\prime \neq \ell}\Tilde{f}^{(4b)}_{\ell^\prime}(\hat{t})\,,
\end{equation}
where, as before, $\T = m_\ell t$ and
\begin{equation}
    \frac{m_\ell^2}{16\pi^2}\Tilde{f}^{(4b)}_{\ell^\prime}(\hat{t}) \;=\; \int_0^\infty \frac{d\w}{\w}\hat{f}^{(2)}(\w^2) F(\w^2;M^2) g(\w\hat{t})\,,  
    \label{eq:nlo_b_tmr_def} 
\end{equation}
where we have defined $M \equiv \hat{m}_{\ell^\prime} = m_{\ell^\prime}/m_\ell$. 

Due to the large hierarchy between the masses of the different lepton flavors, the ratio $M$ between internal and external line masses is expected to take either very large or very small values. In the case $M\gg1$, the Appelquist--Carazzone decoupling theorem~\cite{Appelquist:1974tg} leads us to expect a strong suppression at the level of the time kernel, i.e., $\tilde{f}^{(4b)}_{\ell^\prime} = \mathrm{O}(1/m_{\ell^\prime}^2)$ (see App.~\ref{app:NLOb_largeLoop} for further discussion). We therefore focus on the limit $M\ll1$, where we assume that an expansion around $M=0$ is sufficiently well-behaved for any realistic scenario.

In what follows, we apply the ideas of~\cite{Balzani:2024gmu} to describe this time kernel across different limits of the Euclidean time. We will show that the new energy scale entering through the internal loop complicates the interpolation, as some contributions to the time kernel scale with the internal energy scale $M\T = m_{\ell^\prime}t$ rather than the expected $\T = m_\ell t$. In practice, this is resolved by introducing a new intermediate region where $\T\gg1$ and $M\T = m_{\ell^\prime}t \ll 1$ can be assumed.

\subsection*{Small-time region (\texorpdfstring{$M\T \ll \T \ll1$}{Mt << t << 1})}

We first focus on the region of small Euclidean time, where we propose a splitting of the integral in~\eqref{eq:nlo_b_tmr_def} that formally allows for an expansion around $\T\ll1$ and $M\ll1$:
\begin{equation}
    \begin{aligned}
        \frac{m_\ell^2}{16\pi^2}\Tilde{f}_{\ell^\prime}^{(4b)}(\T) \;\stackrel{\T \ll 1}{=}\; & \int_0^\frac{\sqrt{M}}{1-M} \frac{d\w}{\w} \Taylor{\w}{0}{\hat{f}^{(2)}(\w^2)g(\w\T)}F(\w^2;M^2) \\
        &+ \int_\frac{\sqrt{M}}{1-M}^\infty \frac{d\w}{\w}\hat{f}^{(2)}(\w^2)g(\w\T)\Taylor{M}{0}{F\left(\w^2;M^2\right)}\,.
    \end{aligned}
    \label{eq:NLOb_M_spliting}
\end{equation}
The first term of~\eqref{eq:NLOb_M_spliting} can be integrated straightforwardly via the change of variables $\w\to\beta=\sqrt{1+4M^2/\w^2}$. In the regime $\T\ll1$, the second term in~\eqref{eq:NLOb_M_spliting} can be rewritten as
\begin{equation}
    \begin{aligned}
            & \int_\frac{\sqrt{M}}{1-M}^\frac{1-\T}{\sqrt{\T}} \frac{d\w}{\w}\hat{f}^{(2)}(\w^2) \Taylor{\w\T}{0}{g(\w\T)}\Taylor{M}{0}{F\left(\w^2;M^2\right)} \\
            + &\int_\frac{1-\T}{\sqrt{\T}}^\infty \frac{d\w }{\w}\Taylor{\w}{\infty}{\hat{f}^{(2)}(\w^2)} g(\w\T)\Taylor{M}{0}{F\left(\w^2;M^2\right)}\,.
    \end{aligned}
    \label{eq:NLOb_t_spliting}
\end{equation}
Both terms in Eq.~\eqref{eq:NLOb_t_spliting} can now be solved analytically. The closed-form solutions of Eqs.~\eqref{eq:NLOb_M_spliting} and~\eqref{eq:NLOb_t_spliting} are then expanded around $\T\ll1$; one finds that the expanded series contains in general odd, even, and half-integer powers of $\T$, and converges poorly in isolation. After combining all these contributions, all odd and half-integer powers of $\T$ cancel, yielding a final result with good convergence:
\begin{equation}
        \frac{m_\ell^2}{16\pi^2}\Tilde{f}_{\ell^\prime}^{(4b)} (\T) \;\stackrel{\T \ll 1}{=}\; \sum_{\substack{n\geq4\\n\ \mathrm{even}}}\sum_{m\geq0}\frac{\T^n}{n!}M^m\left(e_{nm} + f_{nm}\pi^2 + g_{nm}\left(\gamma_E+\ln\T\right) + h_{nm}{\left(\gamma_E+\ln\T\right)}^2\right)\,.
        \label{eq:nlo_b_tmr_small}
\end{equation}
In practice, we have computed the coefficients in~\eqref{eq:nlo_b_tmr_small} up to $\mathrm{O}(\T^{30})$ and $\mathrm{O}(M^8)$; see Tabs.~\ref{tab:NLOb_coef_e},~\ref{tab:NLOb_coef_g} and~\ref{tab:NLOb_coef_f_h}.

\subsection*{Intermediate region (\texorpdfstring{$M\T \ll 1 \ll \T$}{Mt << 1 << t})}

This is the most challenging region for NLOb, as it requires the correct identification and separation of contributions with different asymptotic behaviors, and remains relevant for $a_\ell^{\mathrm{hvp,\,nlo(b)}}$ with heavy external lines. We identify three distinct behaviors: the dominant and exponentially suppressed pieces in the $\T\gg1$ limit, labeled $\mathcal{D}$ and $\mathcal{S}$ respectively, and a piece that scales with $M\T$, labeled $\mathcal{E}$.

It is convenient to rewrite the time kernel in the following way:
\begin{equation}
    \begin{aligned}
        \frac{m_\ell^2}{16\pi^2}\Tilde{f}_{\ell^\prime}^{(4b)} (\T) \;=\; & \underbrace{\int_0^\infty\frac{d\w}{\w}\hat{f}^{(2)}(\w^2)g(\w\T)\left(-\frac{5}{9}+\frac{4M^2}{3\w^2}\right)}_{\mathcal{I}^{(4b)}_{\{a\}}(\T)}\\
        & + \underbrace{\int_0^\infty\frac{d\w}{\w}\left[\hat{f}^{(2)}(\w^2)\left(\w^2\T^2-2\right)\left(\frac{\beta^2}{6}-\frac{1}{2}\right)\beta\ln\frac{\beta-1}{\beta+1}-\cos\w\T\,\mathcal{R}\right]}_{\mathcal{I}^{(4b)}_{\{b\}}(\T)}\\
        & + \underbrace{\int_0^{2M}dw\,e^{-w\T}F_{0;2M} + \int_{2M}^2dw\,e^{-w\T}F_{2M;2} + \int_{2}^\infty dw\,e^{-w\T}F_{2;\infty}}_{\mathcal{I}^{(4b)}_{\{c\}}(\T)}\,,
    \end{aligned}
    \label{eq:nlo_b_separation}
\end{equation}
where $w=i\w$, and we have introduced
\begin{equation}
    \mathcal{R} \;=\; \mathcal{R}(\w;M) \;=\; \frac{4 M^2}{3 \w ^3}-\frac{8 M^2}{3 \w ^2}+\frac{5}{18 \w}\left(9 M^2-2\right)-\frac{2}{9}\left(6 M^2-5\right)\,,
    \label{eq:nlo_b_regular}
\end{equation}
to regularize the second and third lines. In the last line we have rotated the integration contour by $\pm\pi/2$ and deformed it around the poles to make the exponential decay explicit; the details and derivation of the functions $F_{0;2M}$, $F_{2M;2}$, and $F_{2;\infty}$ are given in App.~\ref{app:NLOb_sup}.

By rewriting $\tilde{f}^{(4b)}_{\ell^\prime}$ as in~\eqref{eq:nlo_b_separation}, we separate the integral into three finite pieces that can be studied independently. Integral $\mathcal{I}^{(4b)}_{\{a\}}(\T)$ admits a closed-form solution: the first term yields $-10/9$ times the LO result~\eqref{eq:lo_tmr_ana}. For the second term, we write again $g(u)=u^2-2+2\cos u$; the polynomial pieces are solved analytically and the cosine term is obtained by integrating Eq.~\eqref{eq:cosine_term_partial} twice, yielding
\begin{equation}
    \mathcal{I}^{(4b)}_{\{a\}}(\T) \;=\; \mathcal{D}^{(4b)}_{\{a\}}(\T) + \mathcal{S}^{(4b)}_{\{a\}}(\T)\,,
\end{equation}
where
\begin{equation}
    \begin{aligned}
        \mathcal{D}^{(4b)}_{\{a\}}(\T) \;=\; &\frac{5}{18} - \frac{10}{9} (\ln \T+\gamma_E ) + \left(\frac{11}{9} + \frac{4}{3} (\ln \T+\gamma_E )\right)M^2 - \frac{5}{9 \T^2} + \pi\left(\frac{5}{18}-\frac{5}{4} M^2\right)\T \\
        & + \left(-\frac{5}{36} + \left(\frac{7}{3}-\frac{4}{3} (\ln \T+\gamma_E )\right)M^2\right)\T^2 + \frac{1}{9} \pi  M^2 \T^3\,, \\
        \mathcal{S}^{(4b)}_{\{a\}}(\T) \;=\; & - \pi\left(\frac{5}{18}-\frac{5}{4} M^2\right)\T - \frac{1}{9} \pi  M^2 \T^3 + \frac{M^2}{9} \left(12-\T^2\right) K_0(2 \T) \\
        & + \frac{1}{18 \T}\left(M^2 \T^2+20\right)K_1(2 \T) + \frac{1}{72}\left(M^2 \left(45-4 \T^2\right)-10\right) G_{1,3}^{2,1}\left(\T^2\bigg|
        \begin{array}{c}
            \frac{3}{2} \\
            0,1,\frac{1}{2} \\
        \end{array}
        \right) \,.
    \end{aligned}
    \label{eq:nlo_b_a_sol}
\end{equation}
For $\mathcal{I}^{(4b)}_{\{b\}}$, we split the integral and expand the integrand around $M\ll1$ as in~\eqref{eq:NLOb_M_spliting}, then solve analytically and expand once more around $M\ll1$. The result contributes entirely to the dominant part of the expansion, and we therefore identify $\mathcal{I}^{(4b)}_{\{b\}} = \mathcal{D}^{(4b)}_{\{b\}}$, where
\begin{equation}
    \begin{aligned}
        \mathcal{D}_{\{b\}}^{(4b)}(\T) \;=\; & \frac{46}{27}+\frac{10}{9}\gamma_E-\frac{1}{18} (7+24 \gamma_E ) M^2-\frac{179 M^4}{300}-\frac{173 M^6}{4410}-\frac{997 M^8}{105840} \\
        & + \left(\frac{M^8}{42}+\frac{4 M^6}{63}+\frac{2 M^4}{5}-2 M^2+\frac{13}{9}\right) \ln M + \frac{2}{3}\ln^2M + \left(\frac{10}{9}-\frac{4 M^2}{3}\right)\ln\T\\
        &+ \pi ^2 \left(\frac{1}{9}-\frac{3}{64 M}-\frac{15 M}{32}+\frac{35 M^3}{192}\right) - \pi\left(\frac{5}{18}-\frac{5}{4} M^2\right)\T \\
        & + \left(-\frac{5}{24}+\frac{\pi ^2 M}{8}+\frac{1}{6} (8 \gamma_E-5) M^2-\frac{5 \pi ^2 M^3}{8}+\frac{1}{18} \left(44+3 \pi ^2\right) M^4-\frac{109 M^6}{450}\right. \\
        & \left.-\frac{69 M^8}{1960} + \left(-\frac{1}{6}+2 M^2-\frac{7 M^4}{3}+\frac{4 M^6}{15}+\frac{M^8}{14}\right) \ln M + M^4 \ln^2M \right.\\
        &\left.+ \frac{4 M^2}{3}\ln\T\right)\T^2 -\frac{1}{9} \pi  M^2\T^3 + \mathrm{O}(M^{10})\,.
    \end{aligned}
    \label{eq:nlo_b_b_sol}
\end{equation}
The last piece in~\eqref{eq:nlo_b_separation} does not contribute to the dominant behavior; we have therefore already encountered all terms contributing to $\mathcal{D}^{(4b)}(\T)$ as $\T\to\infty$:
\begin{equation}
    \mathcal{D}^{(4b)}(\T) \;=\; \mathcal{D}^{(4b)}_{\{a\}}(\T) + \mathcal{D}^{(4b)}_{\{b\}}(\T)\,.
    \label{eq:nlo_b_dom}
\end{equation}
Note that the linear and cubic dependencies on $\T$ of Eqs.~\eqref{eq:nlo_b_a_sol} and~\eqref{eq:nlo_b_b_sol} will exactly cancel after their addition in~\eqref{eq:nlo_b_dom}.

The main challenge lies in computing $\mathcal{I}^{(4b)}_{\{c\}}$. Classifying the terms in $\mathcal{I}^{(4b)}_{\{c\}}$ by their asymptotic behavior, we
write $\mathcal{I}_{\{c\}}^{(4b)}=\mathcal{I}_{\{c;1\}}^{(4b)}+\mathcal{I}_{\{c;2\}}^{(4b)}+\mathcal{I}_{\{c;3\}}^{(4b)}$, where
\begin{equation}
    \begin{aligned}
            \mathcal{I}^{(4b)}_{\{c;1\}}(\T) \;=\; & \int_0^{2M}dw\,e^{-w\T} F_{0;2M}(w;M) + \int_{2M}^\infty dw\,e^{-w\T} F_{2M;\infty}(w;M)\,,\\
            \mathcal{I}^{(4b)}_{\{c;2\}}(\T) \;=\; & \int_2^\infty dw\,e^{-w\T} \left(F_{2;\infty}(w;M)-F_{2M;\infty}(w;M)\right)\,,\\
            \mathcal{I}^{(4b)}_{\{c;3\}}(\T) \;=\; & \int_{2M}^2dw\,e^{-w\T} \left(F_{2M;2}(w;M)-F_{2M;\infty}(w;M)\right)\,,
    \end{aligned}
    \label{eq:split_c}
\end{equation}
and $F_{2M;\infty}$ denotes the piece common to $F_{2M;2}$ and $F_{2;\infty}$ (see Eq.~\eqref{eq:nlo_b_2Minf_def}). Below we evaluate
$\mathcal{I}_{\{c;1\}}^{(4b)}$, $\mathcal{I}_{\{c;2\}}^{(4b)}$ and $\mathcal{I}_{\{c;3\}}^{(4b)}$ one by one.

The change of variables $w\to M\,w$ in $\mathcal{I}^{(4b)}_{\{c;1\}}$ reveals that this piece scales with the internal loop mass, i.e., with $M\T$. We find
\begin{equation}
    \mathcal{I}^{(4b)}_{\{c;1\}}(\T) \;=\; \int_0^2dw\,e^{-w (M \T)}\overline{F}_{0;2}(w;M) +  \int_2^\infty dw\,e^{-w (M \T)}\overline{F}_{2;\infty}(w;M)\,,
    \label{eq:c_1_def}
\end{equation}
with 
\begin{equation}
    \begin{aligned}
        \overline{F}_{0;2}(w;M) \;=\;& \overline{F}_{0;2}^{(0)}(w)+M^2\overline{F}_{0;2}^{(2)}(w)\,, \\
        \overline{F}_{2;\infty}(w;M) \;=\;&\overline{F}_{2;\infty}^{(0)}(w)+M^2\overline{F}_{2;\infty}^{(2)}(w)\,,
    \end{aligned}
\end{equation}
where $\overline{F}_{0;2}^{(0)}$, $\overline{F}_{0;2}^{(2)}$, $\overline{F}_{2;\infty}^{(0)}$, and $\overline{F}_{2;\infty}^{(2)}$ are independent of $M$ (see Eq.~\eqref{eq:nlo_b_Mw_def}). To solve~\eqref{eq:c_1_def}, it is convenient to split the integration according to
\begin{equation}
    \begin{aligned}
        \mathcal{I}^{(4b)}_{\{c;1\}}(\T) \;=\; & \int_0^2dw\,\Taylor{w\bar{t}}{0}{e^{-w \bar{t}}}\overline{F}_{0;2}(w;M) + \int_2^\frac{1-\bar{t}}{\sqrt{\bar{t}}} dw\,\Taylor{w\bar{t}}{0}{e^{-w\bar{t}}}\overline{F}_{2;\infty}(w;M)\\
        & + \int_\frac{1-\bar{t}}{\sqrt{\bar{t}}}^\infty dw\,e^{-w\bar{t}}\Taylor{w}{\infty}{\overline{F}_{2;\infty}(w;M)} \,,
    \end{aligned}
    \label{eq:c_1_sol}
\end{equation}
where $\bar{t}\equiv M\T\ll1$.

We defer the evaluation of~\eqref{eq:c_1_sol} for now, as it shares its scaling behavior with another term; we return to it below.

We explore the asymptotic behavior of $\mathcal{I}^{(4b)}_{\{c;2\}}$ by expanding the integrand around the lower integration limit:
\begin{equation}
    \mathcal{I}^{(4b)}_{\{c;2\}}(\T) \;\stackrel{\T\gg1}{=}\; e^{-2 \T}\sqrt{\frac{\pi }{\T}}  \left(-\frac{1}{6} \ln\frac{2}{M}+\mathrm{O}(\T^{-1})\right)\,,
\end{equation}
which shares the same asymptotic behavior as $\mathcal{S}^{(4b)}_{\{a\}}$ in~\eqref{eq:nlo_b_a_sol}. We combine them and expand around an intermediate point $\T_0$, enforcing the correct asymptotic behavior:
\begin{equation}
    \mathcal{S}_1^{(4b)}(\T) \;=\; e^{-2\T}\sqrt{\frac{\pi}{\T}}\sum_{n,m\geq0}\alpha_{nm}M^m{\left(\frac{\T_0}{\T}-1\right)}^n \stackrel{\T\gg1}{=} \mathcal{I}^{(4b)}_{\{c;2\}}(\T) + \mathcal{S}^{(4b)}_{\{a\}}(\T) \,.
\end{equation}
The most involved integral is $\mathcal{I}^{(4b)}_{\{c;3\}}$, which is particularly challenging as it simultaneously encompasses contributions with different scaling behaviors. More precisely, the lower integration limit contributes to $\mathcal{E}$, while the upper limit yields an exponentially suppressed contribution to $\mathcal{S}$. To isolate the contributions with different scaling, we again perform $w\to Mw$ and write
\begin{equation}
    \begin{aligned}
        \mathcal{I}^{(4b)}_{\{c;3\}}(\T) \;=\; & \frac{1}{M}\int_2^{2/M}dw\,e^{-w\bar{t}}\,\overline{F}_{2;2/M} \;=\;  \mathcal{I}^{(4b)}_{\{c;3;1\}}(\T) + \mathcal{I}^{(4b)}_{\{c;3;2\}}(\T) +  \mathcal{I}^{(4b)}_{\{c;3;3\}}(\T) \\
        \;=\; & \frac{1}{M}\int_2^{\infty}dw\,e^{-w\bar{t}}\,\Taylor{M}{0}{\overline{F}_{2;2/M}} - \frac{1}{M}\int_{2/M}^{\infty}dw\,e^{-w\bar{t}}\,\Taylor{M}{0}{\overline{F}_{2;2/M}} \\
        & + \frac{1}{M}\int_2^{2/M}dw\,e^{-w\bar{t}}\left(\overline{F}_{2;2/M}-\Taylor{M}{0}{\overline{F}_{2;2/M}}\right)\,,
    \end{aligned}
\end{equation}
where
\begin{equation}
    \overline{F}_{2;2/M} \;=\; \overline{F}_{2;2/M}(w;M) \;=\; \frac{\pi}{3 w^5} \left(w^2+2\right) \sqrt{\frac{w^2-4}{4-M^2 w^2}} \left(2 - 4 M^2 w^2 + M^4 w^4\right)\,.
\end{equation}
The integral $\mathcal{I}^{(4b)}_{\{c;3;1\}}$ clearly scales with $\bar{t}=M\T$ and, after expanding around $\bar{t}\ll1$, can be solved analytically. We present the polynomial form of this contribution combined with $\mathcal{I}^{(4b)}_{\{c;1\}}$, which shares the same scaling:
\begin{equation}
    \begin{aligned}
        \mathcal{E}^{(4b)}(\T) 
        \;=\; & \sum_{\substack{n,m\geq0\\n,m\ \mathrm{even}}}\frac{{(M\T)}^n}{n!}M^m\left[a^{(M)}_{nm} + b^{(M)}_{nm}\pi^2 + c^{(M)}_{nm}\left(\gamma_E+\ln(M\T)\right) \right.\\
        & \left. + d^{(M)}_{nm}{\left(\gamma_E+\ln(M\T)\right)}^2 + \pi\T\left(e^{(M)}_{nm} + f^{(M)}_{nm}\left(\gamma_E+\ln(M\T)\right)\right)\right] + \tilde{\mathcal{E}}^{(4b)}(\T) \\
        \;\stackrel{M\T\ll1}{=}\; & \mathcal{I}^{(4b)}_{\{c;1\}}(\T) + \mathcal{I}^{(4b)}_{\{c;3;1\}}(\T) - \mathcal{S}^{(4b)}_0(\T) \,,
    \end{aligned}
\end{equation}
where the coefficients $a^{(M)}_{nm}$, $b^{(M)}_{nm}$, $c^{(M)}_{nm}$, $d^{(M)}_{nm}$, $e^{(M)}_{nm}$ and $f^{(M)}_{nm}$ are given in Tabs.~\ref{tab:NLOb_coef_aM_bM},~\ref{tab:NLOb_coef_cM_dM},~\ref{tab:NLOb_coef_eM} and~\ref{tab:NLOb_coef_fM} in App.~\ref{app:tables}. Here $\tilde{\mathcal{E}}^{(4b)}$ stands for the off-diagonal contribution
\begin{equation}
    \begin{aligned}
        \tilde{\mathcal{E}}^{(4b)}(\T) \;=\; & \frac{\pi ^2}{M}\left(\frac{3}{64}+\frac{15 M^2}{32}-\frac{35 M^4}{192}+\left(\frac{5 M^2}{8}-\frac{1}{8}\right) {(M \T)}^2-\frac{1}{36} {(M \T)}^4\right) \\
        & + \frac{2}{3 \T^2}(1-(\ln (M \T)+\gamma_E ))\,,\\
    \end{aligned}
\end{equation}
while $\mathcal{S}^{(4b)}_0$ denotes the suppressed piece
\begin{equation}
        \mathcal{S}^{(4b)}_0(\T) \;=\; \pi  \left(-\frac{5}{8 \T}-\frac{21 M^4}{512 \T}-\frac{33 M^6}{4096 \T}+\frac{35}{192 \T^3}-\frac{99 M^4}{8192 \T^3}+\frac{21}{128 \T^5}+\frac{1485}{2048 \T^7}\right)\,.
\end{equation}
Integral $\mathcal{I}^{(4b)}_{\{c;3;2\}}(\T)$ is clearly exponentially suppressed; expanding the integrand around the lower integration limit, we obtain
\begin{equation}
    \mathcal{I}^{(4b)}_{\{c;3;2\}}(\T) \;\stackrel{\T\gg1}{=}\; e^{-2\T}\frac{\pi}{\T} \left(\frac{5}{1536} +\mathrm{O}(M^4)+\mathrm{O}(\T^{-1})\right)\,.
\end{equation}
We then expand around $\T_0$ and define
\begin{equation}
    \mathcal{S}_2^{(4b)}(\T) \;=\; e^{-2\T}\frac{\pi}{\T}\sum_{n,m\geq0}\beta_{nm}M^m{\left(\frac{\T_0}{\T}-1\right)}^n \;\stackrel{\T\gg1}{=}\; \mathcal{I}^{(4b)}_{\{c;3;2\}}(\T)\,.
\end{equation}
The last piece to consider, $\mathcal{I}^{(4b)}_{\{c;3;3\}}(\T)$, corresponds to the difference between the integrand expanded around $M\ll1$ and the unexpanded one. Ideally, this piece would be proportional to a high power of $M$ and thus negligible. In practice, $\overline{F}_{2;2/M}(w;M)$ has an integrable singularity, proportional to ${(4-M^2w^2)}^{-1/2}$, at the upper integration limit $w=2/M$, where its expansion around $M=0$ breaks down, making this contribution non-perturbative in $M$. Unlike $\mathcal{S}^{(4b)}_1$ and $\mathcal{S}^{(4b)}_2$, the expansion for this piece converges poorly. Nevertheless, it is small enough that a rough approximation suffices, and we write
\begin{equation}
    \begin{aligned}
        \mathcal{S}^{(4b)}_{\{\mathrm{pole}\}}(\T) \;=\; & \pi e^{-2\T}\sqrt{\frac{\pi}{\T}}\sum_{n,m\geq0}\gamma_{nm}M^m{\left(\frac{\T_{\mathrm{pole}}}{\T}-1\right)}^n + \frac{\pi}{\T^5}\left(\frac{15015}{2048\T^4}+\frac{2149875}{16384 \T^{6}}\right.\\
        & \left.- M^4\left(\frac{429}{16384}+\frac{20475}{131072 \T^2}+\frac{240975}{131072 \T^4}+\frac{151091325}{4194304 \T^{6}}\right)\right) \;\stackrel{\T\gg1}{\approx}\; \mathcal{I}^{(4b)}_{\{c;3;3\}}(\T)\,,
    \end{aligned}
\end{equation}
where we expand around a separate point $\T_{\mathrm{pole}}$.

Finally, combining all the contributions derived above, the time kernel for NLOb in this region reads
\begin{equation}
    \frac{m_\ell^2}{16\pi^2}\tilde{f}^{(4b)}_{\ell^\prime}(\T) \;\stackrel{M\T\ll1\ll\T}{=}\; \mathcal{E}^{(4b)}(\T) + \mathcal{D}^{(4b)}(\T) + \mathcal{S}_0^{(4b)}(\T) + \mathcal{S}_1^{(4b)}(\T) + \mathcal{S}_2^{(4b)}(\T) + \mathcal{S}_{\{\mathrm{pole}\}}^{(4b)}(\T)\,.
    \label{eq:nlo_b_intermediate_sol}
\end{equation}
We set $\T_0=5.0$ and $\T_{\mathrm{pole}}=4.0$; the corresponding values of $\alpha_{nm}$, $\beta_{nm}$, and $\gamma_{nm}$ are listed in Tabs.~\ref{tab:NLOb_coef_alpha} and~\ref{tab:NLOb_coef_beta_gamma}.

\subsection*{Asymptotic region (\texorpdfstring{$1 \ll M\T \ll \T$}{1 << Mt << t})}

In most realistic scenarios, this region is so far off the bulk of the integrand that it can safely be regarded as irrelevant. Still, we study this region for completeness. In this limit, all pieces in the integrand have reached their asymptotic behavior. We can also neglect the terms suppressed in $\T$ in~\eqref{eq:nlo_b_intermediate_sol}, i.e., set
\begin{equation}
    \mathcal{S}_1^{(4b)}(\T),\,\mathcal{S}_2^{(4b)}(\T),\,\mathcal{S}_{\{\mathrm{pole}\}}^{(4b)}(\T) \;\approx\; 0\,.
\end{equation}
The dominant contribution is naturally unchanged with respect to the previous region, so we make use of the dominant contribution described in~\eqref{eq:nlo_b_dom}. It only remains to study the behavior of $\mathcal{I}^{(4b)}_{\{c\}}$ in this limit. Neglecting all pieces that are strongly suppressed, we simplify
\begin{equation}
    \mathcal{I}^{(4b)}_{\{c\}}(\T) \;\stackrel{1\ll M\T}{\approx}\; \mathcal{I}^{(4b)}_{\{c;1\}}(\T) + \mathcal{I}^{(4b)}_{\{c;3;1\}}(\T)\,.
\end{equation}
We proceed as usual by exploring the asymptotic behavior of $\mathcal{I}^{(4b)}_{\{c;1\}}$ and $\mathcal{I}^{(4b)}_{\{c;3;1\}}$ in the limit $\bar{t}=M\T\gg1$ followed by an expansion around an intermediate point $\bar{t}_0$ to enforce the correct asymptotic behavior. We find
\begin{equation}
    \mathcal{S}^{(4b)}_{(M;1)}(\T) \;=\; \frac{1}{{(M\T)}^2}\sum_{n,m\geq0}\alpha^{(M)}_{nm}M^m{\left(\frac{{(\bar{t}_0)}^2}{{(M\T)}^2}-1\right)}^n \stackrel{1\ll M\T}{=}\mathcal{I}^{(4b)}_{\{c;1\}}(\T)\,,
\end{equation}
and
\begin{equation}
    \mathcal{S}^{(4b)}_{(M;2)}(\T) \;=\; \frac{e^{-2M\T}}{M}{\left(\frac{\pi}{M\T}\right)}^{3/2}\sum_{n,m\geq0}\beta^{(M)}_{nm}M^m{\left(\frac{\bar{t}_0}{M\T}-1\right)}^n \;\stackrel{1\ll M\T}{=}\; \mathcal{I}^{(4b)}_{\{c;3;1\}}(\T)\,.
\end{equation}
Finally,
\begin{equation}
    \frac{m_\ell^2}{16\pi^2}\tilde{f}^{(4b)}_{\ell^\prime}(\T) \;\stackrel{1\ll M\T}{=}\; \mathcal{D}^{(4b)}(\T) + \mathcal{S}_{(M;1)}^{(4b)}(\T) + \mathcal{S}_{(M;2)}^{(4b)}(\T)\,.
    \label{eq:nlo_b_asymptotic_sol}
\end{equation}  
We give the values of coefficients $\alpha^{(M)}_{nm}$ and $\beta^{(M)}_{nm}$ in Tabs.~\ref{tab:NLOb_coef_alphaM} and~\ref{tab:NLOb_coef_betaM} for the choice $\bar{t}_0 = 4.0$.

%% file: sections/NLOc.tex
\section{Time kernel for NLOc}\label{sec:NLOc}

In this section, we solve Eq.~\eqref{eq:timekernel_i} for diagram NLOc. This diagram involves two QCD insertions, which introduce a second Euclidean time variable into the time kernel:
\begin{equation}
    \frac{m_\ell^4}{32\pi^4}\Tilde{f}^{(4c)}\left(\hat{t}, \hat{\tau}\right) \;=\; \int_0^\infty \frac{d\w}{\w^3}\;\hat{f}^{(2)}(\w^2)\;g\left(\w\hat{t}\right)g\left(\w\hat{\tau}\right)\,.
    \label{eq:nlo_c_tmr_def}
\end{equation}
\subsection{Analytical solution}
Equation~\eqref{eq:nlo_c_tmr_def} admits a non-trivial closed-form solution. To simplify the calculation, we separate the integral into three non-divergent pieces and treat them independently:
\begin{equation}
    \begin{aligned}
        \frac{m_\ell^4}{32\pi^4}\Tilde{f}^{(4c)}\left(\hat{t}, \hat{\tau}\right) \;=\; & \underbrace{\int_0^\infty d\w\;\hat{f}^{(2)}(\w^2)\;\w\; \hat{t}^2\hat{\tau}^2}_{\mathcal{I}^{(4c)}_{\{1\}}(\hat{t},\hat{\tau})} \\
        & - 4\underbrace{\int_0^\infty d\w\;\frac{\hat{f}^{(2)}(\w^2)}{\w}\left(\hat{t}^2\sin ^2\frac{\hat{\tau} \w }{2} + \hat{\tau}^2\sin ^2\frac{\hat{t} \w }{2}\right)}_{\mathcal{I}^{(4c)}_{\{2\}}(\hat{t},\hat{\tau})} \\
        & + 16 \underbrace{\int_0^\infty d\w\;\frac{\hat{f}^{(2)}(\w^2)}{\w ^3}\sin ^2\frac{\hat{t} \w }{2}\sin ^2\frac{\hat{\tau} \w }{2}}_{\mathcal{I}^{(4c)}_{\{3\}}(\hat{t},\hat{\tau})}\, .
    \end{aligned}
\end{equation}
\subsubsection*{First integral} 

The first integral is the easiest to solve, as it simplifies considerably under the change of variables $\w\to u(\w) \equiv -1/y\left(-\w^2\right)$ with $y$ defined in Eq.~\eqref{eq:y_def},
\begin{equation}
    \mathcal{I}^{(4c)}_{\{1\}}(\hat{t},\hat{\tau}) \;=\; \frac{\hat{t}^2\hat{\tau}^2}{2}\int_0^1du\, u \;=\; \frac{\hat{t}^2\hat{\tau}^2}{4}\,.
    \label{eq:nlo_c_sol1}
\end{equation}
\subsubsection*{Second integral} 

To solve this integral, we use $\sin^2\frac{\hat{t}\w}{2} = \frac{1}{2} (1-\cos\hat{t}\w)$ (and analogously for the second term) and regularize the full expression through Eq.~\eqref{eq:lo_regularized}. The integral of interest reduces to
\begin{equation}
    \int_0^\infty d\w\frac{\hat{f}^{(2)}_\epsilon(\w^2)}{\sqrt{\w^2 + \epsilon ^2}} \left(\frac{1}{2}-\frac{1}{2}\cos\hat t\w\right)\,.
    \label{eq:nlo_c_int2}
\end{equation}
After evaluating and expanding around $\epsilon=0$, the first term in parentheses gives
\begin{equation}
    \frac{1}{8}\left(\frac{\pi }{\epsilon }+1\right)+ \frac{1}{2}\ln (\frac{\epsilon}{2}) + \mathrm{O}\left(\epsilon\right)\,,
\end{equation}
while the second term is equal to $-\frac{1}{2}\tilde{g}_\epsilon(\hat{t})$ (see Eq.~\eqref{eq:cosine_term}). All divergences in~\eqref{eq:nlo_c_int2} cancel upon combining both terms. After multiplying by the corresponding factors, we obtain
\begin{equation}
    -4\times\mathcal{I}^{(4c)}_{\{2\}}(\hat{t},\hat{\tau}) = \hat{t}^2\mathcal{A}(\hat{\tau})  + \left(\hat{t}\leftrightarrow\hat{\tau}\right)\,,
    \label{eq:nlo_c_sol2}
\end{equation}
where
\begin{equation}
    \mathcal{A}(\theta) = \frac{1}{\theta^2}-\frac{1}{2} + 2\left(\ln\theta+\gamma_E \right) - \frac{2}{\theta }K_1(2 \theta ) + \frac{1}{4}G_{1,3}^{2,1}\left(\theta^2\bigg|
    \begin{array}{c}
        \frac{3}{2} \\
        0,1,\frac{1}{2} \\
    \end{array}
    \right)\,.
    \label{eq:A_def}
\end{equation}
%
%
\subsubsection*{Third integral} 
To solve this last integral, we rewrite it as a linear combination of cosines:
\begin{equation}
    \sin ^2\frac{\hat{t} \w }{2} \sin ^2\frac{\hat{\tau}  \w }{2}=\frac{1}{8} (\cos \w  (\hat{t}-\hat{\tau} )+\cos \w  (\hat{t}+\hat{\tau} ))+\frac{1}{4} (1-\cos \hat{t} \w -\cos \hat{\tau}  \w )\,,
    \label{eq:sinsin_decomp}
\end{equation}
so that the integral of interest becomes
\begin{equation}
    \tilde{h}_\epsilon(\theta) = \int_0^\infty \frac{d\w}{{\left(\w^2 + \epsilon^2\right)}^{3/2}}\hat{f}^{(2)}_\epsilon(\w^2)\cos(\w\theta)\,,
    \label{eq:tilde_h_def}
\end{equation}
where again the regulator $\epsilon$ has been introduced, and $\theta$ takes the values $0$, $\hat{t}$, $\hat{\tau}$, $\hat{t}+\hat{\tau}$, $\hat{t}-\hat{\tau}$. The trivial case $\theta=0$ can be computed straightforwardly:
\begin{equation}
    \tilde{h}_\epsilon(0) = \frac{\pi }{8 \epsilon ^3}-\frac{1}{\epsilon ^2}+\frac{31 \pi }{64 \epsilon } + \frac{1}{2} \ln \frac{\epsilon}{2}-\frac{11}{24}+\mathrm{O}(\epsilon)\,.
    \label{eq:tilde_h_0}
\end{equation}
Introducing the definition of $\hat{f}_\epsilon$ (Eq.~\eqref{eq:lo_regularized}) into~\eqref{eq:tilde_h_def}, we can separate the problem into four different integrals. The second and fourth integrals can be related to modified Bessel functions:
\begin{equation}
    \begin{aligned}
        -\int_0^\infty d\w \frac{\cos(\w\theta) }{{\left(\w^2+\epsilon ^2\right)}^{3/2}} = & -\frac{\theta  }{\epsilon }K_1(\epsilon  \theta ) \ , \\
        -\frac{1}{2}\int_0^\infty d\w \frac{\cos(\w\theta) }{\sqrt{\w^2+\epsilon ^2}} = & -\frac{1}{2}K_0(\epsilon  \theta ) \,.
    \end{aligned}
    \label{eq:tilde_h_2_4_sol}
\end{equation}
The third term can be rewritten in terms of $I_\epsilon$ in~\eqref{eq:cosine_term_partial}:
%
%
\begin{equation}
    \frac{1}{2}\int_0^\infty d\w \frac{\sqrt{\w^2+4}}{\w^2+\epsilon ^2} \cos(\w\theta) = 2I_\epsilon(\theta) - \frac{1}{2}I_\epsilon^{\prime\prime}(\theta)\,,
\end{equation}
obtaining
\begin{equation}
    \frac{1}{2}\int_0^\infty d\w \frac{\sqrt{\w^2+4}}{\w^2+\epsilon ^2} \cos(\w\theta) = \frac{\pi }{2 \epsilon }+\frac{1}{2}K_0(2 \theta ) + \frac{1}{4} G_{1,3}^{2,1}\left(\theta ^2\bigg|
    \begin{array}{c}
     \frac{3}{2} \\
     0,1,\frac{1}{2} \\
    \end{array}
    \right)\,.
    \label{eq:tilde_h_3_sol}
\end{equation}
That leaves only the first of these four integrals. We define
\begin{equation}
    J_\epsilon(\theta) \;\equiv\; \int_0^\infty d\w\frac{\cos(\w\theta)}{{\left(\w ^2+\epsilon ^2\right)}^2 \sqrt{\w ^2+4}}\,,
\end{equation}
and solve this integral by casting it as the solution of an ordinary differential equation (ODE)\@. Upon differentiation, it is straightforward to show that
\begin{equation}
    \begin{aligned}
        & J_\epsilon^{\prime\prime\prime\prime}(\theta) - 2\epsilon^2J_\epsilon^{\prime\prime}(\theta) + \epsilon^4J_\epsilon(\theta) \;=\; K_0(2\theta)\ ,\quad J_\epsilon(0) \;=\; \frac{\pi }{8 \epsilon ^3}-\frac{\pi }{64 \epsilon }+\frac{1}{24} + \mathrm{O}(\epsilon)\,,\\
        & J_\epsilon^\prime(0) \;=\; 0\,,\quad J_\epsilon^{\prime\prime}(0) \;=\; \frac{1}{4}-\frac{\pi }{8 \epsilon }+ \mathrm{O}(\epsilon)\,,\quad J_\epsilon^{\prime\prime\prime}(0) \;=\; 0\,.
    \end{aligned}
\end{equation}
This ODE has a homogeneous solution given by
\begin{equation}
    J_h(\theta) \;=\; \frac{1}{24} \left(3 \theta ^2+1\right)+\frac{\pi }{8 \epsilon ^3}+\frac{-4 \pi  \theta ^2-\pi }{64 \epsilon } + \mathrm{O}(\epsilon)\,.
\end{equation}
The particular solution is found via the Laplace transform $J_p(\theta)=\int_0^{\infty} du\, e^{-u\theta}\Tilde{J}_p(u)$, which yields $\Tilde{J}_p(u) = \frac{\Theta(u-2)}{{(u^2-\epsilon^2)}^2\sqrt{u^2-4}}$. The regulator is no longer needed and can be set to zero, giving
\begin{equation}
    J_p(\theta) \;=\; \int_2^{\infty} d u\frac{ e^{-\theta u }}{u^4 \sqrt{u^2-4}} \;=\; \int_0^{\infty} d v \frac{e^{-\theta \sqrt{v^2+4}}}{{\left(v^2+4\right)}^{5 / 2}}\,,
\end{equation}
%
which has the following solution:
\begin{equation}
    J_p(\theta ) \;=\; \frac{1}{96} \left(4-3 \pi  \theta-4 \pi  \theta ^3 -3 G_{2,4}^{2,2}\left(\theta ^2\bigg|
    \begin{array}{c}
        1,\frac{5}{2} \\
        1,2,0,\frac{1}{2} \\
    \end{array}
    \right)\right)\,.
\end{equation}
Imposing the initial conditions on $J_h + J_p$, we obtain
\begin{equation}
    J_\epsilon(\theta) \;=\; \frac{\pi }{8 \epsilon ^3}+\frac{-4 \pi  \theta ^2-\pi }{64 \epsilon } +\frac{1}{24} - \frac{1}{32} G_{2,4}^{2,2}\left(\theta ^2\bigg|
    \begin{array}{c}
        1,\frac{5}{2} \\
        1,2,0,\frac{1}{2} \\
    \end{array}
    \right)\,.
    \label{eq:result_J_eps}
\end{equation}
Combining Eqs.~\eqref{eq:tilde_h_2_4_sol},~\eqref{eq:tilde_h_3_sol}, and~\eqref{eq:result_J_eps} we reach
\begin{equation}
    \begin{aligned}
        \tilde{h}_\epsilon(\theta) \;=\; &  \frac{\pi }{8 \epsilon ^3}-\frac{1}{\epsilon ^2}+\frac{31 \pi -4 \pi  \theta ^2}{64 \epsilon }+\frac{1}{2} \left(1-\theta ^2\right) \ln \epsilon \\
        & + \frac{1}{24} + \frac{1}{2}\gamma_E + \frac{\theta ^2}{4}(1-2\gamma_E) + \frac{1}{2} \ln \frac{\theta }{2} (1-\theta ^2) + \frac{K_0(2 \theta )}{2} \\
        & + \frac{1}{4} G_{1,3}^{2,1}\left(\theta ^2\bigg|
        \begin{array}{c}
            \frac{3}{2} \\
            0,1,\frac{1}{2} \\
        \end{array}
        \right)-\frac{1}{32} G_{2,4}^{2,2}\left(\theta ^2\bigg|
        \begin{array}{c}
            1,\frac{5}{2} \\
            1,2,0,\frac{1}{2} \\
        \end{array}
        \right)\,,
    \end{aligned}
    \label{eq:tilde_h_sol}
\end{equation}
\begin{figure}[t]
    \centering
    \includegraphics[width=0.75\textwidth]{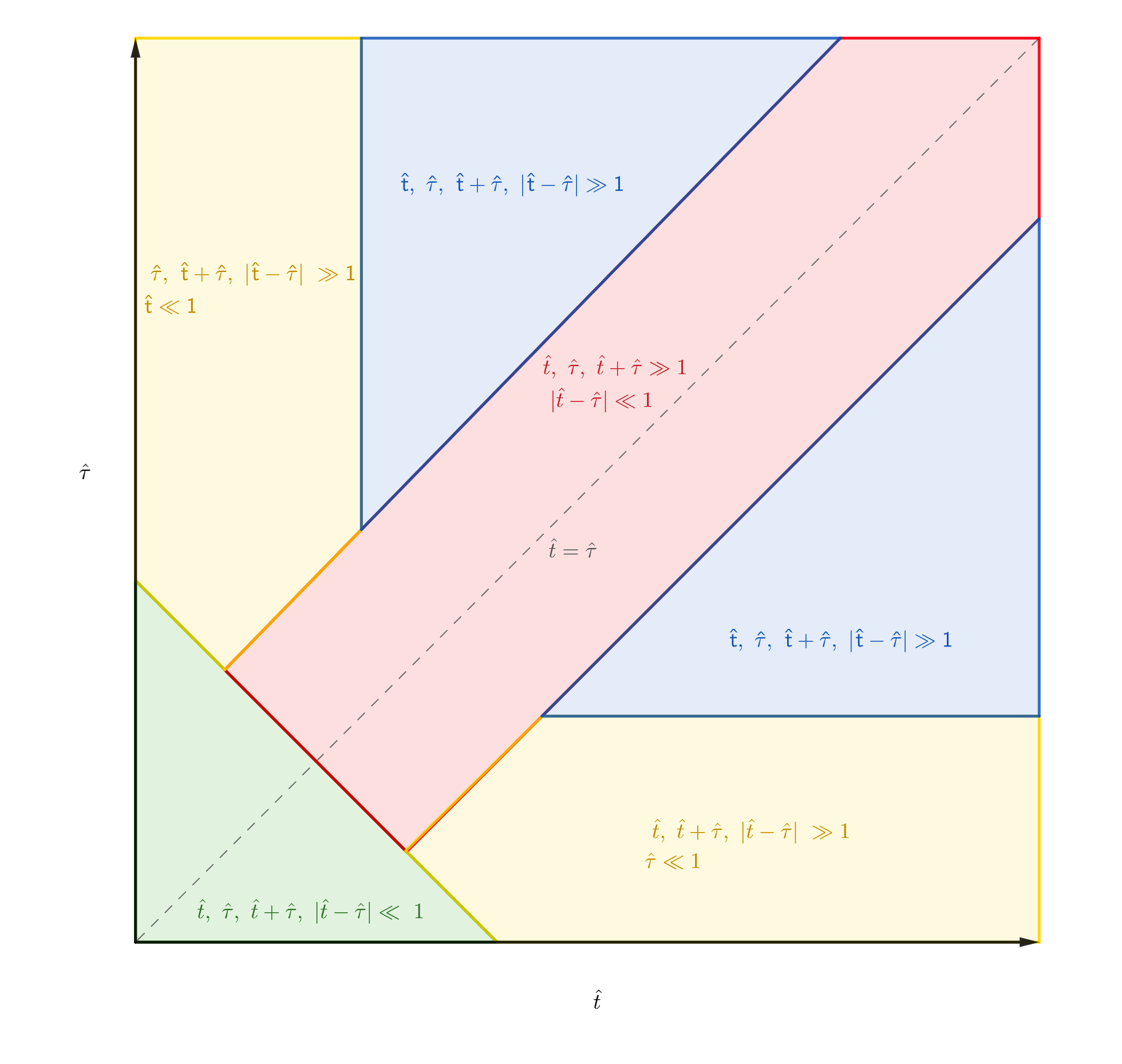}
    \caption{Schematic view of the expansion strategy for $\tilde{f}^{(4c)}$.}\label{fig:NLOc_strat}
\end{figure}
which fulfills~\eqref{eq:tilde_h_0} when $\theta\to0$. Finally, combining~\eqref{eq:tilde_h_sol} with the corresponding prefactors and dependencies in~\eqref{eq:sinsin_decomp}, all dependencies on $\epsilon$ drop out, and we can simplify to
\begin{equation}
    16\times\mathcal{I}^{(4c)}_{\{3\}}(\hat{t},\hat{\tau}) \;=\; -2 (1+\gamma_E) + \left[\sum_{\theta=(\hat{t}+\hat{\tau}),\,|\hat{t}-\hat{\tau}|}-2\sum_{\theta=\hat{t},\,\hat{\tau}}\right]\mathcal{B}(\theta)\,,
    \label{eq:nlo_c_sol3}
\end{equation}
where
\begin{equation}
    \mathcal{B}(\theta) \;=\; \left(1-\theta^2\right) \ln \theta+ K_0(2 \theta) + \frac{1}{2} G_{1,3}^{2,1}\left(\theta^2\bigg|
    \begin{array}{c}
         \frac{3}{2} \\
         0,1,\frac{1}{2} \\
    \end{array}
    \right)-\frac{1}{16} G_{2,4}^{2,2}\left(\theta^2\bigg|
    \begin{array}{c}
         1,\frac{5}{2} \\
         1,2,0,\frac{1}{2} \\
    \end{array}
    \right)\,.
    \label{eq:B_def}
\end{equation}
\subsubsection*{Closed-form solution}
The final result is obtained by combining Eqs.~\eqref{eq:nlo_c_sol1},~\eqref{eq:nlo_c_sol2}, and~\eqref{eq:nlo_c_sol3}. A compact form can be written in terms of $\mathcal{A}$ and $\mathcal{B}$, defined in~\eqref{eq:A_def} and~\eqref{eq:B_def}:
\begin{equation}
    \frac{m_\ell^4}{32\pi^4}\Tilde{f}^{(4c)}\left(\hat{t}, \hat{\tau}\right) \;=\; \frac{\hat{t}^2\hat{\tau}^2}{4} - 2(1+\gamma_E) + \hat{t}^2\mathcal{A}(\hat{\tau}) + \hat{\tau}^2\mathcal{A}(\hat{t}) + \left[\sum_{\theta=(\hat{t}+\hat{\tau}),\,|\hat{t}-\hat{\tau}|}-2\sum_{\theta=\hat{t},\,\hat{\tau}}\right]\mathcal{B}(\theta)\,.
    \label{eq:nlo_c_tmr_ana}
\end{equation}

\subsection{Suitable polynomial representation}\label{sec:NLOc_exp}

For repeated evaluation, Eq.~\eqref{eq:nlo_c_tmr_ana} is impractical, as it depends on functions that are hard to evaluate numerically. In this section, we rewrite this solution by constructing polynomial approximations to $\tilde{f}^{(4c)}$ valid across different regions of the $\hat{t}$-$\hat{\tau}$ plane.

Expanding~\eqref{eq:nlo_c_tmr_ana} around certain limits of $\hat{t}$ and $\hat{\tau}$ is not straightforward. One must carefully handle the terms depending on the difference of the two Euclidean time coordinates, i.e., $\hat{t}-\hat{\tau}$. We identify five (four up to the $\hat{t}\leftrightarrow\hat{\tau}$ symmetry) distinct regions, each admitting a different polynomial expansion. The color coding used in the following expressions is:
\begin{itemize}
    \item[] $\textcolor[rgb]{0.18,0.49,0.20}{\blacksquare} \;\equiv\;$ $\hat{t},\,\hat{\tau},\,\hat{t}+\hat{\tau},\,|\hat{t}-\hat{\tau}|\ll1$.
    \item[] $\textcolor[rgb]{0.29,0.53,0.81}{\blacksquare} \;\equiv\;$ $\hat{t},\,\hat{\tau},\,\hat{t}+\hat{\tau},\,|\hat{t}-\hat{\tau}|\gg1$.
    \item[] $\textcolor[rgb]{0.83,0.18,0.18}{\blacksquare} \;\equiv\;$ $\hat{t},\,\hat{\tau},\,\hat{t}+\hat{\tau}\gg1$ and $|\hat{t}-\hat{\tau}|\ll1$.
    \item[] $\textcolor[rgb]{0.8,0.6,0.1}{\blacksquare} \;\equiv\;$ $\hat{t},\,\hat{t}+\hat{\tau},\,|\hat{t}-\hat{\tau}|\gg1$ with $\hat{\tau}\ll1$, and its symmetric $\hat{t}\leftrightarrow\hat{\tau}$ case.
\end{itemize}
This is schematically shown in Fig.~\ref{fig:NLOc_strat}. In this context, the symmetry of $\tilde{f}^{(4c)}$ about the line $\hat{t}=\hat{\tau}$ can be exploited to ease its computation.

\subsubsection*{Small-time region (\texorpdfstring{$\hat{t},\,\hat{\tau},\,\hat{t}+\hat{\tau},\,|\hat{t}-\hat{\tau}|\ll1$}{t, tau, t+tau, |t-tau| << 1})}

This is the most straightforward of all the regions studied here, and also the most relevant, since the integrand peaks at small values of $\hat{t}$ and $\hat{\tau}$. Expanding $\mathcal{A}$ and $\mathcal{B}$ for $\theta\ll1$ and simplifying and regrouping the resulting terms, we reach
\begin{equation}
    \begin{aligned}
        \frac{m_\ell^4}{32\pi^4}\Tilde{f}^{(4c)}\left(\hat{t}, \hat{\tau}\right) \;\mathrel{\overset{\textcolor[rgb]{0.18,0.49,0.20}{\blacksquare}}{=}}\; &  \left(\hat{t}^2\sum_{\substack{n\geq4\\n\ \mathrm{even}}}\frac{\hat{\tau}^n}{n!}\left(i_n + j_n(\gamma_E + \ln\hat{\tau})\right) + \left(\hat{t}\leftrightarrow\hat{\tau}\right)\right)\\
        & + \left[\sum_{\theta=(\hat{t}+\hat{\tau}),\,|\hat{t}-\hat{\tau}|}-2\sum_{\theta=\hat{t},\,\hat{\tau}}\right]\sum_{\substack{n\geq6\\n\ \mathrm{even}}}\frac{\theta^n}{n!}\left(k_n + l_n(\gamma_E + \ln\theta)\right)\,,
    \end{aligned}
    \label{eq:nlo_c_small}
\end{equation}
where the coefficients $i_n$, $j_n$, $k_n$, and $l_n$ have been worked out to $\mathrm{O}(\theta^{30})$ and are listed in Tab.~\ref{tab:NLOc_coef_small}. As the schematic view of Fig.~\ref{fig:NLOc_strat} shows, the convergence of this region is not radial (i.e., around $\hat{t}^2 + \hat{\tau}^2\ll1$), but rather linear in the Euclidean times; the condition for convergence then becomes $\hat{t} + \hat{\tau}\ll1$.

\subsubsection*{Asymptotic region (\texorpdfstring{$\hat{t},\,\hat{\tau},\,\hat{t}+\hat{\tau},\,|\hat{t}-\hat{\tau}|\gg1$}{t, tau, t+tau, |t-tau| >> 1})}
This limit follows from the $\theta\gg1$ limit of $\mathcal{A}(\theta)$ and $\mathcal{B}(\theta)$:
\begin{equation}
    \begin{aligned}
        \mathcal{A}(\theta) & \;\stackrel{\theta\gg1}{=}\; \frac{1}{\theta^2} - \frac{\pi}{2}\theta - \frac{1}{2} +  2 (\ln \theta + \gamma_E) + e^{-2 \theta }\sqrt{\frac{\pi}{\theta}}\left(-\frac{1}{4} + \mathrm{O}(\theta^{-1})\right)\,, \\
        \mathcal{B}(\theta) & \;\stackrel{\theta\gg1}{=}\; \frac{\pi}{12}\theta^3 - \frac{15 \pi}{16}\theta - \theta^2 \ln \theta +  \ln \theta - \frac{1}{12} + e^{-2 \theta }\sqrt{\frac{\pi}{\theta}}\left(\frac{1}{16} + \mathrm{O}(\theta^{-1})\right)\,.
    \end{aligned}
    \label{eq:A_B_large}
\end{equation}
Proceeding as for the other diagrams, we expand the exponentially suppressed pieces around an intermediate point $\theta_0$,
\begin{equation}
    \begin{aligned}
        \frac{m_\ell^4}{32\pi^4}\Tilde{f}^{(4c)}\left(\hat{t}, \hat{\tau}\right)
        \;\mathrel{\overset{\textcolor[rgb]{0.29,0.53,0.81}{\blacksquare}}{=}}\;
        &  \frac{\hat{t}^2\hat{\tau}^2}{4} - \frac{11}{6} + \frac{\hat{t}^2}{\hat{\tau}^2} + \frac{\hat{\tau}^2}{\hat{t}^2} - \frac{\hat{t}^2}{2} - \frac{\hat{\tau}^2}{2} + 2\left(\hat{t}^2 + \hat{\tau}^2 - 1\right)\left(\gamma_E + \ln(\hat{t}\hat{\tau})\right)\\
        & - \frac{\pi(\hat{t} + \hat{\tau})}{48}\left(4{(\hat{t} + \hat{\tau})}^2-45\right) + \frac{\pi\left|\hat{t} - \hat{\tau}\right|}{48}\left(4{(\hat{t} - \hat{\tau})}^2-45\right) \\
        & + \left(1 - {(\hat{t} + \hat{\tau})}^2\right)\ln(\hat{t} + \hat{\tau}) + \left(1 - {(\hat{t} - \hat{\tau})}^2\right)\ln\left|\hat{t} - \hat{\tau}\right| \\
        & + \left(\hat{\tau}^2e^{-2 \hat{t} }\sqrt{\frac{\pi}{\hat{t}}}\sum_{n\geq0}\delta_n{\left(\frac{\theta_0}{\hat{t}}-1\right)}^n + (\hat{t}\leftrightarrow\hat{\tau})\right)\\
        & + \left[\sum_{\theta=(\hat{t}+\hat{\tau}),\,|\hat{t}-\hat{\tau}|}-2\sum_{\theta=\hat{t},\,\hat{\tau}}\right] e^{-2 \theta }\sqrt{\frac{\pi}{\theta}}\sum_{n\geq0}\epsilon_n{\left(\frac{\theta_0}{\theta}-1\right)}^n \,,
    \end{aligned}
\end{equation}
where the coefficients $\delta_n$ and $\epsilon_n$ are presented in Tab.~\ref{tab:NLOc_coef_large} for $\theta_0 = 2.2$ up to $n=12$.

\subsubsection*{Diagonal region (\texorpdfstring{$\hat{t},\,\hat{\tau},\,\hat{t}+\hat{\tau}\gg1\,\cap\,|\hat{t}-\hat{\tau}|\ll1$}{t, tau, t+tau >> 1 ∩ |t-tau| << 1})}

For this region, we draw on the previously derived expansions in~\eqref{eq:nlo_c_small} and~\eqref{eq:A_B_large}. We expand the terms in Eq.~\eqref{eq:nlo_c_tmr_ana} containing the difference of the two Euclidean times around $|\hat{t}-\hat{\tau}|\ll1$, while all remaining terms are expanded around $\theta\gg1$. This results in a mixed expansion:
\begin{equation}
    \begin{aligned}
        \frac{m_\ell^4}{32\pi^4}\Tilde{f}^{(4c)}\left(\hat{t}, \hat{\tau}\right) \;\mathrel{\overset{\textcolor[rgb]{0.83,0.18,0.18}{\blacksquare}}{=}}\; & \left(\gamma_E-\frac{7}{4}\right) |\hat{t}-\hat{\tau}|^2 + \sum_{n\geq4}\frac{|\hat{t}-\hat{\tau}|^n}{n!}\left(k_n + l_n(\gamma_E + \ln|\hat{t}-\hat{\tau}|)\right)\\
        & -\frac{11}{4} + \frac{\hat t^{2}}{\hat \tau^{2}} + \frac{\hat \tau^{2}}{\hat t^{2}} - \frac{\hat t^{2}}{2} - \frac{\hat \tau^{2}}{2} + \frac{\hat t^{2}\hat \tau^{2}}{4} - \frac{\pi(\hat t+\hat \tau)\!\left(-45 + 4{(\hat t+\hat \tau)}^{2}\right)}{48} \\ 
        & + 2\left(\hat t^{2}+\hat \tau^{2}-1\right)\left(\gamma_{E}+\ln(\hat t\hat \tau)\right) + \left(1-{(\hat t+\hat \tau)}^{2}\right)\ln(\hat t+\hat \tau) - \gamma_{E} \\
        & + \left(\hat{\tau}^2e^{-2 \hat{t} }\sqrt{\frac{\pi}{\hat{t}}}\sum_{n\geq0}\delta_n{\left(\frac{\theta_0}{\hat{t}}-1\right)}^n + (\hat{t}\leftrightarrow\hat{\tau})\right)\\
        & + \left[\sum_{\theta=(\hat{t}+\hat{\tau})}-2\sum_{\theta=\hat{t},\,\hat{\tau}}\right]e^{-2 \theta }\sqrt{\frac{\pi}{\theta}}\sum_{n\geq0}\epsilon_n{\left(\frac{\theta_0}{\theta}-1\right)}^n \,.
    \end{aligned}
\end{equation}

\subsubsection*{Edge region (\texorpdfstring{$\hat{t},\,\hat{t}+\hat{\tau},\,|\hat{t}-\hat{\tau}|\gg1\,\cap\,\hat{\tau}\ll1$}{t, t+tau, |t-tau| >> 1 ∩ tau << 1})}

On the edges of the $\hat{t}$-$\hat{\tau}$ plane, one of the two coordinates remains small even for large values of the other. In this region, we can safely expand around $\hat{t}+\hat{\tau},\,|\hat{t}-\hat{\tau}|\gg1$ while keeping one Euclidean time small. We focus on $\hat{\tau}\ll1$ and $\hat{t}\gg1$, since the opposite case ($\hat{t}\ll1$ and $\hat{\tau}\gg1$) follows simply by interchanging $\hat{t}\leftrightarrow\hat{\tau}$. We then have
\begin{equation}
    \begin{aligned}
        \frac{m_\ell^4}{32\pi^4}\Tilde{f}^{(4c)}\left(\hat{t}, \hat{\tau}\right) \;\mathrel{\overset{\textcolor[rgb]{0.8,0.6,0.1}{\blacksquare}}{=}}\; & 3\hat{\tau}^2 + \sum_{n\geq4}\frac{\hat{\tau}^n}{n!}\left((\hat{t}^2i_n-2k_n) + (\hat{t}^2j_n-2l_n)(\gamma_E + \ln\hat{\tau})\right) + \frac{\hat{\tau}^{2}}{\hat{t}^{2}}\\
        & + \left(1-{(\hat{t}+\hat{\tau})}^{2}\right)\ln(\hat{t}+\hat{\tau}) + \left(1-{(\hat{t}-\hat{\tau})}^{2}\right)\ln\left|\hat{t}-\hat{\tau}\right| \\
        & + 2\left(\hat{t}^{2}+\hat{\tau}^{2}-1\right)\ln\hat{t} + \hat{\tau}^2e^{-2 \hat{t} }\sqrt{\frac{\pi}{\hat{t}}}\sum_{n\geq0}\delta_n{\left(\frac{\theta_0}{\hat{t}}-1\right)}^n \\
        & + \left[\sum_{\theta=(\hat{t}+\hat{\tau}),\,|\hat{t}-\hat{\tau}|}-2\sum_{\theta=\hat{t}}\right]e^{-2 \theta }\sqrt{\frac{\pi}{\theta}}\sum_{n\geq0}\epsilon_n{\left(\frac{\theta_0}{\theta}-1\right)}^n \,.
    \end{aligned}
\end{equation}

%% file: sections/model_check.tex
\section{Error analysis and model cross-check}\label{sec:ModelCheck}

We assess the goodness of our estimators for the time kernels through two different strategies: (1) we test our results against the numerical evaluation of Eq.~\eqref{eq:timekernel_i}, estimating the relative difference between the two approaches over a wide range of Euclidean times; (2) to investigate possible systematic shifts, we assess the error accumulation by evaluating Eq.~\eqref{eq:master_formula_tmr} with our estimators and comparing against Eq.~\eqref{eq:master_formula}. To that end, we make use of a realistic but approximate model for $\bar{\Pi}(\omega^2)$ and $G(t)$.

\subsection*{(1) Relative error at the time-kernel level}

The quantity we are interested in testing is
\begin{equation}
    \tilde{\epsilon}^{(i)} \;\equiv\; \bigg|\frac{\tilde{f}^{(i)} - \tilde{f}^{(i)}_{\mathrm{num}}}{\tilde{f}^{(i)}_{\mathrm{num}}}\bigg|\,,
    \label{eq:error_def}
\end{equation}
where $\tilde{f}^{(i)}_{\mathrm{num}}$ is the numerical estimate of Eq.~\eqref{eq:timekernel_i}. Some conclusions about $\tilde{\epsilon}^{(i)}$ can already be drawn from the $\T\to0$ limit. Letting $C_n^{(i)}$ denote the coefficient of $\T^n$ in the $\T\ll1$ expansion of $\tilde{f}^{(i)}$, we expect~\eqref{eq:error_def} to converge rapidly to zero for diagrams LO and NLOa (and similarly for NLOc, up to floating-point effects discussed below),
\begin{equation}
    \tilde{\epsilon}^{(i)}\, \;\stackrel{\T\to0}{\sim}\; \bigg|\frac{C_{32}^{(i)}}{C_4^{(i)}}\bigg|\,\T^{28}\,.
\end{equation}
For NLOb, however, this convergence is severely hindered by the expansion
around $M\ll1$,
\begin{equation}
    \tilde{\epsilon}^{(4b)}\, \;\stackrel{\T\to0}{\sim}\; \bigg|\frac{C_{32,0}^{(4b)}}{C_{4,0}^{(4b)}}\bigg|\,\T^{28} + \bigg|\frac{C_{4,10}^{(4b)}}{C_{4,0}^{(4b)}}\bigg|\,M^{10}\,,
    \label{eq:error_NLOb}
\end{equation}
where the second index in $C^{(4b)}_{nm}$ refers to the expansion around $M\ll1$. The second term in~\eqref{eq:error_NLOb} prevents $\tilde{\epsilon}^{(4b)}$ from converging to zero as $\T\to0$. Nevertheless, the contribution is small and we expect it to be irrelevant in any realistic case, as we show below.

\begin{figure}[t]
  \centering
  \includegraphics[width=0.49\textwidth]{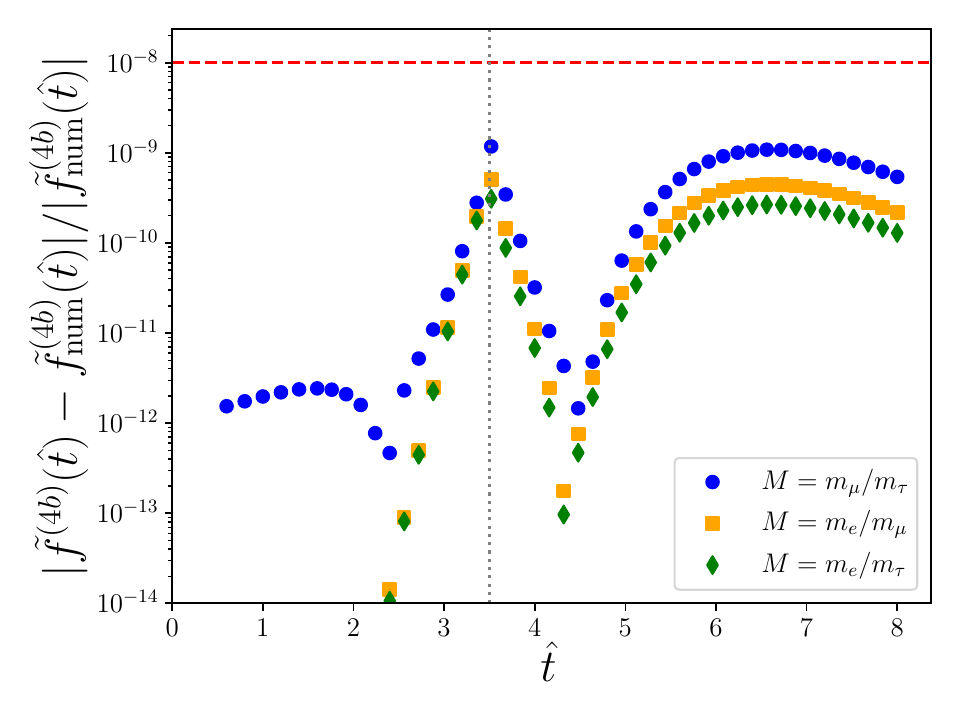}\hfill
  \raisebox{10pt}{\includegraphics[width=0.49\textwidth]{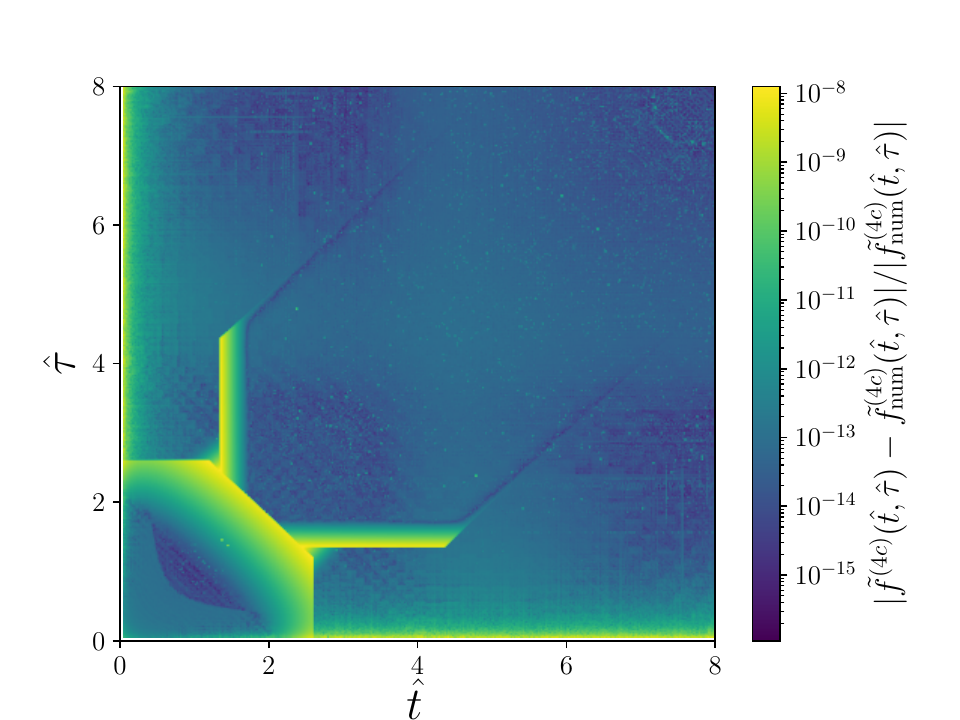}}
  \caption{Evaluation of $\tilde{\epsilon}^{(i)}$ for diagrams NLOb (on the left) and NLOc (on the right). In the left panel, we explore $\tilde{\epsilon}^{(4b)}$ around the region where we interpolate between the $\T \ll1$ and $M\T\ll1\ll\T$ regions. We also test our time kernel for three different realistic values of $M$. In the right panel, we test $\tilde{\epsilon}^{(4c)}$ around the different regions of interest. The error grows near the boundaries between regions, where the interpolation takes place.}\label{fig:error_NLOb_NLOc}
\end{figure}

In Fig.~\ref{fig:error_NLOb_NLOc}, we show the evaluation of~\eqref{eq:error_def} for the NLOb and NLOc time kernels. We observe that our estimators yield an excellent representation, finding $\tilde{\epsilon}\lesssim10^{-8}$ for all explored Euclidean times (with a single exception in $\tilde{\epsilon}^{(4c)}$ that we address below). In the left panel, we test $\tilde{\epsilon}^{(4b)}$ around the interpolation region between $\T\ll1$ and $M\T\ll1\ll\T$, for three realistic values of $M$. We observe that the mass-dependent term in~\eqref{eq:error_NLOb} only becomes relevant for $M=m_\mu/m_\tau\approx0.0594$, and we therefore recommend using our solution only for $M\lesssim0.1$ (\pkg{hvpKernels.jl} issues a warning otherwise). In the right panel, we test $\tilde{\epsilon}^{(4c)}$ across the different regions of interest, where the error grows near the region boundaries, consistent with the interpolation strategy outlined in Fig.~\ref{fig:NLOc_strat}. Note also that the actual boundaries are more intricate than in the simplified view of Fig.~\ref{fig:NLOc_strat}. In addition, $\tilde{\epsilon}^{(4c)}$ grows when either Euclidean time approaches zero (up to $\sim10^{-5}$ at $\hat{\tau}=0.01$ and $\sim10^{-1}$ at $\hat{\tau}=10^{-3}$): there the kernel vanishes as $\hat{\tau}^4$ while the individual terms of the expansions do not, so that floating-point cancellations dominate. The absolute error remains below $10^{-13}$ in units of $32\pi^4/m_\ell^4$, which is irrelevant for Eq.~\eqref{eq:master_formula_tmr}.

\subsection*{(2) Systematic accumulation of the error}

We now study the possible systematic error accumulation from our NLOb and NLOc time-kernel estimators in a realistic scenario. To that end, we compare estimates of a collection of HVP observables obtained via the space-like representation~\eqref{eq:master_formula} and the TMR~\eqref{eq:master_formula_tmr}, using our approximants for $\tilde{f}^{(i)}$ in the latter.

This test requires consistent models for both $\bar{\Pi}(\omega^2)$ and $G(t)$ that capture the main physical features of low-energy QCD and, most importantly, derive from the same underlying object, so that any difference in the results arises solely from our approximate time-kernel estimators. We use the spectral function, parametrized through a phenomenological $R$-ratio model; see App.~\ref{app:model} for details.

In Tab.~\ref{tab:obs_test}, we collect estimates of several observables of interest, quoting their central value along with the absolute difference between the estimates obtained via the space-like method~\eqref{eq:master_formula} and the TMR~\eqref{eq:master_formula_tmr}. Note that the values we quote for the errors should be regarded as upper bounds on the error of our estimators rather than the exact error itself, since the numerical evaluation of the integrals is challenging and may introduce unaccounted errors that could in some cases dominate. This is particularly relevant for diagram NLOc, where the two-dimensional nature of the integral makes it especially difficult to control numerically at this level of precision. For the NLOc contribution to the electron case, the bulk of the integrand contributing to the electron $g-2$ lies well within the domain of the $\hat{t}\ll1$ expansion, far from any interpolation region, which makes a numerical estimation of the error unfeasible, as this one is orders of magnitude smaller than the numerical precision. Overall, our results demonstrate the excellent performance of our time-kernel estimators, with the accumulated error being negligible for any realistic application.
\begin{table}[t]
    \centering
    \renewcommand{\arraystretch}{1.2}
    \caption{Model estimates of the contribution of diagrams NLOb and NLOc to $a_\ell^{\mathrm{hvp}}$ for $\ell=e,\mu,\tau$ along with the accumulated error of our time-kernel estimators. The superscript $\mathrm{nlo(b;\ell^\prime)}$ denotes the NLOb contribution with internal lepton $\ell^\prime$; we do not quote any results for the electron NLOb as only heavier internal loops contribute. For $a_e^{\mathrm{hvp,\,nlo(c)}}$, the error coming from the approximation of the time kernels lies well below the threshold of our numerical precision so we do not estimate an error for this quantity.}
    \begin{tabular}{c | c r@{.}l}
        $\mathcal{O}$ & $\langle\mathcal{O}\rangle$ & \multicolumn{2}{c}{$\delta\mathcal{O}$} \\
        \noalign{\smallskip}\hline\noalign{\smallskip}
        $a_\mu^{\mathrm{hvp,\,nlo(b;e)}}\times10^{11}$   & $103$ & $1$&$7\times10^{-10}$ \\
        $a_\tau^{\mathrm{hvp,\,nlo(b;e)}}\times10^{10}$   & $675$ & $4$&$2\times10^{-8}$ \\
        $a_\tau^{\mathrm{hvp,\,nlo(b;\mu)}}\times10^{10}$ & $171$ & $3$&$4\times10^{-8}$ \\
        \noalign{\smallskip}\hline\noalign{\smallskip}
        $a_e^{\mathrm{hvp,\,nlo(c)}}\times10^{21}$   & $146$ & \multicolumn{2}{c}{---} \\        
        $a_\mu^{\mathrm{hvp,\,nlo(c)}}\times10^{13}$ & $322$ & $2$&$7\times10^{-8}$ \\
        $a_\tau^{\mathrm{hvp,\,nlo(c)}}\times10^{10}$ & $147$ & $1$&$8\times10^{-7}$ \\
    \end{tabular}\label{tab:obs_test}
\end{table}

%% file: sections/conclusion.tex
\section{Conclusion}\label{sec:conclusion}

In this work, we have derived analytical and semi-analytical solutions providing a complete description of the time kernels for the higher-order HVP contributions not covered in~\cite{Balzani:2024gmu}. In particular, the closed-form solution for the NLOc time kernel and the multi-region interpolation strategy developed for NLOb represent the main new technical contributions of this work. We have tested our polynomial estimators for these kernel functions through the cross-checks presented in Sec.~\ref{sec:ModelCheck}, concluding that the accumulated error lies far below the precision of current state-of-the-art lattice calculations of these observables.

\begin{figure}[t]
    \centering
    \includegraphics[width=\textwidth]{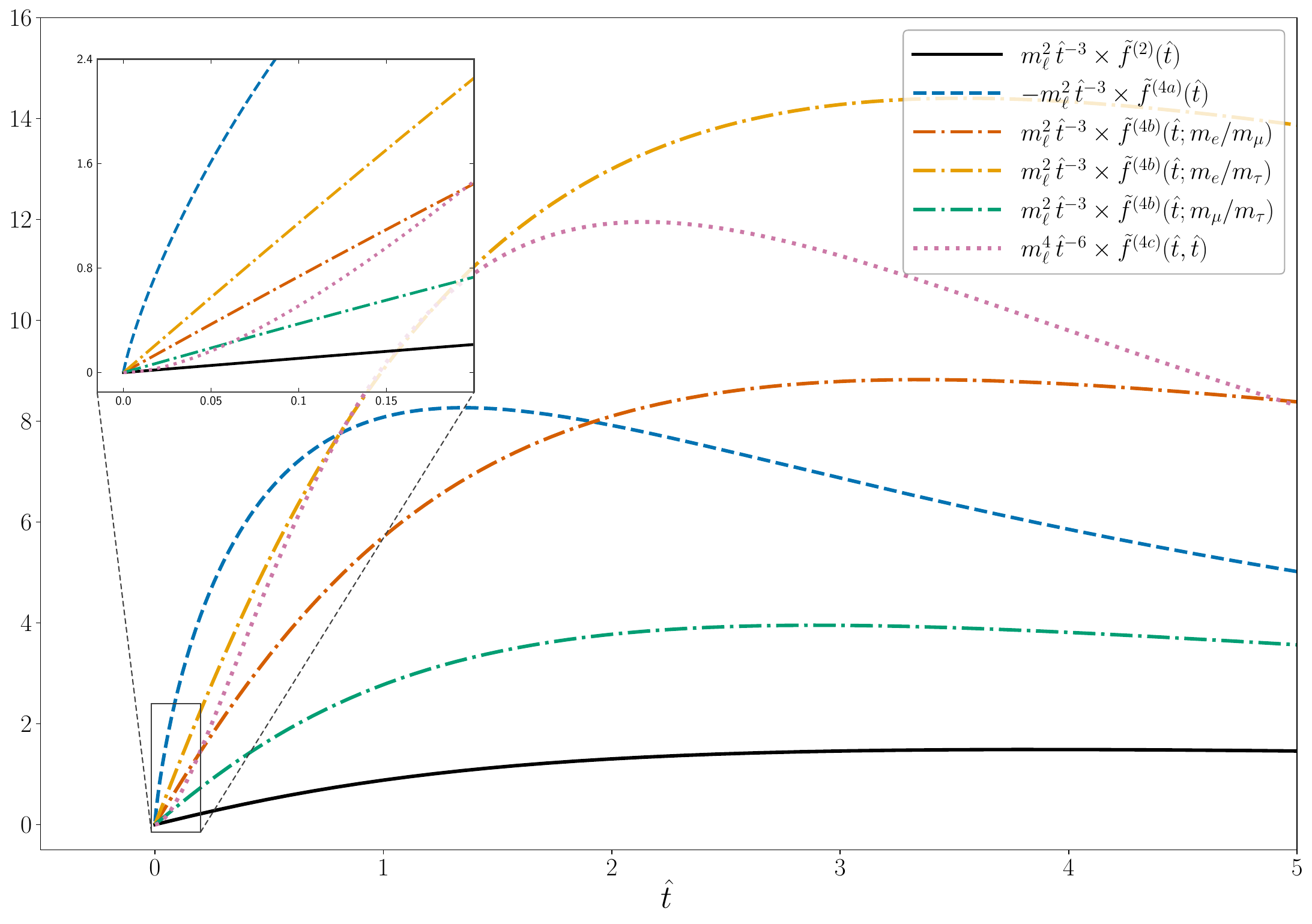}
    \caption{Comparison of the time kernels as functions of the dimensionless Euclidean time $\T=m_\ell t$. Each kernel is made dimensionless with the appropriate power of $m_\ell$ and multiplied by $\T^{-3}$ per Euclidean-time argument, mimicking the small-time behavior $G(t)\sim t^{-3}$ of the correlator. The NLOa kernel is shown with flipped sign, NLOb for the three physical mass ratios $M$, and NLOc on the diagonal $\hat{\tau}=\T$. The inset zooms into the region $\T<0.2$.}\label{fig:timeKernels}
\end{figure}

Figure~\ref{fig:timeKernels} compares the time kernels as functions of $\T=m_\ell t$, made dimensionless with the corresponding powers of the lepton mass. To ease the comparison, we multiply each kernel by $\T^{-3}$ per Euclidean-time argument, which mimics the small-time behavior of the correlator, $G(t)\sim t^{-3}$. Note how NLOa (shown with flipped sign) dominates over the other NLO kernels at small Euclidean times and rises much more steeply as $\T\to0$. This is caused by the logarithm multiplying the $\T^4$ term in its $\T\ll1$ expansion ($c_4\neq0$ in Eq.~\eqref{eq:nlo_a_tmr_small}).

These results contribute to the ongoing effort to improve the theoretical precision of lattice QCD determinations of the HVP\@. The NLO contributions, while subleading, must be under control at the level of accuracy demanded by current and future experiments. As a service to the community, we combine these results with the previously derived time-kernel functions for diagrams LO and NLOa into the software package \pkg{hvpKernels.jl}, which allows for a rapid and efficient evaluation of all these functions. See App.~\ref{app:package} for details on the structure and usage of this package.

\subsection*{Acknowledgments}

We thank Stefano Laporta for helpful comments regarding the NLOa time kernel.
%
%
This work is supported by grant PID2024-160152NB-I00 funded by
MICIU/AEI/10.13039/ 501100011033 and by ``ERDF/EU'',
by grant CEX2025-001574-S ``Centro de Excelencia Severo Ochoa'' funded by
MICIU/AEI/10.13039/501100011033,
and by HADRON-2030 funded by the European Union's Horizon Europe research
and innovation programme under Grant Agreement No.~101292522.
This work was also supported by the Deutsche
Forschungsgemeinschaft (DFG) through the Collaborative Research Center
1660, research unit FOR~5327 (Project No.~458854507), grant
HI~2048/1-2 (Project No.~399400745), and the Cluster of Excellence
PRISMA++ (EXC~2118/2, Project No.~390831469).
%

%% file: appendix/kernel_def.tex
\section{Kernel functions in the space-like representation}\label{app:kernel_def}

In this appendix, we collect the analytical definitions of the kernel functions in the space-like representation. A more complete study of these functions in both the time- and space-like representations can be found in Ref.~\cite{Balzani:2021del}, up to NNLO\@.

The LO kernel has a simple analytical form,
\begin{equation}
    \hat{f}^{(2)}(\w^2) \;=\; \frac{F^{(2)}(1/y(-\w^2))}{-\w^2} \;=\; \frac{1}{\w\sqrt{\w^2+4}} - 1 + \frac{\w}{2}\left(\sqrt{\w^2+4}-\w\right)\,,
    \label{eq:lo_kernel_def}
\end{equation}
where $F^{(2)}(u) = \frac{u+1}{u-1}u^2$, and we have introduced
\begin{equation}
    y(z) \;=\; \frac{z-\sqrt{z(z-4)}}{z+\sqrt{z(z-4)}}\,.
    \label{eq:y_def}
\end{equation}
For the NLOa case, the structure arises from the emission and absorption of additional photon lines, which greatly increases its complexity,
\begin{equation}
    \hat{f}^{(4a)}(\w^2) \;=\; \frac{2F^{(4)}(1/y(-\w^2))}{-\w^2}\,,
    \label{eq:nlo_a_kernel_def}
\end{equation}
where $F^{(4)}$ can be written as
\begin{equation}
    \begin{aligned}
            F^{(4)}(u) \;=\; & R_1(u) + R_2(u) \ln (-u) + R_3(u) \ln (1+u) + R_4(u) \ln (1-u) \\
            & + R_5(u)\left[ 4{\rm Li}_2(u) + 2{\rm Li}_2(-u) + \ln(-u) \ln \! \left( {(1-u)}^2  (1+u)  \right) \right],
            \label{eq:F4_def}
    \end{aligned}
\end{equation}
with
\begin{equation}
    \begin{aligned}
        R_1(u) \;=\; &  \frac{23 u^6 \!-\! 37 u^5 \!+\! 124 u^4 \!-\! 86 u^3 \!-\! 57 u^2 \!+\! 99 u \!+\! 78}{72 {(u-1)}^2 u (u+1)}\,, \\
        R_2(u) \;=\; &  \frac{12 u^8 \!-\! 11 u^7 \!-\! 78 u^6 \!+\! 21 u^5 \!+\! 4 u^4 \!-\! 15 u^3 \!+\! 13 u \!+\! 6}{12 {(u-1)}^3 u {(u+1)}^2}\,, \\
        R_3(u) \;=\; &  \frac{(u+1) \left(-u^3 + 7 u^2 + 8 u + 6\right)}{12 u^2}\,, \\
        R_4(u) \;=\; &  \frac{-7 u^4 - 8 u^3 + 8 u + 7}{12 u^2}\,, \\
        R_5(u) \;=\; & -\frac{3 u^4 + 5 u^3 + 7 u^2 + 5 u + 3}{6 u^2}\,.
        \label{eq:nlo_a_Rn_def}
    \end{aligned}
\end{equation}
The kernel function for NLOb, with the internal loop represented by lepton $\ell^\prime$, can be obtained by combining the LO structure with the internal lepton loop structure,
\begin{equation}
    \hat{f}^{(4b)}_{\ell^\prime}(\w^2) \;=\; 2\hat{f}^{(2)}(\w^2)F(\omega^2;m_{\ell^\prime}^2)\,,
    \label{eq:nlo_b_kernel_def}
\end{equation}
where $m_{\ell^\prime}$ is the mass of the lepton running in the internal loop and $F$ is the loop function,
\begin{equation}
    F(\omega^2; m^2) \;=\; -\frac{8}{9}+\frac{\beta^2}{3}-\left(\frac{1}{2}-\frac{\beta^2}{6}\right) \beta \ln \frac{\beta-1}{\beta+1}\quad\beta \;=\; \beta(\omega^2; m^2) \;=\; \sqrt{1 + \frac{4m^2}{\omega^2}}\,,
    \label{eq:loop_func}
\end{equation}
Finally, the QED structure of diagram NLOc is unchanged compared with the LO case, and the kernel in this representation is therefore the same,
\begin{equation}
    \hat{f}^{(4c)}(\w^2) \;=\; \hat{f}^{(2)}(\w^2)\,.
    \label{eq:nlo_c_kernel_def}
\end{equation}

%% file: appendix/NLOb_sup.tex
\section{\texorpdfstring{$w$}{w}-integral representation for \texorpdfstring{$\mathcal{I}^{(4b)}_{\{c\}}$}{I(4b)c}}\label{app:NLOb_sup}

We associate the terms multiplying the cosine in Eq.~\eqref{eq:nlo_b_tmr_def} with the suppressed pieces in the asymptotic $\T\gg1$ limit:
\begin{equation}
	\mathcal{S}^{(4b)} \;\subset\; 2\int_0^\infty \frac{d\w}{\w} \hat{f}^{(2)}(\w^2)F(\w^2;M^2)\cos(\w\T)\,.
    \label{eq:nlo_b_supp_def}
\end{equation}
In particular, the presence of the exponential suppression and its form arises from the singularities of the integrand, which we find around $\w=\pm 2i$ and $\w=\pm 2Mi$, from the factors $\sqrt{\w^2+4}$ and $\sqrt{\w^2+4M^2}$ in the integrand. It is also worth mentioning that the lower integral limit in~\eqref{eq:nlo_b_supp_def} can give rise to some non-suppressed terms, which is why Eq.~\eqref{eq:nlo_b_supp_def} is written as an inclusion.

Some pieces in~\eqref{eq:nlo_b_supp_def} can be solved analytically; these are included in the definition of $\mathcal{I}^{(4b)}_{\{a\}}$. We then focus on the evaluation of $\mathcal{I}^{(4b)}_{\{c\}}$:
\begin{equation}
    \mathcal{I}^{(4b)}_{\{c\}} \;\equiv\; \int_0^\infty d\w\, \mathcal{F}(\w;M)\cos\w\T\,,
\end{equation}
with
\begin{equation}
    \mathcal{F}(\w;M) \;=\; 2\frac{\hat{f}^{(2)}(\w^2)}{\w}\left(\frac{\beta{(\w^2;M^2)}^2}{6}-\frac{1}{2}\right)\beta(\w^2;M^2)\ln\frac{\beta(\w^2;M^2)-1}{\beta(\w^2;M^2)+1}+\frac{\mathcal{R}(\w;M)}{\w}\,,
\end{equation}
where $\mathcal{R}$ regularizes the integral and has been defined in Eq.~\eqref{eq:nlo_b_regular}. In order to make the exponential decay explicit, we follow the steps presented in Ref.~\cite{Balzani:2024gmu}. First, we consider the exponential representation of the cosine. We perform a $\pi/2$ rotation of the integration path and make the change of variable $\w\to iw$ for the positive exponential, and a $-\pi/2$ rotation and $\w\to -iw$ for the negative exponential. We then obtain
\begin{equation}
    \mathcal{I}^{(4b)}_{\{c\}} \;=\; \int_0^\infty dw\,e^{-w \T} F_{0;\infty}(w;M)\,,
\end{equation}
where
\begin{equation}
    F_{0;\infty}(w;M) \;=\; \frac{i}{2}\lim_{\epsilon\to0^+}\left(\mathcal{F}(\epsilon +iw;M) - \mathcal{F}(\epsilon -iw;M)\right)\,.
\end{equation}
After evaluating this limit, we reach the definition in~\eqref{eq:nlo_b_separation} where the different integrands are defined as
\begin{equation}
    \begin{aligned}
        F_{0;2M} \equiv & \frac{8 M^2}{3 w^3}+\frac{10}{9 w}-\frac{4 M^2}{3 w} -\frac{2}{3} \left(\frac{2 M^2}{w^4}+\frac{1-M^2}{w^2}-\frac{1}{2}\right) \\
        & \times \sqrt{4 M^2-w^2} \arctan\left(2 M^2-w^2,w \sqrt{4 M^2-w^2}\right)\,,\\
        F_{2M;2} \equiv & \frac{8 M^2}{3 w^3}+\frac{10}{9 w}-\frac{4 M^2}{3 w}\\
        & +\frac{2}{3} \left(\frac{2 M^2}{w^4}+\frac{1-M^2}{w^2}-\frac{1}{2}\right) \sqrt{w^2-4 M^2} \ln \left(\frac{w^2\left(1-\sqrt{1-\frac{4 M^2}{w^2}}\right)}{2 M^2}-1\right)\\
        & + \frac{2}{3}\left(\frac{2 M^2}{w^5}+\frac{1-4 M^2}{w^3}-\frac{2-M^2}{w}+\frac{w}{2}\right)\sqrt{\frac{w^2-4 M^2}{4-w^2}}\pi\,,\\
        F_{2;\infty} \equiv &  \frac{8 M^２}{3 w^3}+\frac{10}{9 w}-\frac{4 M^２}{3 w}\\
        & +\frac{2}{3} \left(\frac{2 M^2}{w^4}+\frac{1-M^2}{w^2}-\frac{1}{2}\right) \sqrt{w^2-4 M^2} \ln \left(\frac{w^2\left(1-\sqrt{1-\frac{4 M^2}{w^2}}\right)}{2 M^2}-1\right)\\
        &  + \frac{2}{3}\left(\frac{2 M^2}{w^5}+\frac{1-4 M^2}{w^3}-\frac{2-M^2}{w}+\frac{w}{2}\right)\sqrt{\frac{w^2-4 M^2}{w^2-4}} \\
        & \times \ln \left(\frac{w^2\left(1-\sqrt{1-\frac{4 M^2}{w^2}}\right)}{2 M^2}-1\right)\,,
    \end{aligned}
    \label{eq:nlo_b_sup_def}
\end{equation}
where $\arctan(x, y)$ denotes the argument of $x + iy$.

It is convenient to define one last function containing the pieces shared by $F_{2M;2}$ and $F_{2;\infty}$:
\begin{equation}
    \begin{aligned}
        F_{2M;\infty} \;\equiv\; & \frac{8 M^2}{3 w^3}+\frac{10}{9 w}-\frac{4 M^2}{3 w} + \frac{2}{3} \left(\frac{2 M^2}{w^4}+\frac{1-M^2}{w^2}-\frac{1}{2}\right) \\
        &  \times\sqrt{w^2-4 M^2} \ln \left(\frac{w^2\left(1-\sqrt{1-\frac{4 M^2}{w^2}}\right)}{2 M^2}-1\right)\,.
    \end{aligned}
    \label{eq:nlo_b_2Minf_def}
\end{equation}
The pieces $ F_{0;2M}$ and $F_{2M;\infty}$ contribute the most to the $M\T\ll1$ expansion, so it is convenient to consider the transformation $w\to Mw$ in the integration variable; this gives
\begin{equation}
    \begin{aligned}
            & \int_0^{2M}dw\,e^{-w\T} F_{0;2M}(w;M) + \int_{2M}^\infty dw\,e^{- w\T} F_{2M;\infty}(w;M)\\
            \;=\; & \int_0^2dw\,e^{-w (M \T)}\overline{F}_{0;2}(w;M) +  \int_2^\infty dw\,e^{-w (M \T)}\overline{F}_{2;\infty}(w;M)\,,
    \end{aligned}
\end{equation}
where $\overline{F}_{0;2}(w;M) = \overline{F}_{0;2}^{(0)}(w)+M^2\overline{F}_{0;2}^{(2)}(w)$ and $\overline{F}_{2;\infty}(w;M)=\overline{F}_{2;\infty}^{(0)}(w)+M^2\overline{F}_{2;\infty}^{(2)}(w)$ with
\begin{equation}
    \begin{aligned}
        \overline{F}_{0;2}^{(0)}(w) \;=\; & \frac{8}{3 w^3}+\frac{10}{9 w}-\left(\frac{4}{3 w^4}+\frac{2}{3 w^2}\right) \sqrt{4-w^2} \arctan\left(2-w^2,w \sqrt{4-w^2}\right)\,,\\
        \overline{F}_{2;\infty}^{(0)}(w) \;=\; & \frac{8}{3 w^3}+\frac{10}{9 w}+\left(\frac{4}{3 w^4}+\frac{2}{3 w^2}\right) \sqrt{w^2-4} \ln \left(\frac{w^2}{2} \left(1-\sqrt{1-\frac{4}{w^2}}\right) -1\right)\,,\\
        \overline{F}_{0;2}^{(2)}(w) \;=\; & -\frac{4}{3 w} + \left(\frac{2}{3 w^2}+\frac{1}{3}\right) \sqrt{4-w^2} \arctan\left(2-w^2,w \sqrt{4-w^2}\right)\,,\\
        \overline{F}_{2;\infty}^{(2)}(w) \;=\; &-\frac{4}{3 w}-\left(\frac{2}{3 w^2}+\frac{1}{3}\right) \sqrt{w^2-4} \ln \left(\frac{w^2}{2} \left(1-\sqrt{1-\frac{4}{w^2}}\right) -1\right)\,.
    \end{aligned}
    \label{eq:nlo_b_Mw_def}
\end{equation}

%% file: appendix/largeLoop.tex
\section{Heavy internal loop contribution to \texorpdfstring{$\tilde{f}^{(4b)}$}{f(4b)}}\label{app:NLOb_largeLoop}

Here we present a brief discussion of the previously neglected limit where the lepton in the internal loop of NLOb is heavier than the external lepton, i.e., $M\gg1$. In this scenario, we consider the leading term in the expansion of the loop function:
\begin{equation}
    F(\omega^2;m_{\ell^\prime}^2) \;=\; F(\w^2;M^2) \;\stackrel{M\gg1}{=}\; \frac{\w^2}{15 M^2} + \mathrm{O}(\w^4/M^4)\,.
\end{equation}
The subleading terms in the expansion diverge when combined with the remaining
pieces of the integrand and cannot be added straightforwardly.

The resulting integral admits a closed-form solution,
\begin{equation} 
    15M^2\frac{m_\ell^2}{16\pi^2}\tilde{f}^{(4b)}_{\ell^\prime}(\T) \;\approx\; \int_0^\infty d\w\hat{f}^{(2)}(\w^2)\w g(\w\T) \;=\; \frac{\T^2}{6} - \frac{1}{2} - 2\pdv[2]{\tilde{g}_\epsilon(\T)}{\T}\,,
\end{equation}
where $\tilde{g}_\epsilon(\T)$ is the $\epsilon$-regulated integral of the cosine term for the LO time kernel in Eq.~\eqref{eq:cosine_term}. All $\epsilon$-divergences cancel upon differentiation with respect to $\T$, and one arrives at the following approximate solution:
\begin{equation}
    \frac{m_\ell^2}{16\pi^2}\tilde{f}^{(4b)}_{\ell^\prime}(\T) \;=\; \frac{1}{15M^2}\left(\frac{\T^2}{6} - \frac{1}{2} + \frac{2}{\T^2} - \frac{6}{\T^4} + \frac{6}{\T} K_1(2 \T) + 
 2 \left(1 + \frac{6}{\T^2}\right) K_2(2 \T)\right) + \mathrm{O}\left(M^{-4}\right)\,.
 \label{eq:largeM_sol}
\end{equation}
The decoupling of the time kernel is now manifest:
$
\tilde{f}^{(4b)}_{\ell^\prime}(\T) \;\sim\; 1/{(M m_\ell)}^2 \;=\; 1/m_{\ell^\prime}^2\,.
$
Expanding Eq.~\eqref{eq:largeM_sol} in the small Euclidean time regime, the time kernel takes the following structure:
\begin{equation}
    \frac{m_\ell^2}{16\pi^2}\tilde{f}^{(4b)}_{\ell^\prime}(\T) \;\stackrel{\T\ll1}{=}\; \frac{1}{M^2}\sum_{\substack{n\geq4\\n\ \mathrm{even}}}\frac{\T^n}{n!}\left(y_n + z_n(\gamma_E + \ln \T)\right) + \mathrm{O}\left(M^{-4}\right)\,.
\end{equation}

%% file: appendix/model.tex
\section{Phenomenological model}\label{app:model}
\begin{figure}[t]
    \centering
    \includegraphics[width=\textwidth]{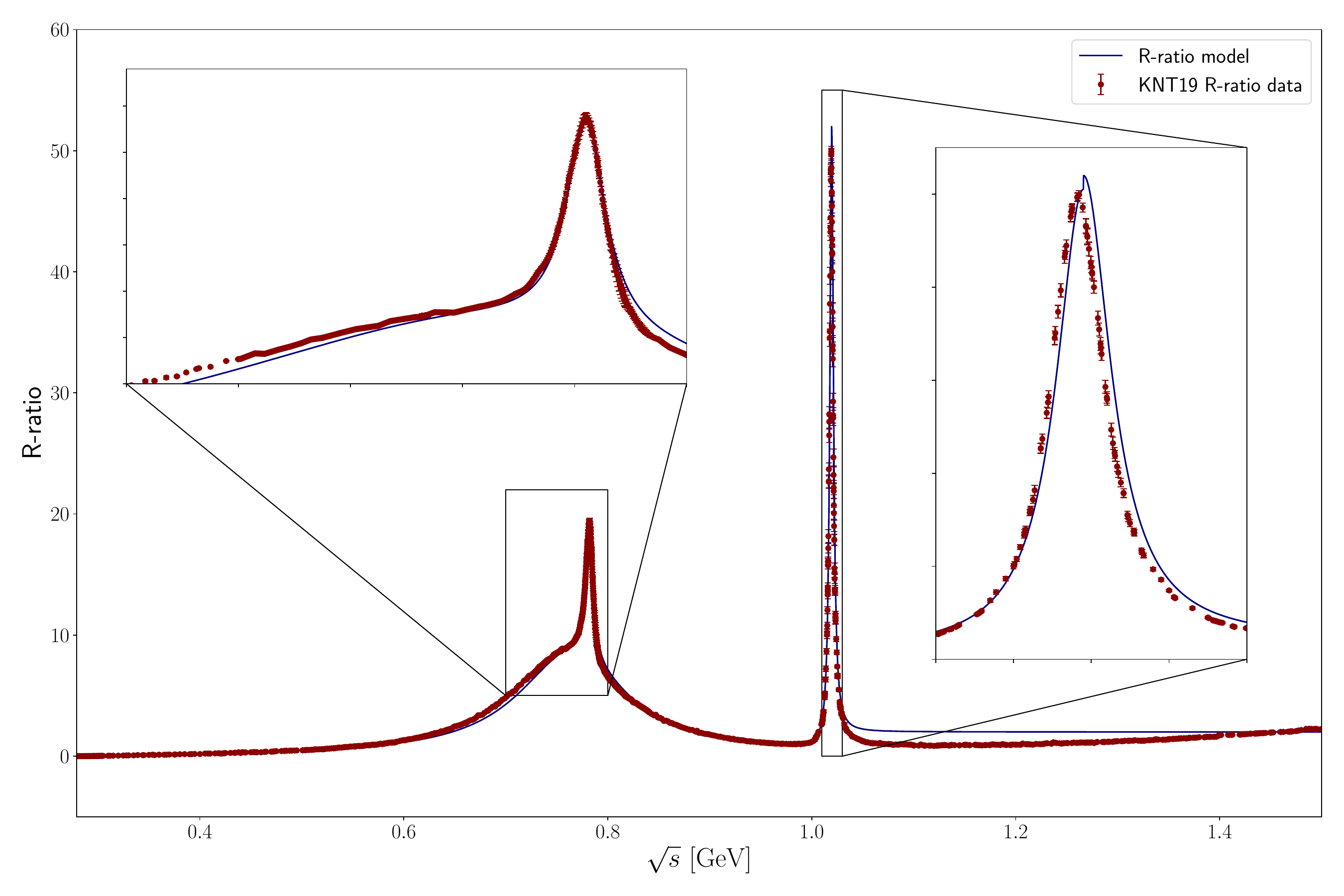}
    \caption{Phenomenological model of the $R$-ratio in~\eqref{eq:R_model} (blue) compared against the KNT19 experimental compilation~\cite{Keshavarzi:2019abf} (dark red). The insets show zoomed views around the $\rho(770)$ and $\phi(1020)$ resonance peaks.}\label{fig:model_vs_data}
\end{figure}
\begin{table}[t]
    \centering
    \caption{Parameter values for the amplitude, mass, and width of the resonances in $R(s)$.}\label{tab:resonance_param}
    \renewcommand{\arraystretch}{1.1}
        \begin{tabular}{c | r@{.}l r@{.}l r@{.}l}
        $i$ & \multicolumn{2}{c}{$C_i$} & \multicolumn{2}{c}{$M_i\,[\mathrm{GeV}]$} & \multicolumn{2}{c}{$\Gamma_i\,[\mathrm{GeV}]$} \\
        \noalign{\smallskip}\hline\noalign{\smallskip}
        0 & 655&5 & 0&7819 & 0&0358 \\
        1 &   8&5 & 0&7650 & 0&130 \\
        2 &  11&5 & 0&7820 & 0&00829 \\
        3 &  50&0 & 1&0195 & 0&00426
    \end{tabular}
\end{table}

The spectral function is related to the $R$-ratio via the optical theorem, with the $R$-ratio itself defined through the cross section for $e^+e^-$ annihilation into hadrons,
\begin{equation}
    \rho(s) \;=\; \frac{R(s)}{12\pi}\,,\qquad R(s)\;\equiv\;\frac{3s}{4\pi\alpha{(s)}^2}\sigma(e^+e^-\to\mathrm{hadrons})\,.
\end{equation}
Following Ref.~\cite{Bernecker:2011gh}, we model the main features of the $R$-ratio---namely the pion production threshold, the low-energy resonance structure, and the onset of the perturbative QCD continuum---through the parametrization
\begin{equation}
    \begin{aligned}
            R(s) \;=\; & \frac{1}{4} {\left(1-\frac{4 m_\pi^2}{s}\right)}^{3/2} (f_{0}(s)+0.6473) \Theta \left(\sqrt{s}-2 m_\pi\right) \Theta \left(4.4 m_\pi-\sqrt{s}\right)  \\
            & + (f_{1}(s)+f_{2}(s)) \Theta \left(\sqrt{s}-4.4 m_\pi\right) \Theta \left(M_3-\sqrt{s}\right) + f_{3}(s)\Theta \left(\sqrt{s}-2 m_\pi\right)\\
            & + 2 \Theta \left(\sqrt{s}-M_3\right)\,,
    \end{aligned}
    \label{eq:R_model}
\end{equation}
where $m_\pi = 0.13957$~GeV is the pion mass, and the resonances are parametrized by
\begin{equation}
    f_i(s) \;=\; \frac{C_i \Gamma_i^2}{4 {\left(\sqrt{s}-M_i\right)}^2+\Gamma_i^2}\,,
\end{equation}
where the numerical values of $C_i$, $\Gamma_i$, and $M_i$ are listed in Tab.~\ref{tab:resonance_param}. In Fig.~\ref{fig:model_vs_data}, we compare the evaluation of~\eqref{eq:R_model} against the KNT19 $R$-ratio compilation of Keshavarzi, Nomura and Teubner~\cite{Keshavarzi:2019abf}. Although the model is imprecise in several energy ranges, it reproduces the main features of the data, which suffices for our purposes.

We use the model in Eq.~\eqref{eq:R_model} to obtain realistic representations of the subtracted vacuum polarization function $\bar{\Pi}(\omega^2)$ and the two-point correlation function $G(t)$, both capturing the main physical features of low-energy QCD\@. These quantities are related to the spectral function through
\begin{equation}
    \bar{\Pi}(\omega^2) \;=\; 4\pi\,\omega^2 \int_0^\infty \frac{ds}{s}\, \frac{\rho(s)}{s+\omega^2}\,,
\end{equation}
and
\begin{equation}
    G(t) \;=\; \frac{1}{\pi}\int_0^\infty d\omega\, \omega^2 \rho(\omega^2)\,e^{-\omega|t|}\,.
    \label{eq:G_spectral}
\end{equation}
Using the same underlying quantity to describe both $\bar{\Pi}(\omega^2)$ and $G(t)$ ensures that the QCD input entering the master formulas in Eqs.~\eqref{eq:master_formula} and~\eqref{eq:master_formula_tmr} is fully consistent, so that any discrepancy between their evaluations must arise from our description of the time kernels.

%% file: appendix/package.tex
\section{Software package}\label{app:package}

We present \pkg{hvpKernels.jl}, a package written in Julia to easily evaluate all solutions explored in this paper (i.e., $\tilde{f}^{(4b)}$ and $\tilde{f}^{(4c)}$), along with the solutions for $\tilde{f}^{(4a)}$ presented in~\cite{Balzani:2024gmu} and an equivalent description for $\tilde{f}^{(2)}$. The package is publicly available under the MIT license at \url{https://gitlab.rlp.net/abeltran/hvpkernels}.
\begin{MintedVerbatim}[commandchars=\\\{\}]
\PYG{n}{julia}\PYG{o}{\PYGZgt{}}\PYG{+w}{ }\PYG{k}{using}\PYG{+w}{ }\PYG{n}{hvpKernels}
\end{MintedVerbatim}
In \pkg{hvpKernels.jl}, the LO time kernel is called via the function \pkg{tmr\_2}, which takes two arguments: the first specifies the Euclidean time(s) at which the function is evaluated, while the second establishes the leptonic mass of the external lines, either by setting the auxiliary argument \pkg{lep} to \pkg{"e"}, \pkg{"mu"}, or \pkg{"tau"} (defaulting to \pkg{lep="mu"}), in which case the Euclidean time is to be given in fm, or by explicitly providing the numerical value of the mass, in which case the mass must be provided in the same units as the Euclidean time:
\begin{MintedVerbatim}[commandchars=\\\{\}]
\PYG{n}{julia}\PYG{o}{\PYGZgt{}}\PYG{+w}{ }\PYG{n}{t}\PYG{+w}{ }\PYG{o}{=}\PYG{+w}{ }\PYG{l+m+mf}{1.5}\PYG{p}{;}\PYG{+w}{ }\PYG{c}{\PYGZsh{} fm}

\PYG{n}{julia}\PYG{o}{\PYGZgt{}}\PYG{+w}{ }\PYG{n}{tmr\PYGZus{}2}\PYG{p}{(}\PYG{n}{t}\PYG{p}{,}\PYG{n}{lep}\PYG{o}{=}\PYG{l+s}{\PYGZdq{}mu\PYGZdq{}}\PYG{p}{)}\PYG{+w}{ }\PYG{c}{\PYGZsh{} fm\PYGZca{}2}
\PYG{l+m+mf}{1.353091151808642}

\PYG{n}{julia}\PYG{o}{\PYGZgt{}}\PYG{+w}{ }\PYG{n}{tmr\PYGZus{}2}\PYG{p}{(}\PYG{n}{t}\PYG{p}{,}\PYG{n}{mass\PYGZus{}mu}\PYG{o}{/}\PYG{n}{hc}\PYG{p}{)}\PYG{+w}{ }\PYG{c}{\PYGZsh{} fm\PYGZca{}2}
\PYG{l+m+mf}{1.353091151808642}
\end{MintedVerbatim}
The time kernel for diagram NLOa follows the same structure, the only difference being that the function is named \pkg{tmr\_4a}. For NLOb, we use \pkg{tmr\_4b}, which takes a third argument for the internal loop mass (for $M=m_{\ell^\prime}/m_\ell>0.1$, where our solution is not reliable, see Sec.~\ref{sec:ModelCheck}, the package issues a warning). If \pkg{lep} is set to \pkg{"mu"} or \pkg{"tau"}, the sum over all lighter internal loops is assumed (heavier internal loops are neglected, see App.~\ref{app:NLOb_largeLoop}); if a mass is explicitly provided, only the contribution from that particular internal loop is evaluated:
\newpage
\begin{MintedVerbatim}[commandchars=\\\{\}]
\PYG{n}{julia}\PYG{o}{\PYGZgt{}}\PYG{+w}{ }\PYG{n}{t}\PYG{+w}{ }\PYG{o}{=}\PYG{+w}{ }\PYG{p}{[}\PYG{l+m+mf}{1.0}\PYG{p}{,}\PYG{l+m+mf}{1.5}\PYG{p}{];}\PYG{+w}{ }\PYG{c}{\PYGZsh{} fm}

\PYG{n}{julia}\PYG{o}{\PYGZgt{}}\PYG{+w}{ }\PYG{n}{tmr\PYGZus{}4b}\PYG{p}{(}\PYG{n}{t}\PYG{p}{,}\PYG{n}{lep}\PYG{o}{=}\PYG{l+s}{\PYGZdq{}tau\PYGZdq{}}\PYG{p}{)}\PYG{+w}{ }\PYG{c}{\PYGZsh{} fm\PYGZca{}2}
\PYG{l+m+mi}{2}\PYG{o}{\PYGZhy{}}\PYG{n}{element}\PYG{+w}{ }\PYG{k+kt}{Vector}\PYG{p}{\PYGZob{}}\PYG{k+kt}{Float64}\PYG{p}{\PYGZcb{}}\PYG{o}{:}
\PYG{+w}{ }\PYG{l+m+mf}{123.50199420716612}
\PYG{+w}{ }\PYG{l+m+mf}{322.80740959684994}

\PYG{n}{julia}\PYG{o}{\PYGZgt{}}\PYG{+w}{ }\PYG{n}{tmr\PYGZus{}4b}\PYG{p}{(}\PYG{n}{t}\PYG{p}{,}\PYG{n}{mass\PYGZus{}tau}\PYG{o}{/}\PYG{n}{hc}\PYG{p}{,}\PYG{n}{mass\PYGZus{}e}\PYG{o}{/}\PYG{n}{hc}\PYG{p}{)}\PYG{o}{.+}\PYG{n}{tmr\PYGZus{}4b}\PYG{p}{(}\PYG{n}{t}\PYG{p}{,}\PYG{n}{mass\PYGZus{}tau}\PYG{o}{/}\PYG{n}{hc}\PYG{p}{,}\PYG{n}{mass\PYGZus{}mu}\PYG{o}{/}\PYG{n}{hc}\PYG{p}{)}\PYG{+w}{ }\PYG{c}{\PYGZsh{} fm\PYGZca{}2}
\PYG{l+m+mi}{2}\PYG{o}{\PYGZhy{}}\PYG{n}{element}\PYG{+w}{ }\PYG{k+kt}{Vector}\PYG{p}{\PYGZob{}}\PYG{k+kt}{Float64}\PYG{p}{\PYGZcb{}}\PYG{o}{:}
\PYG{+w}{ }\PYG{l+m+mf}{123.50199420716612}
\PYG{+w}{ }\PYG{l+m+mf}{322.80740959684994}
\end{MintedVerbatim}
Finally, the NLOc time kernel is evaluated through \pkg{tmr\_4c}, which takes two Euclidean time arguments plus the standard input for the leptonic mass. When both are vectors, it returns a matrix with the kernel evaluated at all combinations of the two sets of Euclidean times (a vector if only one of them is):
\begin{MintedVerbatim}[commandchars=\\\{\}]
\PYG{n}{julia}\PYG{o}{\PYGZgt{}}\PYG{+w}{ }\PYG{n}{t}\PYG{+w}{ }\PYG{o}{=}\PYG{+w}{ }\PYG{n}{range}\PYG{p}{(}\PYG{l+m+mf}{0.0}\PYG{p}{,}\PYG{l+m+mf}{1.5}\PYG{p}{,}\PYG{l+m+mi}{4}\PYG{p}{);}\PYG{+w}{ }\PYG{c}{\PYGZsh{} fm}

\PYG{n}{julia}\PYG{o}{\PYGZgt{}}\PYG{+w}{ }\PYG{n}{tau}\PYG{+w}{ }\PYG{o}{=}\PYG{+w}{ }\PYG{n}{range}\PYG{p}{(}\PYG{l+m+mf}{0.0}\PYG{p}{,}\PYG{l+m+mf}{2.0}\PYG{p}{,}\PYG{l+m+mi}{5}\PYG{p}{);}\PYG{+w}{ }\PYG{c}{\PYGZsh{} fm}

\PYG{n}{julia}\PYG{o}{\PYGZgt{}}\PYG{+w}{ }\PYG{n}{tmr\PYGZus{}4c}\PYG{p}{(}\PYG{n}{t}\PYG{p}{,}\PYG{n}{tau}\PYG{p}{,}\PYG{n}{lep}\PYG{o}{=}\PYG{l+s}{\PYGZdq{}mu\PYGZdq{}}\PYG{p}{)}\PYG{+w}{ }\PYG{c}{\PYGZsh{} fm\PYGZca{}4}
\PYG{l+m+mi}{4}\PYG{o}{×}\PYG{l+m+mi}{5}\PYG{+w}{ }\PYG{k+kt}{Matrix}\PYG{p}{\PYGZob{}}\PYG{k+kt}{Float64}\PYG{p}{\PYGZcb{}}\PYG{o}{:}
\PYG{+w}{ }\PYG{l+m+mf}{0.0}\PYG{+w}{  }\PYG{l+m+mf}{0.0}\PYG{+w}{         }\PYG{l+m+mf}{0.0}\PYG{+w}{        }\PYG{l+m+mf}{0.0}\PYG{+w}{        }\PYG{l+m+mf}{0.0}
\PYG{+w}{ }\PYG{l+m+mf}{0.0}\PYG{+w}{  }\PYG{l+m+mf}{0.00989395}\PYG{+w}{  }\PYG{l+m+mf}{0.115674}\PYG{+w}{   }\PYG{l+m+mf}{0.441188}\PYG{+w}{   }\PYG{l+m+mf}{1.08269}
\PYG{+w}{ }\PYG{l+m+mf}{0.0}\PYG{+w}{  }\PYG{l+m+mf}{0.115674}\PYG{+w}{    }\PYG{l+m+mf}{1.48848}\PYG{+w}{    }\PYG{l+m+mf}{5.98371}\PYG{+w}{   }\PYG{l+m+mf}{15.1335}
\PYG{+w}{ }\PYG{l+m+mf}{0.0}\PYG{+w}{  }\PYG{l+m+mf}{0.441188}\PYG{+w}{    }\PYG{l+m+mf}{5.98371}\PYG{+w}{   }\PYG{l+m+mf}{25.0903}\PYG{+w}{    }\PYG{l+m+mf}{65.3478}

\PYG{n}{julia}\PYG{o}{\PYGZgt{}}\PYG{+w}{ }\PYG{n}{tmr\PYGZus{}4c}\PYG{p}{(}\PYG{n}{t}\PYG{p}{,}\PYG{n}{tau}\PYG{p}{,}\PYG{n}{mass\PYGZus{}mu}\PYG{o}{/}\PYG{n}{hc}\PYG{p}{)}\PYG{+w}{ }\PYG{c}{\PYGZsh{} fm\PYGZca{}4}
\PYG{l+m+mi}{4}\PYG{o}{×}\PYG{l+m+mi}{5}\PYG{+w}{ }\PYG{k+kt}{Matrix}\PYG{p}{\PYGZob{}}\PYG{k+kt}{Float64}\PYG{p}{\PYGZcb{}}\PYG{o}{:}
\PYG{+w}{ }\PYG{l+m+mf}{0.0}\PYG{+w}{  }\PYG{l+m+mf}{0.0}\PYG{+w}{         }\PYG{l+m+mf}{0.0}\PYG{+w}{        }\PYG{l+m+mf}{0.0}\PYG{+w}{        }\PYG{l+m+mf}{0.0}
\PYG{+w}{ }\PYG{l+m+mf}{0.0}\PYG{+w}{  }\PYG{l+m+mf}{0.00989395}\PYG{+w}{  }\PYG{l+m+mf}{0.115674}\PYG{+w}{   }\PYG{l+m+mf}{0.441188}\PYG{+w}{   }\PYG{l+m+mf}{1.08269}
\PYG{+w}{ }\PYG{l+m+mf}{0.0}\PYG{+w}{  }\PYG{l+m+mf}{0.115674}\PYG{+w}{    }\PYG{l+m+mf}{1.48848}\PYG{+w}{    }\PYG{l+m+mf}{5.98371}\PYG{+w}{   }\PYG{l+m+mf}{15.1335}
\PYG{+w}{ }\PYG{l+m+mf}{0.0}\PYG{+w}{  }\PYG{l+m+mf}{0.441188}\PYG{+w}{    }\PYG{l+m+mf}{5.98371}\PYG{+w}{   }\PYG{l+m+mf}{25.0903}\PYG{+w}{    }\PYG{l+m+mf}{65.3478}
\end{MintedVerbatim}
When the kernel is needed on the square grid $\tau=t$, the dedicated function \pkg{tmr\_4c\_sym}, which takes a single set of Euclidean times, makes use of the symmetry $\tilde{f}^{(4c)}(t,\tau)=\tilde{f}^{(4c)}(\tau,t)$ to halve the number of evaluations:
\begin{MintedVerbatim}[commandchars=\\\{\}]
\PYG{n}{julia}\PYG{o}{\PYGZgt{}}\PYG{+w}{ }\PYG{n}{tmr\PYGZus{}4c\PYGZus{}sym}\PYG{p}{(}\PYG{n}{t}\PYG{p}{,}\PYG{n}{lep}\PYG{o}{=}\PYG{l+s}{\PYGZdq{}mu\PYGZdq{}}\PYG{p}{)}\PYG{+w}{ }\PYG{c}{\PYGZsh{} fm\PYGZca{}4}
\PYG{l+m+mi}{4}\PYG{o}{×}\PYG{l+m+mi}{4}\PYG{+w}{ }\PYG{k+kt}{Matrix}\PYG{p}{\PYGZob{}}\PYG{k+kt}{Float64}\PYG{p}{\PYGZcb{}}\PYG{o}{:}
\PYG{+w}{ }\PYG{l+m+mf}{0.0}\PYG{+w}{  }\PYG{l+m+mf}{0.0}\PYG{+w}{         }\PYG{l+m+mf}{0.0}\PYG{+w}{        }\PYG{l+m+mf}{0.0}
\PYG{+w}{ }\PYG{l+m+mf}{0.0}\PYG{+w}{  }\PYG{l+m+mf}{0.00989395}\PYG{+w}{  }\PYG{l+m+mf}{0.115674}\PYG{+w}{   }\PYG{l+m+mf}{0.441188}
\PYG{+w}{ }\PYG{l+m+mf}{0.0}\PYG{+w}{  }\PYG{l+m+mf}{0.115674}\PYG{+w}{    }\PYG{l+m+mf}{1.48848}\PYG{+w}{    }\PYG{l+m+mf}{5.98371}
\PYG{+w}{ }\PYG{l+m+mf}{0.0}\PYG{+w}{  }\PYG{l+m+mf}{0.441188}\PYG{+w}{    }\PYG{l+m+mf}{5.98371}\PYG{+w}{   }\PYG{l+m+mf}{25.0903}
\end{MintedVerbatim}
In addition to the TMR kernels, \pkg{hvpKernels.jl} also includes the kernel functions in the space-like representation, called \pkg{sl\_2}, \pkg{sl\_4a}, and \pkg{sl\_4b} for LO, NLOa, and NLOb respectively. These functions take as input the momentum $\omega$ in $\mathrm{GeV}$ and the leptonic mass as described above; \pkg{sl\_4b} also takes the mass of the internal loop, and when called with \pkg{lep} it sums over all other internal loops, lighter and heavier. To avoid large cancellations in floating-point arithmetic, \pkg{sl\_4a} evaluates the closed form of Eq.~\eqref{eq:F4_def} only for $0.3<\omega/m_\ell<3.5$, and its small- and large-$\omega$ expansions outside this range, with a relative precision better than $10^{-9}$ for all $\omega$.
\newpage
\begin{MintedVerbatim}[commandchars=\\\{\}]
\PYG{n}{julia}\PYG{o}{\PYGZgt{}}\PYG{+w}{ }\PYG{n}{w}\PYG{+w}{ }\PYG{o}{=}\PYG{+w}{ }\PYG{l+m+mf}{2.0}\PYG{p}{;}\PYG{+w}{ }\PYG{c}{\PYGZsh{} GeV}

\PYG{n}{julia}\PYG{o}{\PYGZgt{}}\PYG{+w}{ }\PYG{n}{sl\PYGZus{}2}\PYG{p}{(}\PYG{n}{w}\PYG{p}{,}\PYG{n}{mass\PYGZus{}tau}\PYG{p}{)}\PYG{+w}{ }\PYG{c}{\PYGZsh{} GeV\PYGZca{}(\PYGZhy{}2)}
\PYG{l+m+mf}{0.014331416129583016}

\PYG{n}{julia}\PYG{o}{\PYGZgt{}}\PYG{+w}{ }\PYG{n}{sl\PYGZus{}2}\PYG{p}{(}\PYG{n}{w}\PYG{p}{,}\PYG{n}{lep}\PYG{o}{=}\PYG{l+s}{\PYGZdq{}tau\PYGZdq{}}\PYG{p}{)}\PYG{+w}{ }\PYG{c}{\PYGZsh{} GeV\PYGZca{}(\PYGZhy{}2)}
\PYG{l+m+mf}{0.014331416129583016}

\PYG{n}{julia}\PYG{o}{\PYGZgt{}}\PYG{+w}{ }\PYG{n}{sl\PYGZus{}4a}\PYG{p}{(}\PYG{n}{w}\PYG{p}{,}\PYG{n}{mass\PYGZus{}mu}\PYG{p}{)}\PYG{+w}{ }\PYG{c}{\PYGZsh{} GeV\PYGZca{}(\PYGZhy{}2)}
\PYG{o}{\PYGZhy{}}\PYG{l+m+mf}{0.0008907813965182289}

\PYG{n}{julia}\PYG{o}{\PYGZgt{}}\PYG{+w}{ }\PYG{n}{sl\PYGZus{}4b}\PYG{p}{(}\PYG{n}{w}\PYG{p}{,}\PYG{n}{mass\PYGZus{}mu}\PYG{p}{,}\PYG{n}{mass\PYGZus{}e}\PYG{p}{)}\PYG{+w}{ }\PYG{c}{\PYGZsh{} GeV\PYGZca{}(\PYGZhy{}2)}
\PYG{l+m+mf}{1.8995364852463464e\PYGZhy{}5}
\end{MintedVerbatim}
This allows for straightforward numerical cross-checks of our time-kernel estimators:
\begin{MintedVerbatim}[commandchars=\\\{\}]
\PYG{n}{julia}\PYG{o}{\PYGZgt{}}\PYG{+w}{ }\PYG{k}{using}\PYG{+w}{ }\PYG{n}{QuadGK}

\PYG{n}{julia}\PYG{o}{\PYGZgt{}}\PYG{+w}{ }\PYG{k}{function}\PYG{+w}{ }\PYG{n}{tmr\PYGZus{}2\PYGZus{}num}\PYG{p}{(}\PYG{n}{t}\PYG{p}{,}\PYG{+w}{ }\PYG{n}{mass\PYGZus{}l}\PYG{p}{;}\PYG{+w}{ }\PYG{n}{rtol}\PYG{o}{::}\PYG{k+kt}{Float64}\PYG{o}{=}\PYG{l+m+mf}{1e\PYGZhy{}8}\PYG{p}{)}
\PYG{+w}{           }\PYG{n}{g}\PYG{p}{(}\PYG{n}{x}\PYG{p}{)}\PYG{+w}{ }\PYG{o}{=}\PYG{+w}{ }\PYG{n}{x}\PYG{o}{\PYGZca{}}\PYG{l+m+mi}{2}\PYG{+w}{ }\PYG{o}{\PYGZhy{}}\PYG{+w}{ }\PYG{l+m+mi}{4}\PYG{o}{*}\PYG{n}{sin}\PYG{p}{(}\PYG{n}{x}\PYG{o}{/}\PYG{l+m+mi}{2}\PYG{p}{)}\PYG{o}{\PYGZca{}}\PYG{l+m+mi}{2}
\PYG{+w}{           }\PYG{k}{return}\PYG{+w}{ }\PYG{l+m+mi}{8}\PYG{n+nb}{pi}\PYG{o}{\PYGZca{}}\PYG{l+m+mi}{2}\PYG{o}{/}\PYG{n}{mass\PYGZus{}l}\PYG{o}{\PYGZca{}}\PYG{l+m+mi}{2}\PYG{+w}{ }\PYG{o}{*}\PYG{+w}{ }\PYG{n}{quadgk}\PYG{p}{(}\PYG{n}{w}\PYG{+w}{ }\PYG{o}{\PYGZhy{}\PYGZgt{}}\PYG{+w}{ }\PYG{n}{sl\PYGZus{}2}\PYG{p}{(}\PYG{n}{w}\PYG{p}{,}\PYG{+w}{ }\PYG{l+m+mf}{1.0}\PYG{p}{)}\PYG{o}{/}\PYG{n}{w}\PYG{+w}{ }\PYG{o}{*}\PYG{+w}{ }\PYG{n}{g}\PYG{p}{(}\PYG{n}{w}\PYG{o}{*}\PYG{n}{t}\PYG{o}{*}\PYG{n}{mass\PYGZus{}l}\PYG{p}{),}\PYG{+w}{ }\PYG{l+m+mf}{0.0}\PYG{p}{,}\PYG{+w}{ }\PYG{n+nb}{Inf}\PYG{p}{,}\PYG{+w}{ }\PYG{n}{rtol}\PYG{o}{=}\PYG{n}{rtol}\PYG{p}{)[}\PYG{l+m+mi}{1}\PYG{p}{]}
\PYG{+w}{       }\PYG{k}{end}
\PYG{n}{tmr\PYGZus{}2\PYGZus{}num}\PYG{+w}{ }\PYG{p}{(}\PYG{n}{generic}\PYG{+w}{ }\PYG{k}{function}\PYG{+w}{ }\PYG{n}{with}\PYG{+w}{ }\PYG{l+m+mi}{1}\PYG{+w}{ }\PYG{n}{method}\PYG{p}{)}

\PYG{n}{julia}\PYG{o}{\PYGZgt{}}\PYG{+w}{ }\PYG{n}{t}\PYG{+w}{ }\PYG{o}{=}\PYG{+w}{ }\PYG{l+m+mf}{1.5}\PYG{p}{;}\PYG{+w}{ }\PYG{c}{\PYGZsh{} fm}

\PYG{n}{julia}\PYG{o}{\PYGZgt{}}\PYG{+w}{ }\PYG{n}{tmr\PYGZus{}2}\PYG{p}{(}\PYG{n}{t}\PYG{p}{,}\PYG{n}{mass\PYGZus{}mu}\PYG{o}{/}\PYG{n}{hc}\PYG{p}{)}\PYG{+w}{ }\PYG{c}{\PYGZsh{} fm\PYGZca{}2}
\PYG{l+m+mf}{1.353091151808642}

\PYG{n}{julia}\PYG{o}{\PYGZgt{}}\PYG{+w}{ }\PYG{n}{tmr\PYGZus{}2\PYGZus{}num}\PYG{p}{(}\PYG{n}{t}\PYG{p}{,}\PYG{n}{mass\PYGZus{}mu}\PYG{o}{/}\PYG{n}{hc}\PYG{p}{,}\PYG{n}{rtol}\PYG{o}{=}\PYG{l+m+mf}{1e\PYGZhy{}10}\PYG{p}{)}\PYG{+w}{ }\PYG{c}{\PYGZsh{} fm\PYGZca{}2}
\PYG{l+m+mf}{1.3530911517993562}
\end{MintedVerbatim}
The package also includes a set of useful physical constants: the leptonic masses in $\mathrm{GeV}$ (\pkg{mass\_e}, \pkg{mass\_mu}, \pkg{mass\_tau}), the fine-structure constant $\alpha$ (\pkg{alpha}), the conversion factor $\hbar c=0.1973269804$ between $\mathrm{GeV}$ and $\mathrm{fm}$ (\pkg{hc}), and the Euler constant $\gamma_E = 0.5772156649015329$ (\pkg{GammaEuler}). The values of $m_e$, $m_\mu$, and $\alpha$ (at zero momentum transfer) are the CODATA 2022 recommended values~\cite{Mohr:2024kco}, as adopted by the Particle Data Group~\cite{ParticleDataGroup:2024cfk}, from which we also take $m_\tau$.

Given a realistic model for the vector correlator or the subtracted vacuum polarization function (e.g., user-supplied functions $\Pi$ and $G$ from App.~\ref{app:model}), the package allows for a straightforward evaluation of the contribution of each diagram to the $g-2$ in the TMR and in the space-like representation:
\begin{MintedVerbatim}[commandchars=\\\{\}]
\PYG{n}{julia}\PYG{o}{\PYGZgt{}}\PYG{+w}{ }\PYG{p}{(}\PYG{n}{alpha}\PYG{o}{/}\PYG{n+nb}{pi}\PYG{p}{)}\PYG{o}{\PYGZca{}}\PYG{l+m+mi}{2}\PYG{+w}{ }\PYG{o}{*}\PYG{+w}{ }\PYG{n}{quadgk}\PYG{p}{(}\PYG{n}{w2}\PYG{+w}{ }\PYG{o}{\PYGZhy{}\PYGZgt{}}\PYG{+w}{ }\PYG{n}{Pi}\PYG{p}{(}\PYG{n}{w2}\PYG{p}{)}\PYG{+w}{ }\PYG{o}{*}\PYG{+w}{ }\PYG{n}{sl\PYGZus{}2}\PYG{p}{(}\PYG{n}{sqrt}\PYG{p}{(}\PYG{n}{w2}\PYG{p}{),}\PYG{+w}{ }\PYG{n}{mass\PYGZus{}mu}\PYG{p}{),}\PYG{+w}{ }\PYG{l+m+mi}{0}\PYG{p}{,}\PYG{+w}{ }\PYG{n+nb}{Inf}\PYG{p}{,}\PYG{+w}{ }\PYG{n}{rtol}\PYG{o}{=}\PYG{l+m+mf}{1e\PYGZhy{}12}\PYG{p}{)[}\PYG{l+m+mi}{1}\PYG{p}{]}\PYG{+w}{ }\PYG{o}{*}\PYG{+w}{ }\PYG{l+m+mf}{1e10}
\PYG{l+m+mf}{673.0387659333992}

\PYG{n}{julia}\PYG{o}{\PYGZgt{}}\PYG{+w}{ }\PYG{p}{(}\PYG{n}{alpha}\PYG{o}{/}\PYG{n+nb}{pi}\PYG{p}{)}\PYG{o}{\PYGZca{}}\PYG{l+m+mi}{2}\PYG{+w}{ }\PYG{o}{*}\PYG{+w}{ }\PYG{n}{quadgk}\PYG{p}{(}\PYG{n}{t}\PYG{+w}{ }\PYG{o}{\PYGZhy{}\PYGZgt{}}\PYG{+w}{ }\PYG{n}{G}\PYG{p}{(}\PYG{n}{t}\PYG{p}{)}\PYG{+w}{ }\PYG{o}{*}\PYG{+w}{ }\PYG{n}{tmr\PYGZus{}2}\PYG{p}{(}\PYG{n}{t}\PYG{p}{,}\PYG{+w}{ }\PYG{n}{mass\PYGZus{}mu}\PYG{p}{),}\PYG{+w}{ }\PYG{l+m+mi}{0}\PYG{p}{,}\PYG{+w}{ }\PYG{n+nb}{Inf}\PYG{p}{,}\PYG{+w}{ }\PYG{n}{rtol}\PYG{o}{=}\PYG{l+m+mf}{1e\PYGZhy{}12}\PYG{p}{)[}\PYG{l+m+mi}{1}\PYG{p}{]}\PYG{+w}{ }\PYG{o}{*}\PYG{+w}{ }\PYG{l+m+mf}{1e10}
\PYG{l+m+mf}{673.0387659322329}
\end{MintedVerbatim}
All functions accept abstract numerical inputs, allowing for the use of packages such as \pkg{ADerrors.jl}~\cite{Ramos:2018vgu} for automatic error propagation, which uses a dedicated numerical type \pkg{uwreal} of great utility in lattice QCD calculations. Working in lattice units (e.g., the E250 ensemble from the Coordinated Lattice Simulations (CLS) collaboration~\cite{Bruno:2014jqa}), the leptonic mass must be expressed in lattice units, which can be done via a gradient-flow observable such as the Wilson flow scale $t_0$~\cite{Luscher:2010iy} (for the numerical values of $\sqrt{t_0}$, we use~\cite{Bussone:2025wlf} for the physical point and~\cite{RQCD:2022xux} for the E250 ensemble):
\begin{MintedVerbatim}[commandchars=\\\{\}]
\PYG{n}{julia}\PYG{o}{\PYGZgt{}}\PYG{+w}{ }\PYG{k}{using}\PYG{+w}{ }\PYG{n}{ADerrors}

\PYG{n}{julia}\PYG{o}{\PYGZgt{}}\PYG{+w}{ }\PYG{n}{sqrtt0}\PYG{+w}{ }\PYG{o}{=}\PYG{+w}{ }\PYG{n}{uwreal}\PYG{p}{([}\PYG{l+m+mf}{2.2720}\PYG{p}{,}\PYG{l+m+mf}{0.0033}\PYG{p}{],}\PYG{l+s}{\PYGZdq{}sqrt(t0) b=3.55\PYGZdq{}}\PYG{p}{);}\PYG{+w}{ }\PYG{c}{\PYGZsh{} [2211.03744]}

\PYG{n}{julia}\PYG{o}{\PYGZgt{}}\PYG{+w}{ }\PYG{n}{sqrtt0\PYGZus{}ph}\PYG{+w}{ }\PYG{o}{=}\PYG{+w}{ }\PYG{n}{uwreal}\PYG{p}{([}\PYG{l+m+mf}{0.1440}\PYG{p}{,}\PYG{+w}{ }\PYG{l+m+mf}{0.0007}\PYG{p}{],}\PYG{l+s}{\PYGZdq{}sqrt(t0) ph\PYGZdq{}}\PYG{p}{);}\PYG{+w}{ }\PYG{c}{\PYGZsh{} [2510.20450]}

\PYG{n}{julia}\PYG{o}{\PYGZgt{}}\PYG{+w}{ }\PYG{n}{T}\PYG{+w}{ }\PYG{o}{=}\PYG{+w}{ }\PYG{l+m+mi}{192}\PYG{p}{;}\PYG{+w}{ }\PYG{c}{\PYGZsh{} temporal extent of E250}

\PYG{n}{julia}\PYG{o}{\PYGZgt{}}\PYG{+w}{ }\PYG{n}{tmr}\PYG{+w}{ }\PYG{o}{=}\PYG{+w}{ }\PYG{n}{tmr\PYGZus{}2}\PYG{p}{(}\PYG{l+m+mi}{0}\PYG{o}{:}\PYG{n}{T}\PYG{o}{\PYGZhy{}}\PYG{l+m+mi}{1}\PYG{p}{,(}\PYG{n}{mass\PYGZus{}mu}\PYG{o}{/}\PYG{n}{hc}\PYG{p}{)}\PYG{o}{*}\PYG{p}{(}\PYG{n}{sqrtt0\PYGZus{}ph}\PYG{o}{/}\PYG{n}{sqrtt0}\PYG{p}{));}

\PYG{n}{julia}\PYG{o}{\PYGZgt{}}\PYG{+w}{ }\PYG{n}{uwerr}\PYG{o}{.}\PYG{p}{(}\PYG{n}{tmr}\PYG{p}{);}\PYG{+w}{ }\PYG{n}{tmr}
\PYG{l+m+mi}{192}\PYG{o}{\PYGZhy{}}\PYG{n}{element}\PYG{+w}{ }\PYG{k+kt}{Vector}\PYG{p}{\PYGZob{}}\PYG{k+kt}{uwreal}\PYG{p}{\PYGZcb{}}\PYG{o}{:}
\PYG{+w}{ }\PYG{n+nb}{NaN}\PYG{+w}{ }\PYG{o}{+/\PYGZhy{}}\PYG{+w}{ }\PYG{n+nb}{NaN}
\PYG{+w}{ }\PYG{l+m+mf}{0.0012617654490521114}\PYG{+w}{ }\PYG{o}{+/\PYGZhy{}}\PYG{+w}{ }\PYG{l+m+mf}{1.279207982178635e\PYGZhy{}5}
\PYG{+w}{ }\PYG{l+m+mf}{0.020142268371235908}\PYG{+w}{ }\PYG{o}{+/\PYGZhy{}}\PYG{+w}{ }\PYG{l+m+mf}{0.00020381073203053885}
\PYG{+w}{ }\PYG{l+m+mf}{0.10164067984258612}\PYG{+w}{ }\PYG{o}{+/\PYGZhy{}}\PYG{+w}{ }\PYG{l+m+mf}{0.0010256958857166236}
\PYG{+w}{ }\PYG{l+m+mf}{0.3199480639889677}\PYG{+w}{ }\PYG{o}{+/\PYGZhy{}}\PYG{+w}{ }\PYG{l+m+mf}{0.0032181946859361254}
\PYG{+w}{ }\PYG{l+m+mf}{0.7774851074794562}\PYG{+w}{ }\PYG{o}{+/\PYGZhy{}}\PYG{+w}{ }\PYG{l+m+mf}{0.007791185065101185}
\PYG{+w}{ }\PYG{l+m+mf}{1.6037779688021052}\PYG{+w}{ }\PYG{o}{+/\PYGZhy{}}\PYG{+w}{ }\PYG{l+m+mf}{0.016005347915345688}
\PYG{+w}{ }\PYG{o}{⋮}
\PYG{+w}{ }\PYG{l+m+mf}{302359.3103496253}\PYG{+w}{ }\PYG{o}{+/\PYGZhy{}}\PYG{+w}{ }\PYG{l+m+mf}{1090.774958189736}
\PYG{+w}{ }\PYG{l+m+mf}{306784.29095314076}\PYG{+w}{ }\PYG{o}{+/\PYGZhy{}}\PYG{+w}{ }\PYG{l+m+mf}{1102.228583442014}
\PYG{+w}{ }\PYG{l+m+mf}{311245.1207257317}\PYG{+w}{ }\PYG{o}{+/\PYGZhy{}}\PYG{+w}{ }\PYG{l+m+mf}{1113.716089123978}
\PYG{+w}{ }\PYG{l+m+mf}{315741.8351267047}\PYG{+w}{ }\PYG{o}{+/\PYGZhy{}}\PYG{+w}{ }\PYG{l+m+mf}{1125.237176777698}
\PYG{+w}{ }\PYG{l+m+mf}{320274.4691169907}\PYG{+w}{ }\PYG{o}{+/\PYGZhy{}}\PYG{+w}{ }\PYG{l+m+mf}{1136.7915514403403}
\PYG{+w}{ }\PYG{l+m+mf}{324843.05716801935}\PYG{+w}{ }\PYG{o}{+/\PYGZhy{}}\PYG{+w}{ }\PYG{l+m+mf}{1148.3789216002885}
\end{MintedVerbatim}
In this case, the first entry of the time kernel is \pkg{NaN +/- NaN}, because the special case $t=0$ is not detected for non-standard numerical types and the logarithmic terms of the expansion return \pkg{NaN} (for \pkg{tmr\_4c} and \pkg{tmr\_4c\_sym}, this affects every entry with $t=0$ or $\tau=0$, i.e., a whole row or column). This is easily resolved by setting the $0^{\mathrm{th}}$ time slice to its physical value for all time kernels:
\begin{MintedVerbatim}[commandchars=\\\{\}]
\PYG{n}{julia}\PYG{o}{\PYGZgt{}}\PYG{+w}{ }\PYG{n}{tmr}\PYG{p}{[}\PYG{l+m+mi}{1}\PYG{p}{]}\PYG{+w}{ }\PYG{o}{=}\PYG{+w}{ }\PYG{n}{uwreal}\PYG{p}{(}\PYG{l+m+mf}{0.0}\PYG{p}{);}
\end{MintedVerbatim}
When using more standard numerical inputs (e.g. \pkg{Int64}, \pkg{Float64}, \dots), this step is automatically implemented by the kernel functions.

%% file: appendix/tables.tex
\section{Coefficient tables}\label{app:tables}

\subsection{NLOb}

\newgeometry{left=3.5cm, right=2.5cm, top=4.0cm, bottom=-1.5cm}
\thispagestyle{empty}

\rotatebox{90}{%
\begin{minipage}{\textheight}
    \centering
    \input{tables/NLOb_coef_e.tex}
    \input{tables/NLOb_coef_g.tex}
\end{minipage}%
}

\restoregeometry%

\newcommand{\coeftablegap}{\par\vspace{1cm}}

\input{tables/NLOb_coef_f_h.tex}
\coeftablegap%
\input{tables/NLOb_coef_aM_bM.tex}

\clearpage

\input{tables/NLOb_coef_cM_dM.tex}
\coeftablegap%
\input{tables/NLOb_coef_eM.tex}

\clearpage

\input{tables/NLOb_coef_fM.tex}


\newgeometry{left=4.0cm, right=0.5cm, top=5.0cm, bottom=0.5cm}

\rotatebox{90}{%
\begin{minipage}{\textheight}
    \centering
    \input{tables/NLOb_coef_supp.tex}

\end{minipage}%
}

\restoregeometry%

\input{tables/NLOb_coef_suppM}
\clearpage

\subsection{NLOc}

\input{tables/NLOc_coef.tex}

\clearpage

%% file: tables/NLOb_coef_e.tex
\begin{table}[H]
\scriptsize
\centering
\renewcommand{\arraystretch}{1.4}
\caption{Values for $e_{nm}$, where $L\equiv\ln M$. All coefficients not explicitly shown are zero.}
\begin{tabular}{c | c c c c c}
n & $m = 0$ & $m = 2$ & $m = 4$ & $m = 6$ & $m = 8$\\
\noalign{\smallskip}\hline\noalign{\smallskip}
$4$ & $-\frac{2 L}{9}-\frac{1}{18}$ & $1$ & $4 L^2+4$ & $-\frac{8 L^2}{3}+\frac{28 L}{9}-\frac{46}{27}$ & $\frac{47}{50}-\frac{6 L}{5}$ \\
$6$ & $\frac{169 L}{90}-\frac{36931}{10800}$ & $-\frac{2}{3}$ & $-2 L-2$ & $\frac{16 L^2}{3}+\frac{56 L}{9}+\frac{80}{27}$ & $-6 L^2+\frac{11 L}{2}-\frac{43}{16}$ \\
$8$ & $\frac{1604 L}{105}-\frac{210047}{8820}$ & $\frac{704}{105}$ & $\frac{4 L}{3}-\frac{10}{9}$ & $-\frac{8 L}{3}-\frac{38}{9}$ & $12 L^2+17 L+\frac{63}{8}$ \\
$10$ & $\frac{11018 L}{135}-\frac{21513067}{170100}$ & $\frac{5344}{105}$ & $\frac{17550779}{396900}-\frac{4756 L}{315}$ & $\frac{16 L}{9}-\frac{4}{9}$ & $-6 L-\frac{41}{4}$ \\
$12$ & $\frac{29412 L}{77}-\frac{2894965393}{4802490}$ & $\frac{130858}{495}$ & $\frac{1206809563}{4002075}-\frac{127228 L}{1155}$ & $\frac{1883184914}{36018675}-\frac{228584 L}{10395}$ & $4 L-\frac{1}{2}$ \\
$14$ & $\frac{612359 L}{364}-\frac{2138512657033}{787026240}$ & $\frac{1218348}{1001}$ & $\frac{127013964109}{82818450}-\frac{3616148 L}{6435}$ & $\frac{99638442364}{289864575}-\frac{7043536 L}{45045}$ & $\frac{6695410949}{55212300}-\frac{796358 L}{15015}$ \\
$16$ & $\frac{967681 L}{135}-\frac{82365133883}{6949800}$ & $\frac{965085}{182}$ & $\frac{761763635183}{108216108}-\frac{2560820 L}{1001}$ & $\frac{428362589497}{248455350}-\frac{15209336 L}{19305}$ & $\frac{403592742967}{515314800}-\frac{1853977 L}{5005}$ \\
$18$ & $\frac{13741442 L}{459}-\frac{101648836935029}{2008492200}$ & $\frac{17151277}{765}$ & $\frac{58307355653567}{1895421528}-\frac{17107145 L}{1547}$ & $\frac{184237817350667}{23455841409}-\frac{544829680 L}{153153}$ & $\frac{124104348035623}{31912709400}-\frac{22480826 L}{12155}$ \\
$20$ & $\frac{2708773132 L}{21945}-\frac{272062917990438103}{1277158182300}$ & $\frac{1353220726}{14535}$ & $\frac{3951352873426328}{30211070175}-\frac{675640394 L}{14535}$ & $\frac{8767893549452644}{256592689353}-\frac{1347926756 L}{88179}$ & $\frac{66208176830473529}{3763359443844}-\frac{2683508452 L}{323323}$ \\
$22$ & $\frac{349608740 L}{693}-\frac{143168111013691151}{161325244080}$ & $\frac{2795440492}{7315}$ & $\frac{462494576627921483}{845909964900}-\frac{2793108812 L}{14535}$ & $\frac{91904978008606424}{634432473675}-\frac{2789228936 L}{43605}$ & $\frac{17364548650348775}{228082390536}-\frac{1043445327 L}{29393}$ \\
$24$ & $\frac{16542939190 L}{8073}-\frac{39648833260883466677}{10806172437060}$ & $\frac{8268943735}{5313}$ & $\frac{254493286584114300817}{112602779739450}-\frac{132237346072 L}{168245}$ & $\frac{202849476857291708837}{335614778574075}-\frac{264260177584 L}{1002915}$ & $\frac{95891552181522708307}{298324247621400}-\frac{16493951812 L}{111435}$ \\
$26$ & $\frac{169660886992 L}{20475}-\frac{2066775856731885303313}{137034795397500}$ & $\frac{84815201126}{13455}$ & $\frac{1648232909159109674719}{177793862746500}-\frac{84789942526 L}{26565}$ & $\frac{10537105313665625555402}{4222604240229375}-\frac{2711963087072 L}{2523675}$ & $\frac{4984756687188272407151}{3729053095267500}-\frac{338727242684 L}{557175}$ \\
$28$ & $\frac{208288358800 L}{6237}-\frac{2760330939401667649181}{44724543113250}$ & $\frac{520668477976}{20475}$ & $\frac{1094517880631620904114}{28945104742125}-\frac{520577023756 L}{40365}$ & $\frac{12274302884650696941196}{1200108573538875}-\frac{1040850944312 L}{239085}$ & $\frac{46483816081660999320859}{8445208480458750}-\frac{2080715583304 L}{841225}$ \\
$30$ & $\frac{1027838381233 L}{7656}-\frac{19232398525323098271692683}{76420755826272000}$ & $\frac{6166722206768}{60291}$ & $\frac{3793236255849090686929301}{24695627770563750}-\frac{30830570730448 L}{593775}$ & $\frac{3045196077582565137399176}{73028499264381375}-\frac{61650532771376 L}{3511755}$ & $\frac{10097154428515146956581441}{448573915709419500}-\frac{7704119098222 L}{770385}$ \\
\end{tabular}\label{tab:NLOb_coef_e}
\end{table}

%% file: tables/NLOb_coef_g.tex
\begin{table}[H]
\scriptsize
\centering
\renewcommand{\arraystretch}{1.4}
\caption{Values for $g_{nm}$, where $L\equiv\ln M$. All coefficients not explicitly shown are zero.}
\begin{tabular}{c|ccccc}
n & $m = 0$ & $m = 2$ & $m = 4$ & $m = 6$ & $m = 8$\\
\noalign{\smallskip}\hline\noalign{\smallskip}
$4$ & $0$ & $0$ & $0$ & $0$ & $0$ \\
$6$ & $\frac{97}{45}-\frac{4 L}{3}$ & $0$ & $0$ & $0$ & $0$ \\
$8$ & $\frac{1583}{105}-8 L$ & $-4$ & $0$ & $0$ & $0$ \\
$10$ & $\frac{10562}{135}-\frac{112 L}{3}$ & $-24$ & $8 L-\frac{8011}{315}$ & $0$ & $0$ \\
$12$ & $\frac{251684}{693}-160 L$ & $-112$ & $48 L-\frac{185902}{1155}$ & $\frac{32 L}{3}-\frac{307124}{10395}$ & $0$ \\
$14$ & $\frac{871433}{546}-660 L$ & $-480$ & $224 L-\frac{5047292}{6435}$ & $64 L-\frac{8412904}{45045}$ & $24 L-\frac{1006568}{15015}$ \\
$16$ & $\frac{1835959}{270}-\frac{8008 L}{3}$ & $-1980$ & $960 L-\frac{10466956}{3003}$ & $\frac{896 L}{3}-\frac{17570552}{19305}$ & $144 L-\frac{2106229}{5005}$ \\
$18$ & $\frac{21741802}{765}-\frac{32032 L}{3}$ & $-8008$ & $3960 L-\frac{45885963}{3094}$ & $1280 L-\frac{206607056}{51051}$ & $672 L-\frac{24804862}{12155}$ \\
$20$ & $\frac{171608860}{1463}-42432 L$ & $-32032$ & $16016 L-\frac{59715011}{969}$ & $5280 L-\frac{506619670}{29393}$ & $2880 L-\frac{2923321740}{323323}$ \\
$22$ & $\frac{221733355}{462}-167960 L$ & $-127296$ & $64064 L-\frac{81545956}{323}$ & $\frac{64064 L}{3}-\frac{208425692}{2907}$ & $11880 L-\frac{2257491825}{58786}$ \\
$24$ & $\frac{5251828975}{2691}-\frac{1989680 L}{3}$ & $-503880$ & $254592 L-\frac{34489442472}{33649}$ & $\frac{256256 L}{3}-\frac{19661441456}{66861}$ & $48048 L-\frac{1184221517}{7429}$ \\
$26$ & $\frac{53918626534}{6825}-2615008 L$ & $-1989680$ & $1007760 L-\frac{36626670967}{8855}$ & $339456 L-\frac{1005477461344}{841225}$ & $192192 L-\frac{121222825268}{185725}$ \\
$28$ & $\frac{993906911612}{31185}-\frac{30904640 L}{3}$ & $-7845024$ & $3979360 L-\frac{670965894406}{40365}$ & $1343680 L-\frac{1154533778012}{239085}$ & $763776 L-\frac{2228754122824}{841225}$ \\
$30$ & $\frac{7363774861147}{57420}-40562340 L$ & $-30904640$ & $15690048 L-\frac{39547820883388}{593775}$ & $\frac{15917440 L}{3}-\frac{68226557140376}{3511755}$ & $3023280 L-\frac{8237183447197}{770385}$ \\
\end{tabular}
\label{tab:NLOb_coef_g}
\end{table}

%% file: tables/NLOb_coef_f_h.tex
\begin{table}[H]
\scriptsize
\centering
\renewcommand{\arraystretch}{1.4}
\caption{Values for $h_{nm}$ (left) and $f_{nm}$ (right). All coefficients not explicitly shown are zero. Notice the particular non-zero coefficient for an odd power of $M$ in $f_{nm}$.}
\begin{tabular}{c|cccc|ccccc}
n & $m = 0$ & $m = 4$ & $m = 6$ & $m = 8$ & $m = 0$ & $m = 3$ & $m = 4$ & $m = 6$ & $m = 8$\\
\noalign{\smallskip}\hline\noalign{\smallskip}
$4$ & $0$ & $0$ & $0$ & $0$ & $0$ & $-\frac{2}{3}$ & $\frac{2}{3}$ & $-\frac{4}{9}$ & $0$ \\
$6$ & $-\frac{2}{3}$ & $0$ & $0$ & $0$ & $\frac{1}{6}$ & $0$ & $0$ & $\frac{8}{9}$ & $-1$ \\
$8$ & $-4$ & $0$ & $0$ & $0$ & $1$ & $0$ & $0$ & $0$ & $2$ \\
$10$ & $-\frac{56}{3}$ & $4$ & $0$ & $0$ & $\frac{14}{3}$ & $0$ & $-1$ & $0$ & $0$ \\
$12$ & $-80$ & $24$ & $\frac{16}{3}$ & $0$ & $20$ & $0$ & $-6$ & $-\frac{4}{3}$ & $0$ \\
$14$ & $-330$ & $112$ & $32$ & $12$ & $\frac{165}{2}$ & $0$ & $-28$ & $-8$ & $-3$ \\
$16$ & $-\frac{4004}{3}$ & $480$ & $\frac{448}{3}$ & $72$ & $\frac{1001}{3}$ & $0$ & $-120$ & $-\frac{112}{3}$ & $-18$ \\
$18$ & $-\frac{16016}{3}$ & $1980$ & $640$ & $336$ & $\frac{4004}{3}$ & $0$ & $-495$ & $-160$ & $-84$ \\
$20$ & $-21216$ & $8008$ & $2640$ & $1440$ & $5304$ & $0$ & $-2002$ & $-660$ & $-360$ \\
$22$ & $-83980$ & $32032$ & $\frac{32032}{3}$ & $5940$ & $20995$ & $0$ & $-8008$ & $-\frac{8008}{3}$ & $-1485$ \\
$24$ & $-\frac{994840}{3}$ & $127296$ & $\frac{128128}{3}$ & $24024$ & $\frac{248710}{3}$ & $0$ & $-31824$ & $-\frac{32032}{3}$ & $-6006$ \\
$26$ & $-1307504$ & $503880$ & $169728$ & $96096$ & $326876$ & $0$ & $-125970$ & $-42432$ & $-24024$ \\
$28$ & $-\frac{15452320}{3}$ & $1989680$ & $671840$ & $381888$ & $\frac{3863080}{3}$ & $0$ & $-497420$ & $-167960$ & $-95472$ \\
$30$ & $-20281170$ & $7845024$ & $\frac{7958720}{3}$ & $1511640$ & $\frac{10140585}{2}$ & $0$ & $-1961256$ & $-\frac{1989680}{3}$ & $-377910$ \\
\end{tabular}\label{tab:NLOb_coef_f_h}
\end{table}

%% file: tables/NLOb_coef_aM_bM.tex
\begin{table}[H]
\scriptsize
\centering
\renewcommand{\arraystretch}{1.4}
\caption{Values for $a^{(M)}_{nm}$ (left) and $b^{(M)}_{nm}$ (right). All coefficients not explicitly shown are zero.}\label{tab:NLOb_coef_aM_bM}
\begin{tabular}{c|cc|cc}
n & $m = 0$ & $m = 2$ & $m = 0$ & $m = 2$\\
\noalign{\smallskip}\hline\noalign{\smallskip}
$0$ & $-\frac{28}{27}$ & $1$ & $\frac{1}{18}$ & $0$ \\
$2$ & $4$ & $-\frac{35}{4}$ & $0$ & $\frac{1}{6}$ \\
$4$ & $\frac{499}{18}$ & $-\frac{271}{27}$ & $-\frac{1}{3}$ & $\frac{2}{9}$ \\
$6$ & $\frac{18898}{675}$ & $-\frac{33661}{1200}$ & $-\frac{4}{9}$ & $\frac{1}{2}$ \\
$8$ & $\frac{2063839}{29400}$ & $-\frac{655247}{7350}$ & $-1$ & $\frac{4}{3}$ \\
$10$ & $\frac{20855137}{99225}$ & $-\frac{2900737}{9720}$ & $-\frac{8}{3}$ & $\frac{35}{9}$ \\
$12$ & $\frac{398969557}{588060}$ & $-\frac{305138663}{296450}$ & $-\frac{70}{9}$ & $12$ \\
$14$ & $\frac{57220138127}{25050025}$ & $-\frac{20569590283}{5678400}$ & $-24$ & $\frac{77}{2}$ \\
$16$ & $\frac{7479523799}{946400}$ & $-\frac{15405644111}{1190700}$ & $-77$ & $\frac{1144}{9}$ \\
$18$ & $\frac{177631245077}{6372450}$ & $-\frac{4765987272761}{101959200}$ & $-\frac{2288}{9}$ & $429$ \\
$20$ & $\frac{1835617719127049}{18403635600}$ & $-\frac{393980732821481}{2311598520}$ & $-858$ & $\frac{4420}{3}$ \\
$22$ & $\frac{417160302881881}{1155799260}$ & $-\frac{21869816926451}{34927200}$ & $-\frac{8840}{3}$ & $\frac{46189}{9}$ \\
$24$ & $\frac{4058387430221813}{3079414800}$ & $-\frac{52590176817009709}{22716794100}$ & $-\frac{92378}{9}$ & $18088$ \\
$26$ & $\frac{1376700348334158853}{283959926250}$ & $-\frac{179091847399567733}{20810790000}$ & $-36176$ & $\frac{193154}{3}$ \\
$28$ & $\frac{5042157938674055791}{280945665000}$ & $-\frac{201233774441845423}{6261074820}$ & $-\frac{386308}{3}$ & $\frac{2080120}{9}$ \\
$30$ & $\frac{175847613824717349079}{2632781961810}$ & $-\frac{26001590656025034711}{215726807296}$ & $-\frac{4160240}{9}$ & $\frac{1671525}{2}$ \\
\end{tabular}
\end{table}

%% file: tables/NLOb_coef_cM_dM.tex
\begin{table}[H]
\scriptsize
\centering
\renewcommand{\arraystretch}{1.4}
\caption{Values for $c^{(M)}_{nm}$ (left) and $d^{(M)}_{nm}$ (right). All coefficients not explicitly shown are zero.}
\begin{tabular}{c|cc|cc}
n & $m = 0$ & $m = 2$ & $m = 0$ & $m = 2$\\
\noalign{\smallskip}\hline\noalign{\smallskip}
$0$ & $-\frac{10}{9}$ & $2$ & $-\frac{2}{3}$ & $0$ \\
$2$ & $-4$ & $7$ & $0$ & $-2$ \\
$4$ & $-\frac{56}{3}$ & $\frac{28}{3}$ & $4$ & $-\frac{8}{3}$ \\
$6$ & $-\frac{1016}{45}$ & $\frac{239}{10}$ & $\frac{16}{3}$ & $-6$ \\
$8$ & $-\frac{1898}{35}$ & $\frac{7396}{105}$ & $12$ & $-16$ \\
$10$ & $-\frac{48632}{315}$ & $\frac{5992}{27}$ & $32$ & $-\frac{140}{3}$ \\
$12$ & $-\frac{141484}{297}$ & $\frac{280416}{385}$ & $\frac{280}{3}$ & $-144$ \\
$14$ & $-\frac{7718496}{5005}$ & $\frac{639243}{260}$ & $288$ & $-462$ \\
$16$ & $-\frac{335137}{65}$ & $\frac{8007428}{945}$ & $924$ & $-\frac{4576}{3}$ \\
$18$ & $-\frac{283463752}{16065}$ & $\frac{3531385}{119}$ & $\frac{9152}{3}$ & $-5148$ \\
$20$ & $-\frac{694855018}{11305}$ & $\frac{1386072220}{13167}$ & $10296$ & $-17680$ \\
$22$ & $-\frac{2858811800}{13167}$ & $\frac{356604274}{945}$ & $35360$ & $-\frac{184756}{3}$ \\
$24$ & $-\frac{16859682034}{21735}$ & $\frac{67323727216}{49335}$ & $\frac{369512}{3}$ & $-217056$ \\
$26$ & $-\frac{690041313568}{246675}$ & $\frac{86133118646}{17325}$ & $434112$ & $-772616$ \\
$28$ & $-\frac{528484528876}{51975}$ & $\frac{211141986280}{11583}$ & $1545232$ & $-\frac{8320480}{3}$ \\
$30$ & $-\frac{12498954807376}{335907}$ & $\frac{15607827356775}{232232}$ & $\frac{16640960}{3}$ & $-10029150$ \\
\end{tabular}
\label{tab:NLOb_coef_cM_dM}
\end{table}

%% file: tables/NLOb_coef_eM.tex
\begin{table}[H]
\scriptsize
\centering
\renewcommand{\arraystretch}{1.4}
\caption{Values for $e^{(M)}_{nm}$. All coefficients not explicitly shown are zero.}\label{tab:NLOb_coef_eM}
\begin{tabular}{c|ccccc}
n & $m = 0$ & $m = 2$ & $m = 4$ & $m = 6$ & $m = 8$\\
\noalign{\smallskip}\hline\noalign{\smallskip}
$0$ & $-\frac{1}{18}$ & $-\frac{15}{8}$ & $\frac{175}{256}$ & $\frac{7}{192}$ & $\frac{1287}{131072}$ \\
$2$ & $\frac{1}{3}$ & $-\frac{125}{48}$ & $\frac{35}{96}$ & $\frac{231}{4096}$ & $\frac{869}{40960}$ \\
$4$ & $\frac{76}{75}$ & $-\frac{39}{20}$ & $\frac{1533}{2560}$ & $\frac{371}{3200}$ & $\frac{3201}{65536}$ \\
$6$ & $\frac{1898}{2205}$ & $-\frac{5379}{1568}$ & $\frac{109}{84}$ & $\frac{1715}{6144}$ & $\frac{503613}{4014080}$ \\
$8$ & $\frac{2987}{1890}$ & $-\frac{5827}{756}$ & $\frac{50225}{15552}$ & $\frac{947}{1280}$ & $\frac{454993}{1310720}$ \\
$10$ & $\frac{138778}{38115}$ & $-\frac{21385}{1089}$ & $\frac{33897}{3872}$ & $\frac{85701}{40960}$ & $\frac{217723}{215040}$ \\
$12$ & $\frac{473683}{50193}$ & $-\frac{704304}{13013}$ & $\frac{4354581}{173056}$ & $\frac{35717}{5760}$ & $\frac{14090571}{4587520}$ \\
$14$ & $\frac{659224}{25025}$ & $-\frac{655259}{4160}$ & $\frac{489203}{6480}$ & $\frac{389961}{20480}$ & $\frac{33050953}{3440640}$ \\
$16$ & $\frac{5817449}{75140}$ & $-\frac{34752289}{72828}$ & $\frac{17316585}{73984}$ & $\frac{1015807}{16896}$ & $\frac{10591009}{344064}$ \\
$18$ & $\frac{1370957302}{5799465}$ & $-\frac{1024823085}{687344}$ & $\frac{1703491205}{2287296}$ & $\frac{55913}{288}$ & $\frac{10715559}{106496}$ \\
$20$ & $\frac{352970189}{474810}$ & $-\frac{1760303675}{368676}$ & $\frac{175656767}{72576}$ & $\frac{350688529}{549120}$ & $\frac{2013407903}{6021120}$ \\
$22$ & $\frac{16670960410}{6965343}$ & $-\frac{4159147291}{266616}$ & $\frac{58127436269}{7262112}$ & $\frac{11265917}{5280}$ & $\frac{900132847}{798720}$ \\
$24$ & $\frac{42684627973}{5433750}$ & $-\frac{21306376199}{411125}$ & $\frac{42551729623}{1584000}$ & $\frac{11899794487}{1647360}$ & $\frac{916999350471}{238551040}$ \\
$26$ & $\frac{523480128376}{19980675}$ & $-\frac{130686963769}{748440}$ & $\frac{913707010825}{10007712}$ & $\frac{173857061065}{7028736}$ & $\frac{251860787575}{19009536}$ \\
$28$ & $\frac{3871669550951}{43710975}$ & $-\frac{3867105217925}{6494202}$ & $\frac{77262773596275}{246298624}$ & $\frac{26618340795}{311168}$ & $\frac{1099347691675}{23855104}$ \\
$30$ & $\frac{97798535582284}{322806627}$ & $-\frac{7327512407784375}{3570799232}$ & $\frac{40672449865235}{37379056}$ & $\frac{1048791132833}{3514368}$ & $\frac{311273921263041}{1926299648}$ \\
\end{tabular}
\end{table}

%% file: tables/NLOb_coef_fM.tex
\begin{table}[H]
\scriptsize
\centering
\renewcommand{\arraystretch}{1.4}
\caption{Values for $f^{(M)}_{nm}$. All coefficients not explicitly shown are zero.}\label{tab:NLOb_coef_fM}
\begin{tabular}{c|ccccc}
n & $m = 0$ & $m = 2$ & $m = 4$ & $m = 6$ & $m = 8$\\
\noalign{\smallskip}\hline\noalign{\smallskip}
$0$ & $\frac{1}{3}$ & $0$ & $-\frac{35}{64}$ & $-\frac{7}{128}$ & $-\frac{297}{16384}$ \\
$2$ & $0$ & $\frac{5}{4}$ & $-\frac{35}{144}$ & $-\frac{21}{512}$ & $-\frac{33}{2048}$ \\
$4$ & $-\frac{2}{5}$ & $1$ & $-\frac{21}{64}$ & $-\frac{21}{320}$ & $-\frac{231}{8192}$ \\
$6$ & $-\frac{8}{21}$ & $\frac{45}{28}$ & $-\frac{5}{8}$ & $-\frac{35}{256}$ & $-\frac{891}{14336}$ \\
$8$ & $-\frac{2}{3}$ & $\frac{10}{3}$ & $-\frac{1225}{864}$ & $-\frac{21}{64}$ & $-\frac{2541}{16384}$ \\
$10$ & $-\frac{16}{11}$ & $\frac{175}{22}$ & $-\frac{315}{88}$ & $-\frac{441}{512}$ & $-\frac{429}{1024}$ \\
$12$ & $-\frac{140}{39}$ & $\frac{270}{13}$ & $-\frac{8085}{832}$ & $-\frac{77}{32}$ & $-\frac{9801}{8192}$ \\
$14$ & $-\frac{48}{5}$ & $\frac{231}{4}$ & $-\frac{1001}{36}$ & $-\frac{9009}{1280}$ & $-\frac{7293}{2048}$ \\
$16$ & $-\frac{462}{17}$ & $\frac{2860}{17}$ & $-\frac{45045}{544}$ & $-\frac{1365}{64}$ & $-\frac{89661}{8192}$ \\
$18$ & $-\frac{4576}{57}$ & $\frac{19305}{38}$ & $-\frac{38675}{152}$ & $-\frac{17017}{256}$ & $-\frac{35343}{1024}$ \\
$20$ & $-\frac{1716}{7}$ & $\frac{11050}{7}$ & $-\frac{230945}{288}$ & $-\frac{6783}{32}$ & $-\frac{3187041}{28672}$ \\
$22$ & $-\frac{17680}{23}$ & $\frac{230945}{46}$ & $-\frac{237405}{92}$ & $-\frac{88179}{128}$ & $-\frac{373065}{1024}$ \\
$24$ & $-\frac{184756}{75}$ & $\frac{81396}{5}$ & $-\frac{676039}{80}$ & $-\frac{364021}{160}$ & $-\frac{19857717}{16384}$ \\
$26$ & $-\frac{72352}{9}$ & $\frac{482885}{9}$ & $-\frac{9100525}{324}$ & $-\frac{3900225}{512}$ & $-\frac{2091045}{512}$ \\
$28$ & $-\frac{772616}{29}$ & $\frac{5200300}{29}$ & $-\frac{175510125}{1856}$ & $-\frac{412965}{16}$ & $-\frac{113998005}{8192}$ \\
$30$ & $-\frac{8320480}{93}$ & $\frac{75218625}{124}$ & $-\frac{19959975}{62}$ & $-\frac{22621305}{256}$ & $-\frac{98059005}{2048}$ \\
\end{tabular}
\end{table}

%% file: tables/NLOb_coef_supp.tex
\begin{table}[H]
\scriptsize
\centering
\caption{Values for $\alpha_{nm}$, where $L\equiv\ln M$. All coefficients not explicitly shown are zero.}\label{tab:NLOb_coef_alpha}
\renewcommand{\arraystretch}{1.4}
\begin{tabular}{c| r@{.}l@{}r@{.}l r@{.}l r@{.}l@{}r@{.}l r@{.}l@{}r@{.}l r@{.}l@{}r@{.}l }
n & \multicolumn{4}{c}{$m = 0$} & \multicolumn{2}{c}{$m = 2$} & \multicolumn{4}{c}{$m = 4$} & \multicolumn{4}{c}{$m = 6$} & \multicolumn{4}{c}{$m = 8$}\\
\noalign{\smallskip}\hline\noalign{\smallskip}
$0$  & $ 0$&$015661794$        &$+0$&$289502711 L$         & $ 0$&$185717185$         & $ 0$&$081762632$        &$-0$&$081538232 L$         & $ 0$&$009999807        $&$-0$&$024343448 L$         & $ 0$&$003475084        $&$-0$&$012452964 L$         \\
$1$  & $-0$&$023124788$        &$+0$&$130169404 L$         & $ 0$&$050480949$         & $ 0$&$016139380$        &$-0$&$011538537 L$         & $ 0$&$001473534        $&$-0$&$001063651 L$         & $ 0$&$000302677        $&$+0$&$000391471 L$         \\
$2$  & $-0$&$015293195$        &$+0$&$006635714 L$         & $-0$&$008266522$         & $-0$&$004919073$        &$+0$&$004943737 L$         & $-0$&$000707259        $&$+0$&$001279885 L$         & $-0$&$000251427        $&$+0$&$000421505 L$         \\
$3$  & $ 0$&$000184012$        &$-0$&$000541024 L$         & $ 0$&$001488304$         & $ 0$&$001296631$        &$-0$&$001677500 L$         & $ 0$&$000236000        $&$-0$&$000643961 L$         & $ 0$&$000111401        $&$-0$&$000320019 L$         \\
$4$  & $ 0$&$000078880$        &$+0$&$000112760 L$         & $ 0$&$000117578$         & $-0$&$000341674$        &$+0$&$000566977 L$         & $-0$&$000069960        $&$+0$&$000290041 L$         & $-0$&$000042207        $&$+0$&$000182760 L$         \\
$5$  & $ 6$&$033\times 10^{-6}$&$-0$&$000030097 L$         & $ 0$&$000023819$         & $ 0$&$000090405$        &$-0$&$000197328 L$         & $ 0$&$000017958        $&$-0$&$000128065 L$         & $ 0$&$000014142        $&$-0$&$000096913 L$         \\
$6$  & $ 3$&$930\times 10^{-7}$&$+9$&$088\times 10^{-6} L$ & $-5$&$254\times 10^{-6}$ & $-0$&$000023321$        &$+0$&$000071053 L$         & $-3$&$021\times 10^{-6}$&$+0$&$000056833 L$         & $-3$&$804\times 10^{-6}$&$+0$&$000050219 L$         \\
$7$  & $-6$&$720\times 10^{-7}$&$-2$&$985\times 10^{-6} L$ & $ 1$&$028\times 10^{-6}$ & $ 5$&$443\times 10^{-6}$&$-0$&$000026414 L$         & $-6$&$310\times 10^{-7}$&$-0$&$000025564 L$         & $ 3$&$750\times 10^{-7}$&$-0$&$000025907 L$         \\
$8$  & $ 3$&$870\times 10^{-7}$&$+1$&$047\times 10^{-6} L$ & $-1$&$030\times 10^{-7}$ & $-8$&$740\times 10^{-7}$&$+0$&$000010097 L$         & $ 1$&$121\times 10^{-6}$&$+0$&$000011687 L$         & $ 5$&$450\times 10^{-7}$&$+0$&$000013412 L$         \\
$9$  & $-1$&$890\times 10^{-7}$&$-3$&$880\times 10^{-7} L$ & $-6$&$000\times 10^{-8}$ & $-1$&$380\times 10^{-7}$&$-3$&$950\times 10^{-6} L$ & $-8$&$820\times 10^{-7}$&$-5$&$433\times 10^{-6} L$ & $-6$&$370\times 10^{-7}$&$-6$&$994\times 10^{-6} L$ \\
$10$ & $ 8$&$800\times 10^{-8}$&$+1$&$500\times 10^{-7} L$ & $ 6$&$300\times 10^{-8}$ & $ 2$&$570\times 10^{-7}$&$+1$&$574\times 10^{-6} L$ & $ 5$&$780\times 10^{-7}$&$+2$&$567\times 10^{-6} L$ & $ 5$&$080\times 10^{-7}$&$+3$&$680\times 10^{-6} L$ \\
$11$ & $-4$&$100\times 10^{-8}$&$-6$&$100\times 10^{-8} L$ & $-4$&$100\times 10^{-8}$ & $-1$&$940\times 10^{-7}$&$-6$&$360\times 10^{-7} L$ & $-3$&$520\times 10^{-7}$&$-1$&$232\times 10^{-6} L$ & $-3$&$560\times 10^{-7}$&$-1$&$955\times 10^{-6} L$ \\
$12$ & $ 1$&$900\times 10^{-8}$&$+2$&$500\times 10^{-8} L$ & $ 2$&$400\times 10^{-8}$ & $ 1$&$210\times 10^{-7}$&$+2$&$580\times 10^{-7} L$ & $ 2$&$060\times 10^{-7}$&$+6$&$000\times 10^{-7} L$ & $ 2$&$350\times 10^{-7}$&$+1$&$049\times 10^{-6} L$ \\
\end{tabular}
\end{table}

\begin{table}[H]
\scriptsize
\centering
\renewcommand{\arraystretch}{1.4}
\caption{Values for $\beta_{nm}$ (left) and $\gamma_{nm}$ (right). All coefficients not explicitly shown are zero.}\label{tab:NLOb_coef_beta_gamma}
\begin{tabular}{c | r@{.}l r@{.}l r@{.}l r@{.}l | r@{.}l r@{.}l}
n & \multicolumn{2}{c}{$m = 0$} & \multicolumn{2}{c}{$m = 4$} & \multicolumn{2}{c}{$m = 6$} & \multicolumn{2}{c}{$m = 8$} & \multicolumn{2}{|c}{$m = 0$} & \multicolumn{2}{c}{$m = 4$}\\
\noalign{\smallskip}\hline\noalign{\smallskip}
$0$ & $0$&$192260811$ & $-0$&$035240414$ & $-0$&$008769954$ & $-0$&$003804178$ & $-0$&$067304400$ & $ 0$&$031291022$ \\
$1$ & $0$&$268518602$ & $-0$&$026173355$ & $-0$&$004574016$ & $-0$&$001317057$ & $-0$&$502827112$ & $ 0$&$164082847$ \\
$2$ & $0$&$093691681$ &  $0$&$006603343$ & $ 0$&$002515138$ & $ 0$&$001204604$ & $-0$&$607705739$ & $ 0$&$173963014$ \\
$3$ & $0$&$025780070$ & $-0$&$002388246$ & $-0$&$001155871$ & $-0$&$000713004$ & $-0$&$962825048$ & $ 0$&$274524851$ \\
$4$ & $0$&$005728733$ &  $0$&$000824753$ & $ 0$&$000513082$ & $ 0$&$000382732$ & $-0$&$404778485$ & $ 0$&$102651738$ \\
$5$ & $0$&$000703749$ & $-0$&$000294611$ & $-0$&$000227883$ & $-0$&$000199367$ & $-0$&$801982134$ & $ 0$&$232772592$ \\
$6$ & $0$&$000058981$ &  $0$&$000108744$ & $ 0$&$000102433$ & $ 0$&$000103118$ & $ 0$&$472241052$ & $-0$&$149280069$ \\
$7$ &  $-4$&$361\times 10^{-6}$ & $-0$&$000041316$ & $-0$&$000046777$ & $-0$&$000053465$ & $-1$&$100200656$ & $ 0$&$331733449$ \\
$8$ &  $ 1$&$600\times 10^{-6}$ & $ 0$&$000016082$ & $ 0$&$000021721$ & $ 0$&$000027910$ & $ 1$&$644846580$ & $-0$&$497382433$ \\
$9$ &  $-6$&$160\times 10^{-7}$ & $-6$&$380\times 10^{-6}$ & $-0$&$000010252$ & $-0$&$000014697$ & \multicolumn{2}{c}{-} & \multicolumn{2}{c}{-} \\
$10$ & $ 2$&$470\times 10^{-7}$ & $ 2$&$566\times 10^{-6}$ & $ 4$&$915\times 10^{-6}$ & $ 7$&$815\times 10^{-6}$ & \multicolumn{2}{c}{-} & \multicolumn{2}{c}{-} \\
$11$ & $-1$&$030\times 10^{-7}$ & $-1$&$039\times 10^{-6}$ & $-2$&$391\times 10^{-6}$ & $-4$&$196\times 10^{-6}$ & \multicolumn{2}{c}{-} & \multicolumn{2}{c}{-} \\
$12$ & $ 4$&$400\times 10^{-8}$ & $ 4$&$210\times 10^{-7}$ & $ 1$&$178\times 10^{-6}$ & $ 2$&$275\times 10^{-6}$ & \multicolumn{2}{c}{-} & \multicolumn{2}{c}{-} \\
\end{tabular}
\end{table}

%% file: tables/NLOb_coef_suppM.tex
\begin{table}[H]
\scriptsize
\centering
\renewcommand{\arraystretch}{1.4}
\caption{Values for $\alpha^{(M)}_{nm}$. All coefficients not explicitly shown are zero.}\label{tab:NLOb_coef_alphaM}
\begin{tabular}{c | r@{.}l r@{.}l }
n & \multicolumn{2}{c}{$m = 0$} & \multicolumn{2}{c}{$m = 2$}\\
\noalign{\smallskip}\hline\noalign{\smallskip}
$0$  & $ 0$&$140195844$ & $ 0$&$525587792$ \\
$1$  & $ 0$&$008182711$ & $-0$&$034796724$ \\
$2$  & $ 0$&$000404426$ & $-0$&$002592243$ \\
$3$  & $-0$&$001121760$ & $ 0$&$003116781$ \\
$4$  & $ 0$&$000258282$ & $-0$&$000385248$ \\
$5$  & $ 0$&$000166823$ & $-0$&$000594696$ \\
$6$  & $-0$&$000219086$ & $ 0$&$000581941$ \\
$7$  & $ 0$&$000139879$ & $-0$&$000314762$ \\
$8$  & $-0$&$000052955$ & $ 0$&$000085838$ \\
$9$  & $-4$&$020\times 10^{-6}$ & $0$&$000043721$ \\
$10$ & $ 0$&$000030419$ & $-0$&$000092522$ \\
$11$ & $-0$&$000036113$ & $ 0$&$000093472$ \\
$12$ & $ 0$&$000030922$ & $-0$&$000072801$ \\
\end{tabular}
\end{table}
\coeftablegap
\begin{table}[H]
\scriptsize
\centering
\renewcommand{\arraystretch}{1.4}
\caption{Values for $\beta^{(M)}_{nm}$. All coefficients not explicitly shown are zero.}
\begin{tabular}{c | r@{.}l r@{.}l r@{.}l r@{.}l r@{.}l}\label{tab:NLOb_coef_betaM}
n & \multicolumn{2}{c}{$m = 0$} & \multicolumn{2}{c}{$m = 2$} & \multicolumn{2}{c}{$m = 4$} & \multicolumn{2}{c}{$m = 6$} & \multicolumn{2}{c}{$m = 8$}\\
\noalign{\smallskip}\hline\noalign{\smallskip}
$0$  & $ 0$&$038760171$         & $-0$&$382446667$         & $ 0$&$308328855$         & $ 0$&$136482978$          & $ 0$&$129542031$ \\
$1$  & $-0$&$014456154$         & $ 0$&$061627510$         & $ 0$&$039050240$         & $ 0$&$071749322$          & $ 0$&$140612564$ \\
$2$  & $ 0$&$005439227$         & $-0$&$016388031$         & $ 0$&$003570552$         & $ 0$&$020000381$          & $ 0$&$084691429$ \\
$3$  & $-0$&$002167248$         & $ 0$&$005214212$         & $-0$&$000430897$         & $ 0$&$002820907$          & $ 0$&$031590266$ \\
$4$  & $ 0$&$000912237$         & $-0$&$001849025$         & $ 0$&$000107175$         & $ 0$&$000113713$          & $ 0$&$007119162$ \\
$5$  & $-0$&$000402615$         & $ 0$&$000708588$         & $-0$&$000032531$         & $-3$&$978\times 10^{-6}$  & $ 0$&$000840369$ \\
$6$  & $ 0$&$000185036$         & $-0$&$000288394$         & $ 0$&$000011010$         & $ 3$&$680\times 10^{-7}$  & $ 0$&$000029402$ \\
$7$  & $-0$&$000088055$         & $ 0$&$000123263$         & $-4$&$024\times 10^{-6}$ & $-5$&$100\times 10^{-8}$  & $-9$&$260\times 10^{-7}$ \\
$8$  & $ 0$&$000043192$         & $-0$&$000054891$         & $ 1$&$562\times 10^{-6}$ & $ 9$&$000\times 10^{-9}$  & $ 7$&$900\times 10^{-8}$ \\
$9$  & $-0$&$000021759$         & $ 0$&$000025320$         & $-6$&$380\times 10^{-7}$ & $-2$&$000\times 10^{-9}$  & $-1$&$000\times 10^{-8}$ \\
$10$ & $ 0$&$000011223$         & $-0$&$000012043$         & $ 2$&$710\times 10^{-7}$ & $ 4$&$000\times 10^{-10}$ & $ 2$&$000\times 10^{-9}$ \\
$11$ & $-5$&$913\times 10^{-6}$ & $ 5$&$885\times 10^{-6}$ & $-1$&$200\times 10^{-7}$ & $-1$&$000\times 10^{-10}$ & $-4$&$000\times 10^{-10}$ \\
$12$ & $ 3$&$176\times 10^{-6}$ & $-2$&$946\times 10^{-6}$ & $ 5$&$500\times 10^{-8}$ & $ 3$&$000\times 10^{-11}$ & $ 8$&$000\times 10^{-11}$ \\
\end{tabular}
\end{table}

%% file: tables/NLOc_coef.tex
\begin{table}[H]
\scriptsize
\centering
\renewcommand{\arraystretch}{1.4}
\caption{Coefficients $i_n$, $j_n$, $k_n$ and $l_n$. All coefficients not explicitly shown are zero.}\label{tab:NLOc_coef_small}
\begin{tabular}{c|cccc}
n& $i_n$& $j_n$& $k_n$& $l_n$\\
\noalign{\smallskip}\hline\noalign{\smallskip}
$4$ & $\frac{1}{3}$ & $0$ & $\frac{1}{2}$ & $0$ \\
$6$ & $-\frac{169}{60}$ & $2$ & $-\frac{1}{3}$ & $0$ \\
$8$ & $-\frac{802}{35}$ & $12$ & $\frac{352}{105}$ & $-2$ \\
$10$ & $-\frac{5509}{45}$ & $56$ & $\frac{2672}{105}$ & $-12$ \\
$12$ & $-\frac{44118}{77}$ & $240$ & $\frac{65429}{495}$ & $-56$ \\
$14$ & $-\frac{1837077}{728}$ & $990$ & $\frac{609174}{1001}$ & $-240$ \\
$16$ & $-\frac{967681}{90}$ & $4004$ & $\frac{965085}{364}$ & $-990$ \\
$18$ & $-\frac{6870721}{153}$ & $16016$ & $\frac{17151277}{1530}$ & $-4004$ \\
$20$ & $-\frac{1354386566}{7315}$ & $63648$ & $\frac{676610363}{14535}$ & $-16016$ \\
$22$ & $-\frac{174804370}{231}$ & $251940$ & $\frac{1397720246}{7315}$ & $-63648$ \\
$24$ & $-\frac{8271469595}{2691}$ & $994840$ & $\frac{8268943735}{10626}$ & $-251940$ \\
$26$ & $-\frac{84830443496}{6825}$ & $3922512$ & $\frac{42407600563}{13455}$ & $-994840$ \\
$28$ & $-\frac{104144179400}{2079}$ & $15452320$ & $\frac{260334238988}{20475}$ & $-3922512$ \\
$30$ & $-\frac{1027838381233}{5104}$ & $60843510$ & $\frac{3083361103384}{60291}$ & $-15452320$ \\
\end{tabular}
\end{table}
\coeftablegap
\begin{table}[H]
\scriptsize
\centering
\renewcommand{\arraystretch}{1.4}
\caption{Coefficients $\delta_n$ and $\epsilon_n$.}\label{tab:NLOc_coef_large}
\begin{tabular}{c| r@{.}l r@{.}l}
n& \multicolumn{2}{c}{$\delta_n$} & \multicolumn{2}{c}{$\epsilon_n$} \\
\noalign{\smallskip}\hline\noalign{\smallskip}
$0$ &  $-0$&$697543497$ & $ 0$&$119548416$ \\
$1$ &  $-0$&$494622335$ & $ 0$&$039753503$ \\
$2$ &  $-0$&$040843400$ & $-0$&$011556236$ \\
$3$ &  $ 0$&$004214221$ & $ 0$&$003668665$ \\
$4$ &  $-0$&$001195074$ & $-0$&$001278833$ \\
$5$ &  $ 0$&$000451591$ & $ 0$&$000477790$ \\
$6$ &  $-0$&$000193495$ & $-0$&$000187441$ \\
$7$ &  $ 0$&$000089337$ & $ 0$&$000075888$ \\
$8$ &  $-0$&$000043493$ & $-0$&$000031178$ \\
$9$ &  $ 0$&$000022068$ & $ 0$&$000012740$ \\
$10$ & $-0$&$000011581$ & $-5$&$014\times 10^{-6}$ \\
$11$ & $ 6$&$241\times 10^{-6}$ & $ 1$&$766\times 10^{-6}$ \\
$12$ & $-3$&$403\times 10^{-6}$ & $-3$&$949\times 10^{-7}$ \\
\end{tabular}
\end{table}